\documentclass[11pt,a4paper]{article}
\pdfoutput=1
\usepackage[margin=2.55cm]{geometry}
\usepackage[T1]{fontenc}
\usepackage[utf8]{inputenc}
\usepackage{amsmath,amssymb,mathtools}
\usepackage{xcolor}
\usepackage[nosort]{cite}
\usepackage{microtype}
\usepackage{bm}
\usepackage{titlesec,lmodern}
\usepackage{graphicx,booktabs}
\usepackage{tikz}
\usetikzlibrary{arrows.meta,decorations.markings,patterns.meta}
\usepackage{tabularx,array,enumitem,placeins,needspace}
\usepackage[symbol]{footmisc}
\usepackage{hyperref}
\usepackage{orcidlink,mathrsfs,flafter}
\usepackage[capitalise,noabbrev]{cleveref}
\definecolor{midblue}{rgb}{0,0,0.5}
\hypersetup{
	colorlinks=true,linkcolor=midblue,citecolor=green!60!black,urlcolor=midblue,
	pdftitle={Curvature-Coupled Axiogenesis from N=1 Supergravity},
	pdfauthor={Bum-Hoon Lee, Nils A. Nilsson, Masroor C. Pookkillath, Somyadip Thakur, Lu Yin},
	pdfsubject={Rotating Peccei-Quinn condensates with Ricci, Gauss-Bonnet and Pontryagin couplings},
	pdfkeywords={Supergravity Models, Axions and ALPs, Cosmology of Theories BSM}
}
\providecommand{\doi}[1]{doi: \href{https://doi.org/#1}{{\urlstyle{rm}\nolinkurl{#1}}}}

\allowdisplaybreaks[2]
\titleformat{\section}{\large\bfseries}{\thesection}{0.75em}{}
\titleformat{\subsection}{\normalsize\bfseries}{\thesubsection}{0.75em}{}
\titlespacing*{\section}{0pt}{2.1ex plus .5ex minus .2ex}{1.0ex}
\titlespacing*{\subsection}{0pt}{1.7ex plus .4ex minus .2ex}{0.7ex}
\numberwithin{equation}{section}

\newcommand{\mpl}{M_{\mathrm{Pl}}}
\newcommand{\Lag}{\mathcal L}
\newcommand{\cD}{\mathcal D}
\newcommand{\cE}{\mathcal E}
\newcommand{\cR}{\mathcal R}
\newcommand{\cW}{\mathcal W}
\newcommand{\cB}{\mathcal B}
\newcommand{\YGB}{\mathcal Y_{\mathrm{GB}}}
\newcommand{\GB}{\mathcal G}
\newcommand{\Pon}{\mathcal P}
\newcommand{\dd}{\mathrm d}
\newcommand{\RePart}{\operatorname{Re}}
\newcommand{\ImPart}{\operatorname{Im}}
\newcommand{\hc}{\mathrm{h.c.}}
\begin{document}
	\setcounter{secnumdepth}{2}
	\setcounter{tocdepth}{2}
	\pagenumbering{roman}
	\thispagestyle{empty}
	\renewcommand{\thefootnote}{\fnsymbol{footnote}}
	\vspace*{1.5em}
	\begin{center}
		{\LARGE\bfseries Curvature-Coupled Axiogenesis from\\[.18em] $\mathcal N=1$ Supergravity\par}
		\vspace{2.1em}
		{\large Bum-Hoon Lee\,\orcidlink{0009-0008-3322-2087}\textsuperscript{a,b,c}\footnote{\texttt{bhl@sogang.ac.kr}},\quad
			Nils A. Nilsson\,\orcidlink{0000-0001-6949-3956}\textsuperscript{d,e}\footnote{\texttt{nilsson@ibs.re.kr}},\quad
			Masroor C. Pookkillath\,\orcidlink{0000-0002-7199-8037}\textsuperscript{f}\footnote{\texttt{masroorcp@gmail.com}},\\[.55em]
			Somyadip Thakur\,\orcidlink{0000-0003-2376-5906}\textsuperscript{a}\footnote{\texttt{smydp3thkr@gmail.com}},\quad
			Lu Yin\,\orcidlink{0000-0002-8289-0814}\textsuperscript{c,g}\footnote{\texttt{yinlu@shu.edu.cn}}\par}
		\vspace{0.45em}
		{\itshape
			$^a$Center for Quantum Spacetime, Sogang University, 35 Baekbeom-ro, Mapo-gu, Seoul 04107, Republic of Korea\\[.3em]
            $^b$Department of Physics, Sogang University,
                Seoul 04107, Republic of Korea\\[.3em]
            $^c$Department of Physics, Shanghai University, Shanghai 200444, China\\[.3em]
			$^d$Cosmology, Gravity and Astroparticle Physics Group, Center for Theoretical Physics of the Universe, Institute for Basic Science, Daejeon 34126, Korea\\[.3em]
			$^e$LTE, Observatoire de Paris, Universit\'e PSL, CNRS, LNE, Sorbonne Universit\'e, 61 avenue de l'Observatoire, 75014 Paris, France\\[.3em]
			$^f$Department of Physics, Waseda University, 3-4-1 Okubo, Shinjuku, Tokyo 169-8555, Japan\\[.3em]
			$^g$Asia Pacific Center for Theoretical Physics, Pohang 37673, Korea\par}
		\vspace{0.45em}
	\end{center}
	\renewcommand{\thefootnote}{\arabic{footnote}}
	\setcounter{footnote}{0}
	
	\vspace{1.4em}
	\hrule
	\vspace{1.0em}
	\noindent\textbf{Abstract.}\quad
	We construct a model of axiogenesis in four-dimensional $\mathcal N=1$ supergravity in which the modulus of a rotating Peccei–Quinn field couples to the Ricci scalar and the Gauss–Bonnet density. These couplings modify both the angular velocity that biases baryon production and the expansion rate during electroweak freeze-out. For standard axiogenesis, we derive the condition under which the rotating
	field temporarily dominates the expansion. We then calculate how curvature
	changes the angular velocity that biases baryon production and how finite
	reaction rates affect the asymmetry that survives as the plasma cools. For an ideal radiation bath at fixed temperature and charge density, the leading Ricci correction to the stationary yield changes sign when the condensate pressure reaches one third of its energy density. A positive logarithmic Gauss–Bonnet coupling enhances the magnitude of the yield on both sides of this transition. For weak radial couplings, both scalar modes are stable at short wavelengths on a condensate-dominated background, with the angular mode propagating at the speed of light.
	\vspace{1.0em}
	\hrule
	\vspace{1.0em}
	\vspace{0.8em}
	\vspace{1.2em}
	
	\clearpage
	\tableofcontents
	\clearpage
	\pagenumbering{arabic}
	
	\section{Introduction}\label{sec:introduction}
	The origin of the matter--antimatter asymmetry in the Universe remains
an open question in cosmology. In standard \(\Lambda\)CDM, Planck
measurements of the cosmic microwave background imply a net
baryon-to-photon ratio
\(\eta_B \equiv (n_b-n_{\bar b})/n_\gamma \simeq 6.1\times10^{-10}\)
\cite{Planck:2018}. The baryon density is inferred from the relative
heights of the acoustic peaks: baryons add inertia to the photon--baryon
fluid, enhancing compression peaks relative to rarefaction peaks.
An independent estimate comes from deuterium measured in nearly pristine
gas clouds. A higher baryon density during Big Bang nucleosynthesis
allows deuterium to be converted into helium more efficiently, leaving
less deuterium. The baryon density inferred from these measurements is
consistent with the Planck result \cite{Cooke:2017cwo}. A successful
baryogenesis mechanism must explain both the observed size of this
excess and why it survived as the Universe cooled.

Several baryogenesis mechanisms have been proposed to explain this
asymmetry. In leptogenesis, electroweak sphalerons partially convert
a lepton asymmetry into a baryon asymmetry~\cite{Fukugita:1986hr}.
Electroweak baryogenesis relies on CP-violating processes(CP denotes the combined symmetries of charge conjugation and parity) during a
first-order electroweak phase transition~\cite{Morrissey:2012db},
while the Affleck--Dine mechanism generates an asymmetry through
the evolution of a scalar condensate~\cite{Affleck:1984fy}.
In this work, we focus on axiogenesis, in which a coherent rotation
of the Peccei--Quinn (PQ) field biases sphaleron transitions and
thereby generates a baryon asymmetry~\cite{Co:2019wyp}.

The axion was originally introduced to solve the strong CP problem.
Quantum chromodynamics (QCD) allows a phase that violates CP symmetry. A nonzero phase would contribute to the neutron electric dipole moment, and the experimental upper bound requires this phase to be very small \cite{Abel:2020edm,Marsh:2015xka}. In the PQ solution to this strong CP problem, the effective phase depends on the axion field. QCD generates an axion potential whose minimum lies at vanishing effective phase \cite{Peccei:1977hh,Marsh:2015xka}. For baryon production, the relevant property of the axion is its motion before it settles at this minimum.

Suppose the PQ field has a nearly homogeneous value in the early Universe and can move in the complex plane. Its magnitude sets the radius of its orbit, and its phase is the axion angle. An early interaction that breaks the symmetry under shifts of the angle can exert a torque on the field and set it in rotation. This is the same principle by which a complex scalar field acquires charge in Affleck--Dine baryogenesis \cite{Affleck:1984fy,Co:2019wyp}. Once the torque ceases, the PQ charge in a comoving volume stays constant for as long as charge transfer to the plasma is negligible. The charge density is proportional to the angular velocity times the square of the radius. A field with a smaller radius must therefore rotate faster to carry the same charge density.

This rotation can favour baryons over antibaryons through reactions in the hot plasma. The coupling of the axion to QCD biases strong-interaction transitions that change the relative populations of left- and right-handed quarks. Quark interactions and electroweak transitions that violate baryon number can then produce a net baryon density. This mechanism is known as axiogenesis \cite{Co:2019wyp}. At a given temperature, the angular velocity and the reactions active in the plasma determine the baryon density that rapid reactions would maintain \cite{Domcke:2020kcp}. As the Universe cools, this density changes. The baryon abundance can follow it while the reactions act sufficiently quickly. Around the electroweak crossover, baryon-number violation slows and eventually has little further effect on the abundance. The expansion rate sets the time available to the reactions at each temperature and therefore affects how much of the excess survives freeze-out \cite{Eijima:2017cxr}.

The expansion rate during baryon production can in turn depend on the energy in the rotating field, which we call the PQ condensate. For a nearly circular orbit far from the minimum of a radiatively corrected potential, the condensate energy density falls approximately as the inverse cube of the scale factor, as it does for non-relativistic matter. Radiation dilutes more rapidly, so even a field that initially supplies a small fraction of the total energy can overtake it. Once the radius settles close to its vacuum value, charge conservation makes the angular velocity fall as the inverse cube of the scale factor. The rotational energy density, which is quadratic in the angular velocity, then falls as the inverse sixth power. Radiation can consequently dominate again \cite{Co:2021lkc}. If the condensate still controls the expansion when its kinetic energy dominates, the Universe undergoes a period of kination \cite{Spokoiny:1993kt}. Kination near the electroweak scale can help a baryon excess survive by reducing the time available for reactions to erase it \cite{Joyce:1996cp,JoyceProkopec1998}.
Light-element abundances and the cosmic microwave background constrain the expansion history of a universe with a rotating axion.

In addition to its contribution to the energy density, the PQ field can couple directly to spacetime curvature. Consider the Ricci scalar, the curvature term in Einstein's action. If its coefficient depends on the radius, curvature exerts a radial force and shifts the orbit. At a given charge density, the shift changes the angular velocity that biases the plasma. The radial coupling also enters the gravitational field equations and changes the expansion rate \cite{Horndeski:1974wa,Kobayashi:2011nu}. Curvature can therefore change both the baryon density that the rotation favours and the time available for the plasma to approach it.

Further curvature couplings arise in four-dimensional supergravity, where two terms quadratic in curvature, the Gauss--Bonnet and Pontryagin densities, enter the same supersymmetric interaction \cite{CecottiEtAl1985,Cecotti:1988gb,Farakos:2017hol}. A linear coupling to the Gauss--Bonnet density can drive the motion of a Goldstone boson that biases baryon number~\cite{DeSimoneEtAl2017Geometric}. In the model considered here, the Gauss--Bonnet density acts on the PQ radius. The Pontryagin density changes sign under a spatial reflection and vanishes on this background. Its coupling to a rotating phase can nevertheless affect right- and left-circularly polarised gravitational waves differently as they propagate \cite{Jackiw:2003pm,Alexander:2009tp,Nishizawa:2018srh}.

In this paper, we construct a model with one local supersymmetry ($\mathcal N=1$) in which the radius couples to the Ricci scalar and the Gauss-Bonnet density, and the phase couples independently to the Pontryagin density. We take the PQ charge after the initial torque as an input and derive the condition for temporary condensate domination in standard axiogenesis and determine how the curvature couplings change the rotation. We compare the baryon abundances that rapid reactions would maintain with and without the curvature couplings, keeping the temperature, plasma composition and surviving PQ charge fixed. For ideal radiation, the energy density equals three times the pressure. Its contribution to the Ricci scalar therefore vanishes at leading order, leaving only that of the condensate. When the condensate pressure passes through one third of the condensate energy density, the leading Ricci correction to the stationary baryon abundance changes sign. We include finite reaction rates to determine how strongly the plasma responds to this change before baryon number freezes out. Finally, we study perturbations of the condensate and the metric. During early condensate domination, sufficiently weak radial couplings give positive kinetic and gradient terms for short-wavelength fluctuations of the radius and phase. For gravitational waves, we determine the range of physical momenta for which these terms are positive for both circular polarisations. Their amplitudes can evolve differently even when both travel at the speed of light.

Section~\ref{sec:offshell-sugra-origin} presents the supergravity construction. We derive the background equations in Sec.~\ref{sec:cosmological-background} and identify the nearly circular orbits connected to GR in Sec.~\ref{sec:hierarchy}. Section~\ref{sec:thermal} follows the baryon asymmetry through sphaleron freeze-out. In Sec.~\ref{sec:cosmoperts} we derive the quadratic actions and examine the conditions for the absence of ghosts and short-wavelength gradient instabilities, including in the GR limit. Section~\ref{sec:discussion-outlook} discusses our results. We work with metric signature $(-+++)$ and units where $c=\hbar=1$. We use $G=1/(8\pi\mpl^2)$ where $\mpl$ is the reduced Planck mass.

	\section{A local \texorpdfstring{$\mathcal N=1$}{N=1} supergravity construction}
	\label{sec:offshell-sugra-origin}
	
	We seek a four-dimensional $\mathcal N=1$ supergravity model in which
	curvature can change the rotation of the Peccei--Quinn (PQ) field and
	the rotating field can affect the propagation of gravitational waves.
	To identify the bosonic interactions we need, we first consider the field
	content. We introduce two chiral multiplets $P_+$ and $P_-$ with PQ
	charges $+1$ and $-1$. The constraints below leave one independent
	complex scalar. We write the scalar components as
	\begin{equation}
		A_\pm=\frac{\psi}{2}e^{\pm i\vartheta},
		\label{eq:axion_def}
	\end{equation}
	so a PQ rotation shifts
	$\vartheta$ by a constant and leaves $\psi$ fixed. The angle
	$\vartheta$ describes the axion, while $\psi$ describes fluctuations
	in the magnitude of the PQ field. Their canonical kinetic terms give
	the angular kinetic term $-\psi^2(\partial_\mu\vartheta)^2/2$. At the vacuum
	radius $\psi=f_a$, the canonically normalised axion in the Jordan
	frame is therefore $f_a\vartheta$. During cosmological evolution
	the radius can vary, so a change in $\psi$ changes the angular
	velocity required to carry a given PQ charge density.
	
	We build the bosonic action from $\psi$, $\vartheta$, the metric
	$g_{\mu\nu}$, the covariant derivative $\nabla_\mu$, and the Riemann
	tensor $R_{\mu\nu\rho\sigma}$. We also allow contractions with the
	Levi-Civita tensor $\epsilon^{\mu\nu\rho\sigma}$ to include curvature
	terms that change sign under parity. We organise the interactions by
	their number of derivatives, counting two for each Riemann tensor
	and one for each additional covariant derivative. At zeroth order we take a radial
	potential $V(\psi^2)$. At second order we use the canonical scalar kinetic
	terms and allow the coefficient of the Ricci scalar $R$ to depend on
	$\psi$. This coupling allows curvature to exert a force on the radius
	while preserving the symmetry under shifts of the axion angle.
	At fourth order we select the Gauss--Bonnet density $\GB=R_{\mu\nu\rho\sigma}R^{\mu\nu\rho\sigma}
	-4R_{\mu\nu}R^{\mu\nu}+R^2$ and the Pontryagin
	density $\Pon=R_{\mu\nu\rho\sigma}\widetilde R^{\mu\nu\rho\sigma}
	=\epsilon^{\mu\nu\alpha\beta}
	R_{\mu\nu\rho\sigma}R_{\alpha\beta}{}^{\rho\sigma}/2$. Both have mass dimension four and occur in the same
	supergravity curvature invariant
	\cite{CecottiEtAl1985,Cecotti:1988gb,Farakos:2017hol}. In four
	dimensions, each contributes only a topological term when its
	coefficient is constant. The final building blocks of the action are therefore
	\begin{equation}
		\{\psi, \quad \vartheta, \quad \nabla_\mu, \quad R_{\mu\nu\rho\sigma}, \quad \epsilon^{\mu\nu\rho\sigma}, \quad \mathcal{G}, \quad \mathcal{P}\}
	\end{equation}
	
	We couple the parity-even density $\GB$ to
	a function $G(\psi)$ of the radius and the parity-odd density $\Pon$
	to a function $\beta\xi(\vartheta)$ of the angle. For the linear
	choice $\xi(\vartheta)=\vartheta$ used below, a constant PQ shift
	changes the action only by a topological term. The axion angle and
	$\Pon$ both change sign under parity, so their product is parity
	even. A homogeneous solution with $\dot{\vartheta}\ne0$, however,
	selects a sense of rotation and can distinguish the two circular
	polarisations of a gravitational wave. With these choices, the
	Jordan-frame bosonic action takes the form
	\begin{equation}
		\begin{aligned}
			S_{\rm bos}=\int\dd^4x\sqrt{-g}\,\Big[
			\frac{\mpl^2R}{2}+F(\psi)R-&\frac12(\partial_\mu\psi)^2
			-\frac12\psi^2(\partial_\mu\vartheta)^2\\&-V(\psi^2)
			+G(\psi)\GB+\beta\xi(\vartheta)\Pon\Big].
		\end{aligned}
		\label{eq:full_action}
	\end{equation}
	The functions $F$ and $G$ specify how the radius couples to curvature, while $\beta\xi$ gives the coupling to the angle. The potential $V$ depends only on the radius. We construct each of these functions in superspace and show that the model has a consistent supergravity origin. Throughout this paper, we work in the Jordan frame, which is no longer conformally equivalent to the Einstein frame once matter is present. The mass defined through the potential also differs in the Einstein frame.
	
	In supergravity the real and imaginary parts of the same holomorphic function can multiply the Gauss--Bonnet and Pontryagin densities, respectively. The opposite PQ charges of $P_+$ and $P_-$ allow us to vary the two curvature couplings independently. A PQ rotation leaves the product $Z=P_+P_-$ invariant and changes the phase of $P_+/P_-$. The product therefore supplies the radial dependence, while the phase of the ratio supplies the angular dependence. We also introduce a neutral stabiliser multiplet $\Sigma$ to generate the radial potential and a nilpotent multiplet $X$ to break local supersymmetry. The Lorentz Chern--Simons term in the heterotic Green--Schwarz field strength motivates the angular coupling \cite{Candelas:1985en,Derendinger:1985kk,Svrcek:2006yi}. We use four-dimensional supergravity curvature invariants to construct the effective action \cite{CecottiEtAl1985,Cecotti:1988gb,Farakos:2017hol}. We show this in detail below.
	
	\subsection{The supergravity action}
	\label{sugraext:sec:superspace-action}

	In old-minimal supergravity the vierbein and gravitino share a multiplet with two auxiliary fields, a complex scalar $M$ and a real vector $b_a$. In Wess--Bagger conventions the vertical bar denotes the lowest component of a superfield. We have $\cR|=-M/6$ and $\cB_a|=-b_a/3$, and we use the chiral projector $-\tfrac14(\overline{\cD}^{\,2}-8\cR)$ \cite{WessBagger,GatesEtAl,FreedmanVanProeyen}. For the matter multiplets $\Phi^I=(P_+,P_-,\Sigma,X)$, the two-derivative action $S_0$ and the coupling $S_{\rm GB}$ to the chiral curvature invariant $\YGB$ take the form
	\begin{align}
		S_0 &=\int\dd^4x\,\dd^2\Theta\,2\cE
		\left[-\tfrac18(\overline{\cD}^{\,2}-8\cR)\Omega(\Phi,\bar\Phi)
		+W(\Phi)\right]+\hc,
		\label{sugraext:eq:S0-superspace}\\
		S_{\rm GB}&=16\int\dd^4x\,\dd^2\Theta\,2\cE\,
		f_{\rm GB}(P_+,P_-)\YGB+\hc,
		\label{sugraext:eq:SGB}\\
		\YGB&=\cW^{\alpha\beta\gamma}\cW_{\alpha\beta\gamma}
		-\tfrac14(\overline{\cD}^{\,2}-8\cR)
		(2\cR\overline{\cR}+\cB^a\cB_a).
		\label{sugraext:eq:YGB}
	\end{align}
	The real frame function $\Omega$ gives the K\"ahler potential $-3\mpl^2\ln[-\Omega/(3\mpl^2)]$. The superpotential $W$ and the curvature coupling $f_{\rm GB}$ are holomorphic \cite{Cremmer:1982en,Theisen1986,Cecotti:1986gb,Ferrara:1989qb,Farakos:2017hol}. The factor of 16 in $S_{\rm GB}$ fixes our normalisation for both curvature-squared couplings.
	
	The bosonic model requires only two independent real scalars, the PQ radius and angle. We first remove the independent scalar in $X$ by imposing nilpotency. This expresses its lowest component in terms of the goldstino $G_\alpha$, the fermion associated with broken supersymmetry, and the auxiliary field $F^X$,
	\begin{equation}
		X^2=0,\qquad X|=\frac{G^2}{2F^X},\qquad F^X\ne0 .
		\label{sugraext:eq:nilpotency}
	\end{equation}
	This solution requires the bosonic part of $F^X$ to be nonzero throughout the field patch. The same multiplet allows us to constrain the components of $P_\pm$ and $\Sigma$ covariantly \cite{DallAgata:2015zla,DallAgataDudasFarakos2016}. We impose the following conditions together with their complex conjugates,
	\begin{align}
		X\bar X(P_--\bar P_+)=0, \quad X\bar X\Sigma=0, \quad
		X\bar X\cD_\alpha P_\pm=0, \quad X\bar X\cD_\alpha\Sigma=0, \quad
		X\bar X\cD^2P_\pm=0 .
	\end{align}
	To see which fields remain independent, write $x=X|$. The $\Theta^2$ component of the nilpotency condition gives $2xF^X-G^2=0$. In unitary gauge we set the goldstino to zero, which gives $X=\Theta^2 F^X$. The highest component of $X\bar X\mathcal U=0$ now reads $|F^X|^2\mathcal U|=0$, so the constraint sets the lowest component of $\mathcal U$ to zero. The first pair of constraints above therefore relates the two PQ scalars and sets the stabiliser scalar to zero. The remaining constraints remove the matter fermions and both PQ auxiliary fields. The stabiliser auxiliary $F^\Sigma$ remains independent. In polar coordinates the scalar components become
	\begin{equation}
		A_+=\frac12\psi e^{i\vartheta},\qquad
		A_-=\frac12\psi e^{-i\vartheta},\qquad
		s=x=0,\qquad z=Z|=\frac{\psi^2}{4} ,
		\label{sugraext:eq:PQ-trajectory}
	\end{equation}
	motivating the choice in Eq.~\eqref{eq:axion_def}.
	We restrict the construction to $\psi>0$. On this patch the scalar components satisfy $A_-=\bar A_+$, while the full superfields $P_+$ and $P_-$ each obey the chirality condition.
	
	\subsection{Origin of the curvature couplings}
	\label{sugraext:sec:frame-matching}
	
	The same frame function determines the coefficient of the Ricci scalar and the kinetic terms of the PQ fields. We can vary the former independently because the latter depend on mixed derivatives of $\Omega$. We therefore add a holomorphic function $H(Z)$ and its conjugate to the canonical frame function,
	\begin{equation}
		\Omega=-3\mpl^2+\zeta_X X\bar X+P_+\bar P_++P_-\bar P_-
		+\Sigma\bar\Sigma+H(Z)+\bar H(\bar Z),\qquad \zeta_X>0 .
		\label{sugraext:eq:Omega-choice}
	\end{equation}
	The mixed derivatives $\Omega_{P_a\bar P_b}=\delta_{ab}$ receive no contribution from $H$ or $\bar H$. On the PQ trajectory the two canonical PQ terms give $2z$, which we cancel with the term $-Z$ in $H$ and its conjugate. For a real analytic Ricci coupling $F$, we extend $F$ holomorphically near the trajectory and take the branch of $\sqrt Z$ that is positive there. This gives
	\begin{align}
		H(Z)&=-Z-3F(2\sqrt Z),
		\label{sugraext:eq:H-general}\\
		\Omega|_{\rm PQ}&=-3[\mpl^2+2F(\psi)] .
		\label{sugraext:eq:Omega-on-trajectory}
	\end{align}
	The component Lagrangian contains $\Omega R_{\rm OM}/6$. Since $R_{\rm OM}=-R$ in our curvature convention, the coefficient of $R$ is $\mpl^2/2+F(\psi)$. The two canonical PQ kinetic terms also give the required normalisation for the radius and the angle,
	\begin{equation}
		|\nabla A_+|^2+|\nabla A_-|^2
		=\frac12(\partial_\mu\psi)^2+\frac12\psi^2(\partial_\mu\vartheta)^2 .
		\label{sugraext:eq:polar-kinetics}
	\end{equation}
	In the cosmological examples we use $F=\omega\mpl\psi$. This gives $H=-Z-6\omega\mpl\sqrt Z$ locally for $Z\ne0$.
	
	We next determine the two curvature-squared couplings. The bosonic component of the chiral density in Eq.~\eqref{sugraext:eq:SGB} contains the terms
	\begin{equation}
		e^{-1}\Lag_{\rm GB}\supset 2\RePart f_{\rm GB}\,\GB
		-2\ImPart f_{\rm GB}\,\Pon .
		\label{sugraext:eq:gb-component-curvature}
	\end{equation}
	Appendix~\ref{app:offshell-checks} gives the curvature contraction that fixes this relative sign and the auxiliary terms that accompany it. On the PQ trajectory we have $2\sqrt z=\psi$. On a local branch of the logarithm we also have $\log(P_+/P_-)|=2i\vartheta$. We can therefore construct any pair of real analytic couplings $G(\psi)$ and $\xi(\vartheta)$ locally from
	\begin{equation}
		f_{\rm GB}=\frac12G(2\sqrt Z)
		-\frac{i\beta}{2}\xi\!\left(\frac{\log(P_+/P_-)}{2i}\right).
		\label{sugraext:eq:general-local-fGB}
	\end{equation}
	Under a PQ rotation by $\alpha$, the product $Z$ stays fixed and $\log(P_+/P_-)$ shifts by $2i\alpha$. If $\xi$ is affine in $\vartheta$, the action changes only by a constant times the integral of the Pontryagin density. This topological term leaves the local field equations invariant. For the shift-symmetric model we also want $G$ to depend logarithmically on the radius. A sum of two logarithms gives both couplings,
	\begin{align}
		f_{\rm GB}&=c_+\ln(P_+/M_+)+c_-\ln(P_-/M_-),
		\label{sugraext:eq:fGB-log}\\
		G(\psi)&=2c_+\ln\!\frac{\psi}{2M_+}+2c_-\ln\!\frac{\psi}{2M_-},\nonumber\\
		\beta\xi(\vartheta)&=-2(c_+-c_-)\vartheta ,
		\label{sugraext:eq:G-match}
	\end{align}
	where $c_\pm$ are real and $M_\pm>0$. On our branch, each logarithm contributes $\ln(P_\pm/M_\pm)|=\ln[\psi/(2M_\pm)]\pm i\vartheta$. Thus the sum of the coefficients sets the radial coupling, while their difference sets the angular coupling. For the cosmological model we take $\xi=\vartheta$ and write $G=\lambda\ln(\psi/M_G)$. When $c_++c_-\ne0$, the two radial logarithms combine exactly for $M_G=(2M_+)^{c_+/(c_++c_-)}(2M_-)^{c_-/(c_++c_-)}$. Changing this reference scale shifts $G$ by a constant. When $c_++c_-=0$, the radial coupling itself is constant. Additive constants in either coupling contribute only topological terms. Matching the coefficients of the logarithm and the angle gives
	\begin{align}
		c_+&=\frac{1}{4}(\lambda-\beta),\qquad
		c_-=\frac{1}{4}(\lambda+\beta),
		\label{sugraext:eq:cpm-match}\\
		f_{\rm GB}&=\frac{\lambda}4\ln\!\frac{4Z}{M_G^2}
		-\frac\beta4\ln\!\frac{P_+}{P_-}.
		\label{sugraext:eq:fGB-explicit-log}
	\end{align}
	The lowest component is $f_{\rm GB}|=\tfrac12\lambda\ln(\psi/M_G)-i\beta\vartheta/2$, with independent dimensionless parameters $\lambda$ and $\beta$. A global identification of $\vartheta$ with $\vartheta+2\pi$ requires the anomaly normalisation. Locally, $\vartheta$ and $\Pon$ both change sign under parity, so their product is even. Parity exchanges the two senses of rotation of the condensate, taking $\dot{\bar\vartheta}$ to $-\dot{\bar\vartheta}$.
	
	\subsection{The radial potential}
	\label{sugraext:sec:F-elimination}
	
	A field-dependent $f_{\rm GB}$ couples the matter auxiliary fields to curvature and introduces derivatives of the gravity auxiliary fields. We must account for these terms before eliminating auxiliaries to obtain the scalar potential. We impose covariant constraints on the gravity multiplet as \cite{Cribiori:2016qif,DallAgataDudasFarakos2016,Farakos:2017hol}
	\begin{equation}
		X\left(\cR+\frac c6\right)=0,\qquad X\bar X\cB_{\alpha\dot\alpha}=0 .
		\label{sugraext:eq:gravity-auxiliary-constraints}
	\end{equation}
	In unitary gauge the constraints set $M=c$ and $b_a=0$, where $c$ is a complex constant. Substituting these values into \cref{sugraext:eq:full-GB-bosonic} removes the divergence in the super-Gauss--Bonnet density pointwise, since $\nabla c=0$. The remaining curvature-dependent source involving matter auxiliaries is proportional to $f_I F^I$. Only the PQ fields enter $f_{\rm GB}$, and the constraints have already set $F^{P_\pm}=0$. This source therefore vanishes before we vary the action with respect to the independent auxiliaries.
	
	To construct the radial potential, we first extend the value of $\Omega$ on the PQ trajectory to a holomorphic function of $Z$ as
	\begin{equation}
		\widehat\Omega(Z)=-3\left(\mpl^2+2F(2\sqrt Z)\right) .
		\label{sugraext:eq:Omega-hol-pullback}
	\end{equation}
	We use this function in the superpotential. For complex nonzero $c$ and $\mu$ and a real constant $\Lambda_{\rm res}$, we take
	\begin{equation}
		W=\Sigma U(Z)+\mu X+w(Z),\qquad
		w(Z)=\frac c{18}\widehat\Omega(Z)
		+\frac{\Lambda_{\rm res}-V_X}{2\bar c},\qquad
		V_X=\frac{|\mu|^2}{\zeta_X}.
		\label{sugraext:eq:exact-tuned-W}
	\end{equation}
	On the trajectory $s=x=0$ we have $\Omega_\Sigma=\Omega_X=0$, $W_\Sigma=U$ and $W_X=\mu$. The mixed second derivatives of $\Omega$ with respect to $\Sigma$ and $X$ form the matrix $\operatorname{diag}(1,\zeta_X)$. Their auxiliary fields therefore enter \cref{sugraext:eq:offshell-L0} as $|F^\Sigma|^2+\zeta_X|F^X|^2+(UF^\Sigma+\mu F^X+\hc)$. Varying with respect to these fields gives
	\begin{equation}
		F^\Sigma=-\overline{U(z)},\qquad F^X=-\frac{\bar\mu}{\zeta_X} .
		\label{sugraext:eq:retained-auxiliaries}
	\end{equation}
	The tuning of $w$ now fixes the vacuum contribution to the potential. Since $\widehat\Omega(z)$ is real on the PQ trajectory, we have $\bar c w+c\bar w=|c|^2\widehat\Omega/9-V_X+\Lambda_{\rm res}$. Inserting this identity and the auxiliary solutions into the terms without derivatives in \cref{sugraext:eq:offshell-L0} gives
	\begin{equation}
		V_J=|U|^2+V_X-\frac{1}{9}|c|^2\widehat\Omega+\bar c w+c\bar w
		=|U|^2+\Lambda_{\rm res}.
		\label{sugraext:eq:exact-potential-cancellation}
	\end{equation}
	Thus $w$ cancels the terms proportional to $\widehat\Omega$ and $V_X$, leaving $U$ to determine the shape of the Jordan-frame potential. The scalar constraint on $\Sigma$ is essential to this construction. If $s$ could vary independently, its field equation would contain the source $2\bar c U/3$ at $s=0$ (\cref{sugraext:eq:stabilizer-normal-source}).
	
	For the condensate we use the logarithmic potential that arises in supersymmetric PQ models \cite{ColemanWeinberg,Moxhay:1984am,Co:2019wyp,Co:2021lkc}. The field-dependent term and its derivatives with respect to $\psi^2$ and $\psi$ are
	\begin{align}
		V_{\log}(\psi^2)&=\frac12 m_S^2\psi^2\left[\ln\frac{\psi^2}{f_a^2}-1\right],
		\label{eq:Vpsi2}\\
		\partial_{\psi^2}V_{\log}&=\frac12m_S^2\ln\frac{\psi^2}{f_a^2},
		\quad \partial_\psi V_{\log}=m_S^2\psi\ln\frac{\psi^2}{f_a^2},
		\label{eq:Vderivatives}
	\end{align}
	We obtain this dependence by taking the following $U(Z)$ and evaluating $|U|^2+\Lambda_{\rm res}$ on the real trajectory,
	\begin{align}
		U(Z)&=m_S\sqrt{2Z\left[\ln\!\frac{4Z}{f_a^2}-1\right]+\frac{1}{2}f_a^2},
		\label{sugraext:eq:U-log}\\
		V(\psi^2)&\equiv V_J(\psi)
		=V_{\log}(\psi^2)+\frac12m_S^2f_a^2+\Lambda_{\rm res}.
		\label{eq:tuned-potential}
	\end{align}
	The argument of the square root has a double zero at $Z_0=f_a^2/4$, so we can define $U$ by a signed holomorphic square root through that point. At the vacuum radius $\psi=f_a$, the stabiliser auxiliary vanishes, whereas $F^X$ remains nonzero as required by the nilpotency constraint. The construction gives the local form of the radiative potential. To calculate $m_S$ from loops, one would also need the particle spectrum and interactions of the microscopic model.
	
	The Ricci coupling changes the relation between the curvature of the potential and the physical radial mass. To determine this mass, we transform to the Einstein frame, where the coefficient of $R_E$ is constant. For $C=1+2F/\mpl^2>0$, the transformation $g^E_{\mu\nu}=C g^J_{\mu\nu}$ gives
	\begin{equation}
		V_E=\frac{V_J}{C^2},\quad
		K_E=\frac{1}{C}+\frac32\mpl^2\left(\frac{C'}{C}\right)^2 ,
		\label{sugraext:eq:VJ-VE}
	\end{equation}
	where $K_E$ multiplies $-(\nabla_E\psi)^2/2$ and $\psi^2/C$ is the angular kinetic coefficient. We set $\Lambda_{\rm res}=0$ so that $\psi=f_a$ gives a Minkowski vacuum. At this point $V_J=V'_J=0$ and $V_J''=2m_S^2$. To quadratic order about flat spacetime the curvature-squared densities enter with constant coefficients and contribute only boundary terms. Canonical normalisation multiplies the radial field increment by $\sqrt{K_E}$. At the stationary point $\partial_\psi V_E=0$, so the derivative of $K_E^{-1/2}$ drops out and the squared mass is $K_E^{-1}\partial_\psi^2 V_E$. All terms proportional to $V_J$ or $V'_J$ vanish, giving
	\begin{equation}
		m_E^2=\frac{V_J''(f_a)}{C(f_a)^2K_E(f_a)}
		=\frac{2m_S^2}{C(f_a)+6F'(f_a)^2/\mpl^2}.
		\label{sugraext:eq:canonical-radial-mass}
	\end{equation}
	We use this vacuum tuning and the Jordan frame in the cosmological calculation. To compare different curvature couplings at fixed potential, we hold $m_S$ and $f_a$ fixed and use \eqref{sugraext:eq:exact-tuned-W} for $w(Z)$ at each value of $\omega$. Then $V_J=|U|^2$ throughout the limit $\omega\to0$, in which \eqref{sugraext:eq:H-general} gives $H(Z)\to-Z$. We can take $\lambda,\beta\to0$ independently on the same field patch. In this limit both coefficients $c_\pm$ in \eqref{sugraext:eq:cpm-match} vanish.
	
\begin{figure}[tbp]
		\centering
		\includegraphics[width=.70\linewidth]{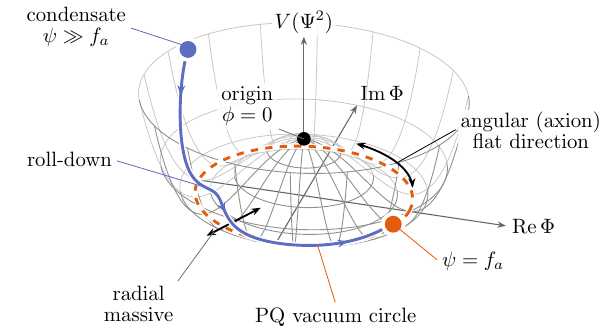}
		\caption{The PQ potential and a rotating condensate. The dashed orange circle marks the vacuum at $\psi=f_a$, where the potential curves upwards in the radial direction and remains flat in the angular direction in the PQ-symmetric limit. The solid blue curve illustrates how the condensate approaches the vacuum circle. Both the potential surface and the trajectory are schematic.}
		\label{fig:pq-potential}
	\end{figure}

	The minimum of the potential fixes the radius and leaves the angle free, as illustrated in Fig.~\ref{fig:pq-potential}. A condensate carrying PQ charge therefore continues to rotate while its radius approaches $f_a$. The conserved charge and the radial field equation determine how quickly it approaches the vacuum circle.
	
	\subsection{Conservation of PQ charge}
	\label{sugraext:sec:final-GB-reduction}\label{sec:bosonic-model-studied}
	
	A constant shift of the PQ angle changes the action by a topological term when $\xi$ is affine. This term contributes to the conserved PQ current. To find that contribution, we express the Pontryagin density as the divergence of the connection-dependent Chern--Simons current $K^\mu$ as
	\begin{equation}
		K^\mu=\epsilon^{\mu\nu\rho\sigma}\Gamma^\alpha{}_{\nu\beta}
		\left(\partial_\rho\Gamma^\beta{}_{\sigma\alpha}
		+\frac23\Gamma^\beta{}_{\rho\gamma}\Gamma^\gamma{}_{\sigma\alpha}\right),
		\label{eq:Chern-Simons-current}
	\end{equation}
	which satisfies the relation
	\begin{equation}
		\frac1{\sqrt{-g}}\partial_\mu(\sqrt{-g}K^\mu)
		=\tfrac14\epsilon^{\mu\nu\rho\sigma}
		R^\alpha{}_{\beta\mu\nu}R^\beta{}_{\alpha\rho\sigma}
		=-\tfrac12\Pon ,
		\label{eq:Pontryagin-current-relation}
	\end{equation}
	and where the minus sign follows from the exchange of antisymmetric tangent indices in the curvature trace. Integrating by parts gives $\int\sqrt{-g}\beta\xi\Pon=2\int\sqrt{-g}\,\beta\xi_{,\vartheta}\partial_\mu\vartheta K^\mu$ up to a boundary term \cite{Jackiw:2003pm}. Varying the original action with respect to $\vartheta$ gives $\nabla_\mu(\psi^2\nabla^\mu\vartheta)=-\beta\xi_{,\vartheta}\Pon$. For affine $\xi(\vartheta)$ the derivative $\xi_{,\vartheta}$ is constant, so Eq.~\eqref{eq:Pontryagin-current-relation} gives the conservation law
	\begin{equation}
		\partial_\mu\!\left[\sqrt{-g}\bigl(\psi^2\nabla^\mu\vartheta
		-2\beta\xi_{,\vartheta}K^\mu\bigr)\right]=0 .
		\label{eq:improved-PQ-current}
	\end{equation}
	For a homogeneous field condensate in a spatially flat Friedmann--Lema\^{\i}tre--Robertson--Walker (FLRW) universe, the temporal component of the scalar current satisfies $\sqrt{-g}\,\psi^2\nabla^0\vartheta=-a^3\psi^2\dot\vartheta$ in cosmic time. Isotropy makes the Pontryagin density vanish at the background level, and the angular equation therefore conserves the comoving condensate charge $a^3\psi^2\dot\vartheta$ as long as no interaction explicitly breaks PQ symmetry or transfers charge to the plasma.
	
	We have thus obtained the bosonic action displayed in Eq.~\eqref{eq:full_action} from the constrained $\mathcal{N}=1$ supergravity theory on a local field patch. Fermion parity forbids terms linear in the independent fermions, so setting them to zero satisfies their field equations. Appendix~\ref{app:offshell-checks} examines the equations normal to the constrained trajectory if the corresponding fields have finite mass, and Appendix~\ref{app:susy-algebra} gives the supersymmetry algebra before gauge fixing. For the cosmological calculation, the scalar coupling to the Gauss--Bonnet density gives second-order field equations \cite{Kobayashi:2011nu}. We use the dynamical Chern--Simons interaction as a derivative expansion below its cutoff and apply order reduction whenever higher derivatives would otherwise require additional initial conditions \cite{Jackiw:2003pm,Delsate:2014hba,Crisostomi:2017ugk}.
	
	\section{Cosmological background evolution}\label{sec:cosmological-background}

	We consider a homogeneous Peccei--Quinn (PQ) field in a spatially
	flat Friedmann--Lemaître--Robertson--Walker (FLRW) universe. 
    We write the metric as
	\begin{equation}
	\dd s^2=-N^2(t)\,\dd t^2
	+a^2(t)\,\delta_{ij}\,\dd x^i\dd x^j,
	\end{equation}
	where $a(t)$ is the scale factor and $N(t)$ is the lapse, so the Hubble parameter is $H=\dot a/(Na)$. Homogeneity allows both the magnitude and the phase of the PQ field to evolve in
	time. Using the normalisation of Eq.~\eqref{sugraext:eq:PQ-trajectory},
	we write the two scalar components as
	\begin{equation}
	A_+(t)=\frac{\bar\psi(t)}{2}\,e^{i\bar\vartheta(t)},
	\qquad
	A_-(t)=\frac{\bar\psi(t)}{2}\,e^{-i\bar\vartheta(t)} .
	\end{equation}
	Here $\bar\psi(t)>0$ is the radial field and $\bar\vartheta(t)$ is the
	axion angle. The bars denote the background values of the fields. A change in
	$\bar\psi$ changes the magnitude of both components, while a change in
	$\bar\vartheta$ rotates their phases in opposite directions. This
	rotation takes place in the complex field plane and preserves spatial
	isotropy, so the background evolution can involve both radial and angular
	motion.
	
	We vary the action with respect to $N$ and $a$ to obtain the Friedmann
	equations and then set $N=1$. A dot denotes a derivative
	with respect to cosmic time, and a prime on a coupling denotes a
	derivative with respect to $\bar\psi$. On this background the
	curvature invariants are
	\begin{equation}
		R=6(2H^2+\dot H),\qquad \mathcal G=24H^2(H^2+\dot H),\qquad \mathcal P=0 .
		\label{eq:R_FLRW}
	\end{equation}
	Spatial isotropy gives $\mathcal P=0$ even for a rotating condensate, so the Pontryagin coupling $\beta$ drops out of the background equations. For the Ricci coupling we allow couplings of the form $F=\omega\bar\psi^m/M_{\rm Pl}^{m-2}$. As an explicit model choice, we take
	\begin{align}
		F&=\omega M_{\rm Pl}\bar\psi,\qquad
		G=\lambda\ln\frac{\bar\psi}{M_{\rm Pl}},\qquad M_*^2=M_{\rm Pl}^2+2F ,
		\label{eq:FG_m1}\\
		L&=\ln\frac{\bar\psi^2}{f_a^2},\qquad
		V=\frac{m_S^2}{2}\left[\bar\psi^2(L-1)+f_a^2\right],\qquad
		V_{,\bar\psi}=m_S^2\bar\psi L .\label{eq:bg-tuned}
	\end{align}
	We consider $\bar\psi>0$. A constant shift in $G$ contributes only a topological term to the action. The additive constant in $V$ contributes to the Friedmann equation, and we fix it by imposing $V(f_a)=0$.
	
	The dependence of the expansion rate on $\dot G$ follows from the identity $Na^3\mathcal G=8\,\dd(a^3H^3)/\dd t$ in flat FLRW spacetime. Integrating the Gauss--Bonnet term by parts gives $-8a^3H^3\dot G$. After the corresponding integration by parts in the Ricci term, the minisuperspace Lagrangian per unit comoving volume is
	\begin{align}
		\mathcal L_{\rm grav+PQ}
		={}&Na^3\left(-3M_*^2H^2-6H\frac{\dot F}{N}-8H^3\frac{\dot G}{N}
		+\frac{\dot{\bar\psi}^{\,2}+\bar\psi^2\dot{\bar\vartheta}^{\,2}}{2N^2}-V\right) .
		\label{eq:minisuperspace-pq}
	\end{align}
	At fixed $\dot a$ the Hubble rate scales as $N^{-1}$. The Gauss--Bonnet contribution to the Lagrangian thus scales as $N^{-3}$, giving $+24a^3H^3\dot G$ when we vary the lapse and set $N=1$. 
	
	The background kinetic terms show that the radial motion contributes
	$\dot{\bar\psi}^{\,2}/2$ to the kinetic energy density, while the
	rotation contributes $\bar\psi^2\dot{\bar\vartheta}^{\,2}/2$.
	We begin the evolution after the interaction that generated the
	initial rotation has become negligible. The potential then depends
	only on $\bar\psi$, and the Pontryagin density vanishes at the background level.
	The minisuperspace action therefore depends on the axion angle only
	through $\dot{\bar\vartheta}$. Its conjugate momentum per unit
	comoving volume is the comoving PQ charge which reads
	\begin{equation}
	Q_{\rm PQ}=a^3\bar\psi^2\dot{\bar\vartheta},
	\qquad
	q_{\rm PQ}=\frac{Q_{\rm PQ}}{a^3}
	=\bar\psi^2\dot{\bar\vartheta},
	\end{equation}
	where $q_{\rm PQ}$ is the physical charge density. While charge
	transfer to the plasma is negligible, $Q_{\rm PQ}$ stays constant.
	The angular velocity then evolves as
	$\dot{\bar\vartheta}=Q_{\rm PQ}/(a^3\bar\psi^2)$, so its evolution
	depends on both the expansion and the motion of the radius.
	
	We include a separately conserved radiation fluid
	with energy density $\rho_R$ and pressure $p_R$. The background equations are
	\begin{align}
		3M_*^2H^2&=\rho_R+\frac12\dot{\bar\psi}^{\,2}+\frac12\bar\psi^2 \dot{\bar\vartheta}^{\,2}+V-6H\dot F-24H^3\dot G ,
		\label{eq:first_friedmann}\\
		-2(M_*^2+8H\dot G)\dot H&=\rho_R+p_R+\dot{\bar\psi}^{\,2}+\bar\psi^2\dot{\bar\vartheta}^{\,2} 
		+2(\ddot F-H\dot F)+8H^2(\ddot G-H\dot G),\label{eq:second_friedmann}\\
		\ddot{\bar\psi}+3H\dot{\bar\psi}&=\bar\psi \dot{\bar\vartheta}^{\,2}-V_{,\bar\psi}+F'R+G'\mathcal G,\qquad
		\dot q_{\rm PQ}=-3Hq_{\rm PQ} .\label{eq:radial_eom}
	\end{align}
	The expansion history determines the total effective equation of state through $w_{\rm eff}=-1-2\dot H/(3H^2)$. If the condensate dominates the expansion and couples minimally to gravity, this gives its pressure divided by its energy density. Furthermore, the curvature terms mix the two accelerations. The radial equation contains $\dot H$ through $R$ and $\mathcal G$, and the second Friedmann equation contains $\ddot{\bar\psi}$ through $\ddot F$ and $\ddot G$. To solve for them together, we introduce the quantities
	\begin{align}
		\mathcal K&=F'+4H^2G', \quad \mathcal Z=M_*^2+8HG'\dot{\bar\psi} ,\label{eq:GR-ODE-coefficients}\\
		\mathcal S_H&=2H\mathcal K \dot{\bar\psi}-(1+2F''+8H^2G'')\dot{\bar\psi}^{\,2}-\frac{q_{\rm PQ}^2}{\bar\psi^2}-(\rho_R+p_R),\nonumber\\
		\mathcal S_\psi&=-3H\dot{\bar\psi}+\frac{q_{\rm PQ}^2}{\bar\psi^3}-m_S^2\bar\psi L+12H^2(F'+2H^2G') .\label{eq:GR-ODE-sources}
	\end{align}
	With these definitions, the second Friedmann equation becomes $2\mathcal Z\dot H+2\mathcal K\ddot{\bar\psi}=\mathcal S_H$ and the radial equation becomes $\ddot{\bar\psi}-6\mathcal K\dot H=\mathcal S_\psi$. Solving for the accelerations and using energy conservation for radiation gives
	\begin{equation}
		\dot H=\frac{\mathcal S_H-2\mathcal K\mathcal S_\psi}{2(\mathcal Z+6\mathcal K^2)},\qquad
		\ddot{\bar\psi}=\mathcal S_\psi+6\mathcal K\dot H,\qquad
		\dot\rho_R=-3H(\rho_R+p_R).
		\label{eq:GR-explicit-evolution-system}
	\end{equation}
	Together with $\dot a=Ha$ and $q_{\rm PQ}=Q_{\rm PQ}/a^3$, these equations determine the evolution while $\bar\psi>0$ and $\mathcal Z+6\mathcal K^2\ne0$. 
	
	To compare the expansion with general relativity (GR), we vary
	$\omega$ and $\lambda$. We start each evolution with the same values of
	$a$, $\bar\psi$, $\dot{\bar\psi}$ and $\rho_R$ and solve the first Friedmann
	equation~\eqref{eq:first_friedmann} for $H$. We choose the solution
	that approaches the expanding GR solution as $\omega,\lambda\to0$.
	Setting $\omega=\lambda=0$ gives
	\begin{equation}
		\dot H=-\frac{\dot{\bar\psi}^{\,2}+q_{\rm PQ}^2/\bar\psi^2+\rho_R+p_R}{2M_{\rm Pl}^2},
		\qquad
		\ddot{\bar\psi}=-3H\dot{\bar\psi}+\frac{q_{\rm PQ}^2}{\bar\psi^3}-m_S^2\bar\psi L.
		\label{eq:exact-GR-background-limit}
	\end{equation}
	Since $\mathcal P=0$ on FLRW, the homogeneous equations agree with
	GR for any $\beta$.
	
	\subsection{From matter-like rotation to kination in standard axiogenesis}\label{sec:thermo-pure-GR}
	We first recover the known evolution of a rotating PQ condensate in the standard case,
	which we will use to compare solutions with nonzero curvature couplings.
	For a nearly circular orbit in the logarithmic potential, the condensate
	energy density falls approximately as $a^{-3}$ whilst the axiogenesis condition $\bar\psi\gg f_a$ holds.
	As the radius approaches $f_a$, the rotational kinetic energy dominates
	the condensate energy and its density falls as $a^{-6}$. If the
	condensate dominates the expansion at this stage, the Universe enters
	a period of kination \cite{Co:2019wyp,Co:2021lkc}.As the Universe expands, the conserved comoving PQ charge
implies that the physical charge density,
$q_{\rm PQ}=Q_{\rm PQ}/a^3$, decreases as $a^{-3}$.
Consequently, the value of $\bar\psi$ satisfying the
radial-field equation in the circular approximation evolves
with the scale factor. This evolution can be conveniently
described in terms of the effective radial potential,
	\begin{equation}
		V_{\rm eff}(\bar\psi;a)=V+\frac{Q_{\rm PQ}^2}{2a^6\bar\psi^2},\qquad
		V_{{\rm eff},\bar\psi}=m_S^2\bar\psi L-\frac{Q_{\rm PQ}^2}{a^6\bar\psi^3}.
		\label{eq:pheno-fixed-charge-potential}
	\end{equation}
	At the minimum, $\dot{\bar\vartheta}^{\,2}=m_S^2L$. As the charge
	density falls, the minimum moves towards $f_a$. The curvature of the
	effective potential at the minimum determines the frequency of small
	radial oscillations at fixed comoving charge,
	\begin{equation}
		m_{\rm eff}^2
		=V_{{\rm eff},\bar\psi\bar\psi}
		=m_S^2(L+2)+3\dot{\bar\vartheta}^{\,2}
		=m_S^2(4L+2).
		\label{eq:gr-radial-frequency}
	\end{equation}
	For $H^2\ll m_{\rm eff}^2$, the radial response time is much shorter
	than $H^{-1}$, so the radius can follow the moving minimum.
	We consider solutions with negligible free radial oscillations
	and work to leading adiabatic order, neglecting the radial kinetic
	energy. We examine the consistency of this approximation during
	condensate domination in Sec.~\ref{sec:orbit-conditions}.
	Substituting $\dot{\bar\vartheta}^{\,2}=m_S^2L$ in the rotational
	kinetic energy and using the potential in Eq.~\eqref{eq:bg-tuned}, we obtain
	\begin{align}
		\rho_{\rm PQ}&=\frac12 m_S^2\left[(2L-1)\bar\psi^2+f_a^2\right],&
		p_{\rm PQ}&=\frac12 m_S^2(\bar\psi^2-f_a^2),
		\label{eq:pheno-circular-history}\\
		w_{\rm PQ}&=\frac{1-e^{-L}}{2L-1+e^{-L}},&
		\frac{H^2}{m_{\rm eff}^2}&\simeq
		\frac{\bar\psi^2(2L-1+e^{-L})}{12M_{\rm Pl}^2(2L+1)}
		+\frac{\rho_R}{3M_{\rm Pl}^2m_S^2(4L+2)} .\label{eq:GR-tracking-control}
	\end{align}
	Radiation enters the last term through its contribution to $H^2$. A sufficiently dense radiation bath can therefore prevent the condensate from following the minimum.
	
	From here on $N=\ln a$ denotes the number of e-folds. At the minimum, the physical charge density is $q_{\rm PQ}=\operatorname{sgn}(Q_{\rm PQ})m_S f_a^2e^L\sqrt L$, so $\dot q_{\rm PQ}=-3Hq_{\rm PQ}$ gives $\dd L/\dd N=-6L/(2L+1)$. Integrating from the time $N_\star$ at which $L=1$, we obtain
	\begin{equation}
		N-N_\star=\frac{2-2L-\ln L}{6},\qquad
		L=\frac12 W_0\big(2e^{\,2-6(N-N_\star)}\big).
		\label{eq:pheno-continuous-radial-solution}
	\end{equation}
	Here $W_0(z)$ is the real solution of $W_0 e^{W_0}=z$ for the positive argument that occurs on this orbit. For $L\gg1$, $w_{\rm PQ}\simeq(2L-1)^{-1}$ and the condensate dilutes approximately as matter. As $L\to0^+$, Eq.~\eqref{eq:pheno-continuous-radial-solution} gives $L\propto a^{-6}$, while $\bar\psi/f_a=1+L/2+\mathcal{O}(L^2)$. Near the vacuum the potential energy is of order $L^2$ and the angular kinetic energy is $q_{\rm PQ}^2/(2f_a^2)\propto a^{-6}$ to leading order. Rotation therefore dominates the energy of the condensate, and its equation of state approaches that of kination, $w_{\rm PQ}=1$.
	
	When the curvature couplings in Eq.~\eqref{eq:full_action} are present, the radius near the vacuum also responds to $R$ and $\mathcal G$. For small charge and curvature we expand the radial equation about $f_a$, neglecting radial inertia and the curvature correction to the radial mass. This gives
	\begin{equation}
		\frac{\bar\psi-f_a}{f_a}\simeq
		\frac{1}{2m_S^2}\left(\dot{\bar\vartheta}^{\,2}+\frac{F'(f_a)R}{f_a}+\frac{G'(f_a)\mathcal G}{f_a}\right),
		\label{eq:vacuum-offset-charge}
	\end{equation}
	so the condensate can rotate exactly at $f_a$ only if the curvature terms cancel the angular term in the numerator. For this rotating condensate to drive a period of kination, its angular kinetic energy must exceed the radiation density, the remaining potential energy and the curvature contributions to the Friedmann equation.
	
	The change from matter-like rotation to kination also determines when a Fourier mode enters the Hubble radius, $k=aH$. On the adiabatic GR solution we denote the scale factor, Hubble rate and radiation temperature at $L=1$ by $a_\star,H_\star,T_\star$. For constant thermal degrees of freedom, $T/T_\star=a_\star/a$ and $\rho_R(a)=\rho_R(a_\star)(a_\star/a)^4$. We obtain $L(a)$ from Eq.~\eqref{eq:pheno-continuous-radial-solution} and $\rho_{\rm PQ}(a)$ from Eq.~\eqref{eq:pheno-circular-history}. The Friedmann equation then gives the comoving Hubble radius relative to its value at $a_\star$,
	\begin{equation}
		\frac{a_\star H_\star}{aH}
		=\frac{a_\star}{a}
		\left[\frac{\rho_R(a_\star)+\rho_{\rm PQ}(a_\star)}
		{\rho_R(a)+\rho_{\rm PQ}(a)}\right]^{1/2},
		\qquad
		\frac{d\ln[(aH)^{-1}]}{d\ln a}=\frac{1+3w_{\rm eff}}{2}.
		\label{eq:numeric-comoving-horizon}
	\end{equation}
	The logarithmic slope follows from $\dot H/H^2=-3(1+w_{\rm eff})/2$. It takes the values $-1$ during de Sitter expansion, $1$ during radiation domination, $1/2$ during matter domination and $2$ during kination. Figure~\ref{fig:comoving-horizon} illustrates the transition from
	matter-like rotation to kination and shows how the curvature couplings
	change the comoving Hubble radius during this transition.
	
	The growth of the condensate density relative to radiation also relates the durations of these periods. If the condensate first behaves exactly as matter and then as a stiff fluid, $\rho_{\rm PQ}/\rho_R$ grows as $a$ and subsequently decreases as $a^{-2}$. For an instantaneous transition and constant radiation degrees of freedom, the matter-like stage of condensate domination therefore lasts twice as many e-folds as the stiff stage. For the logarithmic potential the equation of state changes continuously, and we determine both equality times from the densities.

	\section{Rotation of the PQ condensate with non-minimal couplings}
	\label{sec:hierarchy}
	
	In Sec.~\ref{sec:thermo-pure-GR} we recovered the evolution familiar
	from standard axiogenesis by setting the radial curvature couplings
	to zero. In that limit, the potential gradient determines the angular
	velocity of a circular orbit at each radius. We now include the
	couplings $F(\bar\psi)R$ and $G(\bar\psi)\mathcal G$. Both contribute
	to the radial force, so the angular velocity also depends on the
	spacetime curvature. In turn, the changing radius makes $F$ and $G$
	vary in time and thereby affects the expansion. We determine the
	angular velocity and the conditions for the condensate to follow a
	nearly circular orbit while it dominates the expansion.
	
	\subsection{Angular velocity and radial motion}
To determine the angular velocity, we first express the curvature in
terms of the field radius and $D=\bar\psi^2\dot{\bar\vartheta}^{\,2}$, which is twice the angular
kinetic energy density. In the first Friedmann
equation~\eqref{eq:first_friedmann}, we compare the radial kinetic
energy and the terms proportional to $\dot F$ and $\dot G$ with
$3M_*^2H^2$. In the second Friedmann
equation~\eqref{eq:second_friedmann}, we compare $8H\dot G$ with
$M_*^2$ in the coefficient of $\dot H$, and the radial kinetic
energy and coupling-derivative terms on the right-hand side with $D$.
We first solve the two equations to zeroth order in these ratios,
keeping $M_*^2=M_{\rm Pl}^2+2F$ unexpanded.\footnote{We evaluate
	the ratios in Eq.~\eqref{eq:metric-hierarchy} along the nearly
	circular orbit. Equation~\eqref{eq:paper-hierarchy} gives the range
	of radii and couplings for which they are small.}
Let $H_c$ denote the expanding solution of the first equation.
The second equation gives $\dot H$ to the same accuracy. Using
Eq.~\eqref{eq:R_FLRW} to calculate the corresponding curvatures
$R_c$ and $\mathcal G_c$, we obtain
\begin{equation}
	H_c^2=\frac{D+2V}{6M_*^2},\qquad
	\dot H\simeq-\frac{D}{2M_*^2},\qquad
	R_c=\frac{4V-D}{M_*^2},\qquad
	\mathcal G_c=\frac{4(D+2V)(V-D)}{3M_*^4}.
	\label{eq:reduced-geometry}
\end{equation}
	For the circular-orbit equation, write $X=\dot{\bar\vartheta}^{\,2}$, so that $D=\bar\psi^2X$. Neglecting radial acceleration and Hubble friction gives the radial-field equation in the circular approximation $\bar\psi X=V_{,\bar\psi}-F'R_c-G'\mathcal G_c$. For the couplings in Eq.~\eqref{eq:FG_m1}, we have that $F'=\omega M_{\rm Pl}$ and $G'=\lambda/\bar\psi$. Since the Gauss--Bonnet density contains $D^2$, the radial-field equation in the circular approximation is quadratic in $X$,
	\begin{equation}
		\mathcal C_2X^2+\mathcal C_1X+\mathcal C_0=0,
		\label{eq:X_quadratic_C}
	\end{equation}
	where
	\begin{equation}
		\begin{aligned}
			\mathcal C_2&=4\lambda\bar\psi^2,\\
			\mathcal C_1&=-3M_*^4+3M_*^2\omega M_{\rm Pl}\bar\psi+4\lambda V,\\
			\mathcal C_0&=3M_*^4m_S^2L-\frac{12M_*^2\omega M_{\rm Pl} V}{\bar\psi}
			-\frac{8\lambda V^2}{\bar\psi^2} .\label{eq:hier-coeffs}
		\end{aligned}
	\end{equation}
	Here $V$ includes the constant that sets $V(f_a)=0$. At $\omega=\lambda=0$,
	Eq.~\eqref{eq:X_quadratic_C} reduces to $-3M_{\rm Pl}^4(X-m_S^2L)=0$.
	The derivative of the left-hand side with respect to $X$ is nonzero
	at the root. A nearby root therefore exists for sufficiently small
	couplings. Rationalising the quadratic formula gives this root in
	a form that stays finite as $\lambda\to0$,
	\begin{equation}
		X_{\rm GR}=\frac{2\mathcal C_0}{-\mathcal C_1+\sqrt{\Delta_C}},\qquad
		\Delta_C=\mathcal C_1^2-4\mathcal C_2\mathcal C_0,\qquad
		X_{\rm GR}\xrightarrow[\omega,\lambda\to0]{}m_S^2L .
		\label{eq:GR-connected-circular-root}
	\end{equation}
	For $L>0$ and vanishing couplings, $\Delta_C\to9M_{\rm Pl}^8$ and the denominator tends to $6M_{\rm Pl}^4$. We use the root $X_{\rm GR}$ while it is positive, $\Delta_C>0$ and the denominator is nonzero. The subscript identifies the root that we follow. As $\omega$ and $\lambda$ tend to zero with $\lambda\ne0$, the
	second root diverges as $3M_{\rm Pl}^4/(4\lambda\bar\psi^2)$.
	Only the first root recovers the angular velocity of the minimally
	coupled condensate, which we call the GR limit.
	
On the circular orbit, the squared angular velocity is a function of
the radius. Charge conservation then determines the radial motion.
We denote the fractional decrease in radius per e-fold by
$\nu=-\dot{\bar\psi}/(H\bar\psi)$. Differentiating
$Q_{\rm PQ}^2=a^6\bar\psi^4\dot{\bar\vartheta}^{\,2}$ with respect
to $N=\ln a$ along the orbit gives
	\begin{equation}
		\frac{\dd L}{\dd N}=-2\nu,\qquad
		\nu=\frac{3}{2+\dd\ln(\dot{\bar\vartheta}^{\,2})/\dd L},\qquad
		\dot{\bar\psi}_c=-\nu H\bar\psi .
		\label{eq:charge-slope}
	\end{equation}
	Here $\dot{\bar\psi}_c$ is the radial velocity required to follow the
	orbit, and the denominator in the expression for $\nu$ must be nonzero.
	Near a double root a small change in the radial-field equation in the circular approximation can change this
	slope appreciably. To check the two Friedmann equations against each
	other, we compare $\dot{\bar\psi}_c\,\dd H_c/\dd\bar\psi$ with
	$-D/(2M_*^2)$. The derivative of $H_c$ includes the variation of
	$\dot{\bar\vartheta}^{\,2}$ with $\bar\psi$ along the orbit.
	
	To compare the radial curvature terms we introduce
	\begin{equation}
		f_R=\frac{\omega\bar\psi}{M_{\rm Pl}},\qquad
		g_G=\frac{\lambda m_S^2\bar\psi^2}{M_{\rm Pl}^4},\qquad
		B(L)=L-1+e^{-L}=\frac{2V}{m_S^2\bar\psi^2}.
		\label{eq:normalized-couplings}
	\end{equation}
	The term $e^{-L}$ in $B$ comes from the additive constant in $V$.
	For $L>0$, $0<B<L$ and $\dd B/\dd L=1-e^{-L}$. Dividing
	Eq.~\eqref{eq:X_quadratic_C} by $2m_S^2M_{\rm Pl}^4$ gives
	\begin{equation}
		\begin{aligned}
		0={}g_G\left(\frac{2X}{m_S^2}-B\right)\left(\frac{X}{m_S^2}+B\right)
		+\frac32(1+2f_R)
		\left[L+2f_R(1-e^{-L})-(1+f_R)\frac{X}{m_S^2}\right].
		\end{aligned}
		\label{eq:factorized-obstruction}
	\end{equation}
	For $g_G=0$ this gives $X_{\rm GR}=m_S^2[L+2f_R(1-e^{-L})]/(1+f_R)$. With both couplings present we use Eq.~\eqref{eq:factorized-obstruction} to calculate the shift in angular velocity at fixed radius.\footnote{At $f_R=0$, keeping only the Gauss--Bonnet term in the circular equation gives $\dot{\bar\vartheta}^{\,2}=m_S^2 B/2$ and requires $|g_G|B^2\gg3L/2$. On that orbit, charge conservation in Eq.~\eqref{eq:charge-slope} gives $8H_c|\dot G|/M_{\rm Pl}^2=6|g_G|B^2/(2L-1+e^{-L})$. For $L>0$ this fraction then exceeds unity, whereas the Friedmann approximation in Eq.~\eqref{eq:reduced-geometry} requires it to be small.}
	
	\subsection{Conditions for following the orbit near GR}
	\label{sec:orbit-conditions}
	Equation~\eqref{eq:GR-connected-circular-root} gives the squared
	angular velocity at each radius, and charge conservation gives
	the corresponding radial velocity $\dot{\bar\psi}_c$ in Eq.~\eqref{eq:charge-slope}.
	We now check this motion against the radial equation~\eqref{eq:radial_eom}
	and the two Friedmann equations~\eqref{eq:first_friedmann}
	and~\eqref{eq:second_friedmann}.
	
	The radial-field equation in Eq.~(\ref{eq:radial_eom}) allows us to
quantify the corrections to the circular approximation
arising from the time evolution of the condensate radius.
	\begin{equation}
		\bar\psi\dot{\bar\vartheta}^{\,2}
		=V_{,\bar\psi}-F'R-G'\mathcal G+\ddot{\bar\psi}+3H\dot{\bar\psi}.
	\end{equation}
	Circular motion at nonzero angular velocity requires an inward force,
	\mbox{$V_{,\bar\psi}-F'R-G'\mathcal G>0$}. The radial kinetic energy must be
	small compared with the angular kinetic energy, and the radial
	acceleration and Hubble friction must each be small compared with
	the inward force. Sufficient conditions are
	\begin{equation}
		\frac{\dot{\bar\psi}^{\,2}}{\bar\psi^2\dot{\bar\vartheta}^{\,2}}\ll1,
		\qquad
		\frac{|\ddot{\bar\psi}|+3H|\dot{\bar\psi}|}
		     {V_{,\bar\psi}-F'R-G'\mathcal G}\ll1 .
		\label{eq:radial-hierarchy}
	\end{equation}
	The second ratio bounds the fractional error in the squared angular
	velocity relative to its force-balance value. In the first Friedmann
	equation we compare the neglected terms with $3M_*^2H^2$. In the
	second we compare the correction to the coefficient of $\dot H$
	with $M_*^2$ and the corrections to the source with the angular
	contribution $\bar\psi^2\dot{\bar\vartheta}^{\,2}$. The resulting bounds on
	the Friedmann constraint and the acceleration equation are, respectively,
	\begin{equation}
		\begin{gathered}
		\frac{\dot{\bar\psi}^{\,2}}{6M_*^2H^2}
		+\frac{2|\dot F|}{M_*^2H}+\frac{8H|\dot G|}{M_*^2}\ll1, \\
		\frac{\dot{\bar\psi}^{\,2}+2|\ddot F-H\dot F|+8H^2|\ddot G-H\dot G|}
		     {\bar\psi^2\dot{\bar\vartheta}^{\,2}}\ll1, \\
             \frac{8H|\dot G|}{M_*^2}\ll1,
		\end{gathered}
		\label{eq:metric-hierarchy}
	\end{equation}
	The approximate geometry must also reproduce the radial force.
	At the same instantaneous radius and angular velocity, we compare
	the exact curvatures with $R_c$ and $\mathcal G_c$ in
	Eq.~\eqref{eq:reduced-geometry} by requiring
	\begin{equation}
		\frac{|F'||R-R_c|+|G'||\mathcal G-\mathcal G_c|}
		     {\bar\psi\dot{\bar\vartheta}^{\,2}}\ll1 .
		\label{eq:force-curvature-hierarchy}
	\end{equation}
	These bounds suffice for the circular approximation without relying
	on cancellations between the corrections.
	
	To evaluate these conditions, we start from the condensate-dominated
	solution of Sec.~\ref{sec:thermo-pure-GR} with $\omega=\lambda=0$.
	We neglect the radiation density and pressure in this regime and use
	a subscript zero for quantities evaluated on this solution. Substituting $\dot{\bar\vartheta}_0^{\,2}=m_S^2L$ in Eqs.~\eqref{eq:charge-slope} and \eqref{eq:reduced-geometry} gives
	\begin{equation}
		\nu_0=\frac{3L}{2L+1},\qquad
		H_0^2=\frac{m_S^2\bar\psi^2(2L-1+e^{-L})}{6M_{\rm Pl}^2},\qquad
		\dot H_0=-\frac{m_S^2\bar\psi^2L}{2M_{\rm Pl}^2}.
		\label{eq:hierarchy-gr-orbit}
	\end{equation}
	Using $\dd L/\dd N=-2\nu_0$ to differentiate $H_0^2$ yields $\dd H_0^2/\dd N=2\dot H_0$, so both reduced metric equations give the same expansion. Using the radial frequency from
	Eq.~\eqref{eq:gr-radial-frequency}, we find for $L\gg1$
	\begin{equation}
		\frac{H_0^2}{m_{\rm eff}^2}\simeq\frac{\bar\psi^2}{12M_{\rm Pl}^2},
		\qquad
		\frac{\dot{\bar\psi}_0^{\,2}}{\bar\psi^2 \dot{\bar\vartheta}_0^{\,2}}\simeq\frac{3\bar\psi^2}{4M_{\rm Pl}^2},
		\qquad
		\frac{\dot{\bar\psi}_0^{\,2}}{6M_{\rm Pl}^2 H_0^2}\simeq\frac{3\bar\psi^2}{8M_{\rm Pl}^2}.
		\label{eq:hierarchy-gr-errors}
	\end{equation}
	The radial acceleration and Hubble friction are also small on this orbit. Differentiating $\dot{\bar\psi}=-\nu H\bar\psi$ gives $\ddot{\bar\psi}/(\bar\psi H^2)=-\dd\nu/\dd N+\nu^2-\nu\dot H/H^2$. In standard axiogenesis, $\dd\nu_0/\dd N=-18L/(2L+1)^3$ and $-\dot H_0/H_0^2=3L/(2L-1+e^{-L})$. Thus $|\ddot{\bar\psi}_0|$ and $3H_0|\dot{\bar\psi}_0|$ are at most of order $\bar\psi H_0^2$, compared with $\bar\psi m_S^2L$ for the leading radial force. A condensate at $\bar\psi\ll M_{\rm Pl}$ that starts close to the minimum with small free oscillations therefore satisfies Eq.~\eqref{eq:radial-hierarchy} in this limit.
	
	We next compare the magnitudes of $-6H\dot F$ and $-24H^3\dot G$
	in the first Friedmann equation~\eqref{eq:first_friedmann} with
	$3M_{\rm Pl}^2H_0^2$. Since $\dot F=\omega M_{\rm Pl}\dot{\bar\psi}$ and
	$\dot G=\lambda \dot{\bar\psi}/\bar\psi$, each term already contains one power
	of a curvature coupling. To first order in $\omega$ and $\lambda$,
	we can therefore use the Hubble rate $H_0$ and radial velocity
	$\dot{\bar\psi}_0$ of the minimally coupled solution in these terms. Substituting
	$\dot{\bar\psi}_0=-\nu_0H_0\bar\psi$ gives
	\begin{equation}
		\frac{2|\dot F|}{M_{\rm Pl}^2H_0}=2\nu_0|f_R|\simeq3|f_R|,
		\qquad
		\frac{8H_0|\dot G|}{M_{\rm Pl}^2}
		=\frac{4L(2L-1+e^{-L})}{2L+1}|g_G|\simeq4L|g_G| .
		\label{eq:hierarchy-constraint-scaling}
	\end{equation}
	The second of these ratios also gives the correction to the coefficient of $\dot H$. To find how the couplings change the source in the acceleration equation, we differentiate $\dot F$ and $\dot G$ and find
	\begin{align}
		\ddot F-H\dot F
		&=FH^2\left[-\frac{\dd\nu}{\dd N}+\nu^2+
		\left(1-\frac{\dot H}{H^2}\right)\nu\right],\nonumber\\
		\ddot G-H\dot G
		&=\lambda H^2\left[-\frac{\dd\nu}{\dd N}+
		\left(1-\frac{\dot H}{H^2}\right)\nu\right].
		\label{eq:hierarchy-coupling-accelerations}
	\end{align}
	At large $L$ the first bracket approaches $6$ and the second approaches $15/4$. Equation~\eqref{eq:hierarchy-gr-orbit} then gives $2|\ddot F-H_0\dot F|/(\bar\psi^2\dot{\bar\vartheta}_0^{\,2})\simeq4|f_R|$ for the Ricci term and $8H_0^2|\ddot G-H_0\dot G|/(\bar\psi^2\dot{\bar\vartheta}_0^{\,2})\simeq(10/3)L|g_G|$ for the Gauss--Bonnet term.
	
	To find the change in angular velocity at fixed radius, we expand
	Eq.~\eqref{eq:factorized-obstruction} about the GR solution
	$\dot{\bar\vartheta}^{\,2}=m_S^2L$. To first order in $f_R$ and $g_G$,
	the GR-connected circular orbit satisfies
	\begin{equation}
		\frac{\dot{\bar\vartheta}^{\,2}}{m_S^2}\simeq L+(2-L-2e^{-L})f_R+
		\frac23(2L-1+e^{-L})(L+1-e^{-L})g_G .
		\label{eq:weak-root-shift}
	\end{equation}
	For $\bar\psi\gg f_a$, the fractional correction to the standard
	axiogenesis result $\dot{\bar\vartheta}^{\,2}=m_S^2L$ is of order $|f_R|+L|g_G|$. The same
	two combinations control the curvature corrections to the Friedmann
	equations. Combining these estimates with Eq.~\eqref{eq:hierarchy-gr-errors},
	we obtain a sufficient range of radii and couplings in which the
	radial kinetic energy is subleading and the curvature couplings give
	only small corrections to the angular velocity and expansion rate
	of standard axiogenesis as
	\begin{equation}
		 { f_a\ll\bar\psi\ll M_{\rm Pl},\qquad |f_R|\ll1,\qquad L|g_G|\ll1 .}
		\label{eq:paper-hierarchy}
	\end{equation}
	
	To compare the condensate radius with its value in standard
	axiogenesis, we solve the charge relation on the GR-connected circular orbit,
	$a^6\bar\psi^4\dot{\bar\vartheta}^{\,2}=Q_{\rm PQ}^2$, at the same $a$ and
	$Q_{\rm PQ}$ in both models. At zero coupling we have that $\dd(\bar\psi^4m_S^2L)/\dd L=m_S^2\bar\psi^4(2L+1)>0$, so a nearby radius solves the charge equation for sufficiently small couplings. Since the root is simple, $\dd(\dot{\bar\vartheta}^{\,2})/\dd L\to m_S^2$ along this orbit. Equation~\eqref{eq:charge-slope} then gives $\dot{\bar\psi}_c/(H\bar\psi)\to-3L/(2L+1)$, as on the GR orbit.
	
	We next examine how the curvature couplings affect the response of
	the condensate to a radial displacement. For the linear Ricci
	coupling, a small field radius suppresses
	$F/M_{\rm Pl}^2=\omega\bar\psi/M_{\rm Pl}$, while its derivative
	$F'/M_{\rm Pl}=\omega$ can still be of order unity. This derivative
	enters the coupling between the radial acceleration and $\dot H$. Eliminating $\dot H$ from the acceleration equations for $\mathcal Z\ne0$ gives a coefficient $1+6\mathcal K^2/\mathcal Z$ multiplying $\ddot{\bar\psi}$ (Sec.~\ref{sec:cosmological-background}). Near GR, $\mathcal Z\simeq M_{\rm Pl}^2$ and $\mathcal K/M_{\rm Pl}=\omega+4\lambda H^2/(M_{\rm Pl}\bar\psi)$. At large $L$ the stronger conditions $|\omega|\ll1$ and $L|g_G|\ll\bar\psi/M_{\rm Pl}$ are enough to make this mixing small. Varying the radius gives the squared radial frequency $V''+3\dot{\bar\vartheta}^{\,2}-F''R-G''\mathcal G$. When the geometry responds to the displacement, both acceleration equations enter its evolution.
	
	Finally, we note that the Gauss-Bonnet coupling contributes to the Friedmann constraint
	even during nearly circular motion. As the condensate radius evolves,
	the logarithmic coupling gives $\dot G=\lambda\dot{\bar\psi}/\bar\psi$.
	The first Friedmann equation~\eqref{eq:first_friedmann} then takes
	the form
	\begin{equation}
		3M_*^2H^2
		= V+\frac12\bar\psi^2 \dot{\bar\vartheta}^{\,2}+\frac12\dot{\bar\psi}^{\,2}
		-6H\dot F
		\underbrace{-24\lambda H^4
			\frac{\dd\ln\bar\psi}{\dd\ln a}}_{-24H^3\dot G}.
		\label{eq:hierarchy-full-constraint}
	\end{equation}
	To compare the Gauss-Bonnet term directly with the Einstein-Hilbert
	term we set $\omega=0$ so that $M_*^2\to M_{\rm Pl}^2$. Their ratio in
	the Friedmann constraint is
	\begin{equation}
	\frac{|24H^3\dot G|}{3M_{\rm Pl}^2H^2}
	= 8|\lambda|\,\frac{H^2}{M_{\rm Pl}^2}
	\left|\frac{\dd\ln\bar\psi}{\dd\ln a}\right|.
	\end{equation}
	On the weakly coupled solution at $L\gg1$,
	Eq.~\eqref{eq:hierarchy-constraint-scaling} gives
	$8H|\dot G|/M_{\rm Pl}^2\simeq 4L|g_G|$. Thus, even for
	$\bar\psi\ll M_{\rm Pl}$, the Gauss--Bonnet contribution is small
	compared with the Einstein--Hilbert term only for $L|g_G|\ll1$.
	It still contributes to $H$ at first order in $\lambda$.
	We can now check whether it is consistent to neglect $-24H^3\dot G$
	in the first Friedmann equation while keeping the Gauss--Bonnet term
	in the radial equation. At $L\gg1$, the Gauss--Bonnet-dominated
	solution $\dot{\bar\vartheta}^{\,2}\simeq m_S^2 B/2$ of Eq.~\eqref{eq:factorized-obstruction}
	requires $L|g_G|\gg1$. Evaluating the discarded term on this same
	solution using Eqs.~\eqref{eq:reduced-geometry} and
	\eqref{eq:charge-slope} gives
	\begin{equation}
	\frac{24H_c^3|\dot G|}{3M_{\rm Pl}^2H_c^2}
	\simeq 3L|g_G| \gg 1 .
	\end{equation}
	The discarded term would therefore exceed the Einstein--Hilbert
	contribution. We must therefore include $-24H^3\dot G$ in the first Friedmann
	equation in this regime, even for $\bar\psi\ll M_{\rm Pl}$.
	
	\section{Thermal history of the baryon asymmetry}\label{sec:thermal}\label{sec:thermodynamic-history}
	
	We now ask how the curvature couplings change the baryon asymmetry that
	survives as the plasma cools. At a given temperature, a change in the
	angular velocity $\dot{\bar\vartheta}$ of the condensate shifts
	the baryon abundance favoured by reactions in the plasma. A change in
	the Hubble rate alters the time available for those reactions to bring
	the abundance towards its stationary value before baryon number freezes
	out. We describe the plasma as a
	thermal bath at temperature $T$. We neglect the contribution of chemical
	potentials to its energy density and pressure, as well as thermal
	corrections to the radial force on $\bar\psi$.
	
	\subsection{Condensate domination}\label{sec:thermodynamic-quantities}
	We normalise the scale factor to unity today, so $N=\ln a$ vanishes at the present epoch. The functions $g_*(T)$ and $g_{*s}(T)$ represent the number of effective degrees of freedom contributing to the energy and entropy densities of the bath. We take the comoving entropy of the thermal bath to be conserved.
	Its temperature then satisfies
	\begin{align}
		\rho_R&=\frac{\pi^2}{30}g_*T^4,\quad
		s=\frac{2\pi^2}{45}g_{*s}T^3,\quad s a^3=\mathrm{constant},
		\label{eq:thermo-rho-s}
	\end{align}
	and
	\begin{align}
		T(a)&=T_i\frac{a_i}{a}\left[\frac{g_{*s}(T_i)}{g_{*s}(T)}\right]^{1/3},
		\qquad \dot T=-HT\left(1+\frac13\frac{\dd\ln g_{*s}}{\dd\ln T}\right)^{-1},
		\label{eq:thermo-temperature-clock}
	\end{align}
	where $T_i$ is the plasma temperature at the initial scale factor $a_i$.
	For constant $g_{*s}$, the temperature falls as $T=T_i a_i/a$.
	The relation between $T$ and $a$ also holds during condensate domination. As the temperature falls below the mass of a particle species in thermal
	equilibrium, its abundance decreases, reducing its contributions to both
	$g_*$ and $g_{*s}$. The equilibrium relations $Ts=\rho_R+p_R$ and
	$\dd p_R/\dd T=s$ give $\dd\rho_R=T\,\dd s$. Conservation of comoving
	entropy therefore gives $\dot\rho_R+3H(\rho_R+p_R)=0$. We use $p_R=\rho_R/3$ in the ideal radiation limit. When $M_*^2=M_{\rm Pl}^2+2F$ varies, we characterise the expansion directly by the effective equation of state $w_{\rm eff}=-1-2\dot H/(3H^2)$, which includes the effects of the curvature-coupling terms $-6H\dot F-24H^3\dot G$ in the Friedmann equation.
	
	For a species with net number density $n_A$, the evolution equation is
	$\dot n_A+3Hn_A=C_A$, where $C_A$ is the net production rate per unit
	physical volume. During adiabatic expansion, the entropy density obeys
	$\dot s+3Hs=0$. The expansion terms therefore cancel when we
	differentiate the yield $Y_A=n_A/s$, giving $\dot Y_A=C_A/s$.
	For the rotating condensate, $q_{\rm PQ}=\bar\psi^2\dot{\bar\vartheta}$ and
	$Y_{\rm PQ}=q_{\rm PQ}/s$. The fractional rate of change of its yield is
	therefore $\dot Y_{\rm PQ}/Y_{\rm PQ}=C_{\rm PQ}/q_{\rm PQ}$, where
	$C_{\rm PQ}$ accounts for charge exchange with the plasma. We can treat
	the PQ yield as constant throughout the interval from $t_i$ to $t_f$
	provided that
	\begin{equation}
		\int_{t_i}^{t_f}
		\left|\frac{C_{\rm PQ}}{q_{\rm PQ}}\right|\,\dd t \ll 1 .
		\label{eq:thermo-charge-loss-criterion}
	\end{equation} 
	If the plasma produces entropy, the comoving entropy grows and dilutes
	the yield. In this case $\dot Y_A=C_A/s-Y_A(\dot s+3Hs)/s$.
	
	In standard axiogenesis the conserved yield fixes both the radius and the angular velocity at a given temperature. As the condensate follows the minimum of its effective potential, the radial-field equation in the circular
approximation gives  $\dot{\bar\vartheta}^{\,2}=m_S^2L$. Using $q_{\rm PQ}=\bar\psi^2\dot{\bar\vartheta}$
	and $\bar\psi^2=f_a^2e^L$, we obtain
	$|q_{\rm PQ}|=m_Sf_a^2e^L\sqrt{L}$. Equating this expression to $|Y_{\rm PQ}|s(T)$ and squaring gives $(2L)e^{2L}=2Y_{\rm PQ}^2s^2/(m_S^2f_a^4)$. The left-hand side increases with $L>0$, so a nonzero charge gives a unique solution,
	\begin{equation}
		L_0(T)=\frac12 W_0\!\left(\frac{2Y_{\rm PQ}^2s(T)^2}{m_S^2f_a^4}\right),
		\quad \bar\psi_0^2=f_a^2e^{L_0},\quad
		\dot{\bar\vartheta}_0=\operatorname{sgn}(Y_{\rm PQ})m_S\sqrt{L_0},
		\label{eq:thermo-GR-temperature-solution}
	\end{equation}
	where $W_0$ denotes the principal branch of the Lambert function. The subscript $0$ denotes the solution for standard axiogenesis ($\omega=\lambda=0$), including the vacuum offset in the tuned potential. We compare the full condensate and radiation energy densities through $\mathcal R=\rho_{\rm PQ}/\rho_R$. The standard expansion rate satisfies $H_0/H_{\rm RD}=\sqrt{1+\mathcal R}$, where $H_{\rm RD}^2=\rho_R/(3M_{\rm Pl}^2)$. While the condensate follows its radial minimum, Eq.~\eqref{eq:pheno-circular-history} gives its energy density to leading adiabatic order.
	We take the thermal degrees of freedom to be constant and neglect energy transfer between the condensate and radiation. Radiation then dilutes as $a^{-4}$. Using the condensate equation of state from Eq.~\eqref{eq:GR-tracking-control}, the two continuity equations give
	\begin{equation}
		\frac{\dd\ln\mathcal R}{\dd N}
		= 1-3w_{\rm PQ}
		= \frac{2(L-2+2e^{-L})}{2L-1+e^{-L}} .
		\label{eq:thermal-ratio-maximum}
	\end{equation}
	At large radius the condensate dilutes more slowly than radiation, so $\mathcal R$ grows. As the radius decreases, the numerator vanishes at $L_*\simeq1.59362$, where $w_{\rm PQ}=1/3$. At smaller radii the
	condensate dilutes faster than radiation, so $\mathcal R$ falls.
	The maximum value $\mathcal R(L_*)$ therefore determines whether the condensate dominates. For an evolution that starts and ends in radiation domination, $\mathcal R(L_*)>1$ gives two times at which $\rho_{\rm PQ}=\rho_R$, with condensate domination between them. For $\mathcal R(L_*)=1$ the densities agree only at the maximum, and for $\mathcal R(L_*)<1$ radiation dominates throughout. Appendix~\ref{app:thermodynamic-details} gives the PQ charge required to reach equality. When the thermal degrees of freedom vary or the curvature couplings appreciably change the expansion, the equality times follow from the coupled background equations. 
	
\begin{figure}[!ht]
		\centering\includegraphics[width=.96\linewidth]{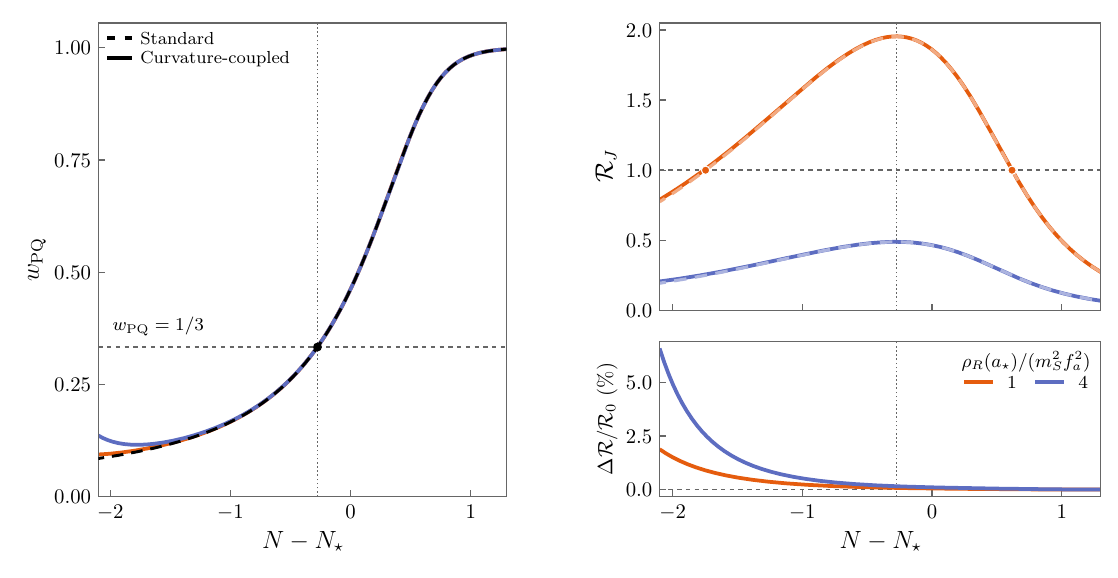}
		\caption{Condensate equation of state $w_{\rm PQ}$ (left) and
			condensate-to-radiation density ratio $\mathcal R_J$ (upper right)
			in standard axiogenesis (dashed) and curvature-coupled axiogenesis
			(solid). We fix the comoving PQ charge and take
			$\rho_R(a_\star)/(m_S^2f_a^2)=1$ (orange) and $4$ (blue).
			The scale factor $a_\star$ is the same for all curves and corresponds
			to $\bar\psi_0=\sqrt{e}\,f_a$ in standard axiogenesis. The horizontal
			axis shows $N-N_\star=\ln(a/a_\star)$. Both radiation densities give
			the same $w_{\rm PQ}$ in standard axiogenesis. The vertical dotted
			line marks the maximum of the standard density ratio, where
			$w_{\rm PQ}=1/3$. The lower right panel shows the percentage
			change $100(\mathcal R_J-\mathcal R_0)/\mathcal R_0$.
			We use $f_a/M_{\rm Pl}=10^{-3}$, $\omega=0.1$ and
			$\lambda m_S^2/M_{\rm Pl}^2=0.05$, and evaluate the curvature
			corrections to first order.}
		\label{fig:gr-history}
	\end{figure}

	Figure~\ref{fig:gr-history} compares standard axiogenesis with the
	curvature-coupled model. In both cases we define the condensate density
	and pressure by writing the Friedmann equations with $M_*^2$ multiplying
	the geometric terms. This gives
	\begin{align}
		\rho_{\rm PQ} &= 3M_*^2H^2-\rho_R,
		& \mathcal R_J &= \frac{\rho_{\rm PQ}}{\rho_R},
		\label{eq:thermal-jordan-ratio}\\
		p_{\rm PQ} &= -M_*^2(2\dot H+3H^2)-p_R,
		& w_{\rm PQ} &= \frac{p_{\rm PQ}}{\rho_{\rm PQ}} .
		\label{eq:thermal-jordan-pressure}
	\end{align}
	At fixed temperature and PQ charge density, let $\mathcal R_0$ be the
	ratio $\mathcal R$ on the standard solution. To first order in the
	curvature couplings, Eq.~\eqref{eq:first_friedmann} gives
	\begin{equation}
		\mathcal R_J-\mathcal R_0
		\simeq -\frac{6H_0\dot F+24H_0^3\dot G}{\rho_R}.
		\label{eq:thermal-jordan-ratio-shift}
	\end{equation}
	We evaluate the terms linear in the couplings along
	the GR orbit. In particular, $\dot F=F'(\bar\psi_0)\dot{\bar\psi}_0$
	and $\dot G=G'(\bar\psi_0)\dot{\bar\psi}_0$ at this order.
	
	For the positive curvature couplings shown in Fig.~\ref{fig:gr-history},
	both $F$ and $G$ decrease as the condensate radius contracts. The
	curvature terms therefore increase the condensate contribution to the
	first Friedmann equation. For the lower radiation density, the
	condensate overtakes radiation slightly earlier than in standard
	axiogenesis. For the higher radiation density, radiation dominates
	throughout the interval shown. The change in $w_{\rm PQ}$ is largest
	at the beginning of the interval and is more pronounced for the higher
	radiation density.
	At large $L$ the condensate density falls approximately as $a^{-3}$, with a logarithmic correction from the slow change in $\dot{\bar\vartheta}$. Near the vacuum, $\bar\psi\simeq f_a$, charge conservation gives $\dot{\bar\vartheta}\propto a^{-3}$ and $\rho_{\rm PQ}\propto a^{-6}$. With constant thermal degrees of freedom, condensate domination would then give $H\propto T^{3/2}$ and $H\propto T^3$ in the two limits, respectively. We denote the temperature at the first equality by $T_{\rm MD}$. Since the transition to kination is continuous, we use a reference temperature $T_{\rm KD}$ at which $0<L(T_{\rm KD})=L_{\rm KD}\ll1$. If $\mathcal R(T_{\rm KD})>1$, the condensate still dominates there. The ratio then falls approximately as $a^{-2}$ and radiation catches up at $T\simeq T_{\rm KD}/\sqrt{\mathcal R(T_{\rm KD})}$. Appendix~\ref{app:thermodynamic-details} gives the corresponding expression when the thermal degrees of freedom vary. A comparison with nucleosynthesis requires $H/H_{\rm RD}$ from the evolving densities over the temperature range of the bound.
		
	\subsection{Stationary baryon abundance}\label{sec:pheno-chemical-potential}
	Through the QCD and weak anomalies, the rotating condensate can bias reactions in the plasma even on FLRW, where the gravitational Pontryagin density vanishes at the background level \cite{Co:2019wyp,Domcke:2020kcp}. We normalise the QCD anomaly of $\bar\vartheta$ to unity and write $c_W$ for its weak anomaly in this convention. Even for $c_W=0$, quark interactions and electroweak sphalerons in the plasma can convert the QCD bias into baryon number. For $|\dot{\bar\vartheta}|/T\ll1$, the stationary baryon density and yield to first order in the angular velocity are
	\begin{equation}
		n_B^{\rm eq}=\kappa_B\dot{\bar\vartheta}\,T^2,\qquad
		Y_B^{\rm eq}=\frac{45\kappa_B}{2\pi^2g_{*s}}\frac{\dot{\bar\vartheta}}{T}
		=\kappa_BY_{\rm PQ}\frac{T^2}{\bar\psi^2}.
		\label{eq:pheno-equilibrium-yield}
	\end{equation}
	Here $\kappa_B$ is the dimensionless coefficient relating the angular
	velocity of the condensate to the stationary baryon density. To calculate
	it, we solve for the chemical potentials in the plasma and sum the net
	baryon densities of the quark species. With our normalisation of the PQ field, $\kappa_B$ coincides with the
	coefficient $c_B$ in Ref.~\cite{Co:2019wyp}. The product $\kappa_B\dot{\bar\vartheta}$ then fixes the sign of the stationary asymmetry. We take the conserved plasma charges to vanish. The baryon density approaches this value while the reactions that change it act faster than the background evolves.
	Appendix~\ref{app:thermal-transport} gives the one-generation calculation in the electroweak-symmetric phase. If the up-type Yukawa reactions are much slower than both the down-type Yukawa reactions and the strong sphalerons, $\kappa_B=(27-32c_W)/210$. Interchanging the up- and down-type rates gives $(21-32c_W)/210$, in agreement with the two limits in Eq.~(S31) of Ref.~\cite{Co:2019wyp}. Even at the stationary baryon density the plasma can continue to draw charge from the condensate. 
	
	To justify a constant PQ yield we therefore check the cumulative loss in Eq.~\eqref{eq:thermo-charge-loss-criterion}, which can be appreciable even when the instantaneous baryon fraction is small.
	To find where the stationary yield reaches its maximum, we substitute the GR charge solution into Eq.~\eqref{eq:pheno-equilibrium-yield} and hold $g_{*s},\kappa_B,Y_{\rm PQ}$ constant. Its logarithmic slope is
	\begin{equation}
		\frac{d\ln |Y_B^{\rm eq}|}{dN}=-2+\frac{6L}{2L+1}
		=\frac{2(L-1)}{2L+1}.
		\label{eq:pheno-equilibrium-slope}
	\end{equation}
	At large radius $|Y_B^{\rm eq}|$ grows approximately as $a$, while near the vacuum it falls as $a^{-2}$. For $\kappa_BY_{\rm PQ}\ne0$ it reaches its maximum at $L=1$. Since the radius decreases with expansion, the condensate fraction has already begun to fall from its maximum at $L=L_*>1$ when the stationary baryon abundance peaks.
	
	\subsection{Curvature corrections}\label{sec:pheno-FG-response}
	We compare the stationary baryon yield with its value in standard
	axiogenesis at the same temperature, plasma composition and surviving
	PQ charge density. The Ricci and Gauss--Bonnet couplings shift the
	radius and hence the angular velocity
	$\dot{\bar\vartheta}=q_{\rm PQ}/\bar\psi^2$.
	Equation~\eqref{eq:pheno-equilibrium-yield} then gives
	\begin{equation}
	\frac{Y_B^{\rm eq}}{(Y_B^{\rm eq})_0}
	=\frac{\bar\psi_0^2}{\bar\psi^2}
	=e^{-(L-L_0)} .
	\end{equation}
	To calculate the shift $\delta L=L-L_0$, we use Circularity condition
	and charge conservation. The curvature forces are already linear in the
	couplings, so we evaluate them on the standard solution. To this order,
	\begin{equation}
		\dot{\bar\vartheta}^{\,2}\simeq
		m_S^2L-\frac{F'_0R_0+G'_0\mathcal G_0}{\bar\psi_0},
		\qquad
		\dot{\bar\vartheta}^{\,2}e^{2L}
		=\dot{\bar\vartheta}_0^{\,2}e^{2L_0}.
		\label{eq:pheno-curvature-force}
	\end{equation}
	Here $F'_0$ and $G'_0$ are the radial derivatives at $\bar\psi_0$.
	Using $\dot{\bar\vartheta}_0^{\,2}=m_S^2L_0$ to eliminate the angular
	velocity gives
	\begin{equation}
		L_0e^{-2\delta L}\simeq L_0+\delta L
		-\frac{F'_0R_0+G'_0\mathcal G_0}{m_S^2\bar\psi_0}.
	\end{equation}
	Expanding the exponential to first order yields
	\begin{equation}
		\delta L=\frac{F'_0R_0+G'_0\mathcal G_0}
			{m_S^2\bar\psi_0(2L_0+1)},\qquad
		\delta\ln|Y_B^{\rm eq}|=-\delta L .
	\end{equation}
	We evaluate the two couplings in Eq.~\eqref{eq:normalized-couplings}
	at $\bar\psi_0$ and express the radiation density in units of
	$m_S^2\bar\psi_0^2/2$,
	\begin{equation}
		f_{R0}=\frac{\omega\bar\psi_0}{M_{\rm Pl}},\qquad
		g_{G0}=\frac{\lambda m_S^2\bar\psi_0^2}{M_{\rm Pl}^4},\qquad
		r_0=\frac{2\rho_R}{m_S^2\bar\psi_0^2}.
		\label{eq:pheno-dimensionless-FG}
	\end{equation}
	For ideal radiation, the leading GR equations give
	\[
		\begin{aligned}
			6M_{\rm Pl}^2H_0^2&=m_S^2\bar\psi_0^2(2L_0-1+e^{-L_0}+r_0),\\
			6M_{\rm Pl}^2\dot H_0&=-m_S^2\bar\psi_0^2(3L_0+2r_0).
		\end{aligned}
	\]
	Substituting into the FLRW curvature invariants gives
	\begin{equation}
		\begin{aligned}
			R_0&=\frac{m_S^2\bar\psi_0^2}{M_{\rm Pl}^2}(L_0-2+2e^{-L_0}),\\
			\mathcal G_0&=-\frac{2m_S^4\bar\psi_0^4}{3M_{\rm Pl}^4}
				(2L_0-1+e^{-L_0}+r_0)(L_0+1-e^{-L_0}+r_0).
		\end{aligned}
		\label{eq:thermal-gr-curvatures}
	\end{equation}
	The Ricci and Gauss--Bonnet contributions to the stationary yield are therefore
	\begin{equation}
		\delta\ln|Y_B^{\rm eq}|=A_F f_{R0}+A_G g_{G0},
		\label{eq:pheno-FG-linear-response}
	\end{equation}
	where
	\begin{equation}
		\begin{aligned}
			A_F&=\frac{2-L_0-2e^{-L_0}}{2L_0+1},\\
			A_G&=\frac{2(2L_0-1+e^{-L_0}+r_0)(L_0+1-e^{-L_0}+r_0)}{3(2L_0+1)}.
		\end{aligned}
	\end{equation}
	For the Ricci coupling, the change in the yield follows the trace of the stress tensor. Ideal radiation has zero trace and makes no contribution to $R_0$. At $L_*$ the condensate also has $w_{\rm PQ}=1/3$, so $R_0$ vanishes and the Ricci coefficient $A_F$ changes sign. The Standard Model plasma has a nonzero trace through the electroweak crossover~\cite{LaineMeyer2015}. If the two components are separately conserved in GR, the density ratio is stationary when $w_{\rm PQ}=p_R/\rho_R$, whereas $R_0$ vanishes when $\rho_{\rm PQ}-3p_{\rm PQ}+\rho_R-3p_R=0$. The maximum of the density ratio and the sign change of the Ricci correction can therefore occur at different temperatures.
	
\begin{figure}[!ht]
		\centering\includegraphics[width=.96\linewidth]{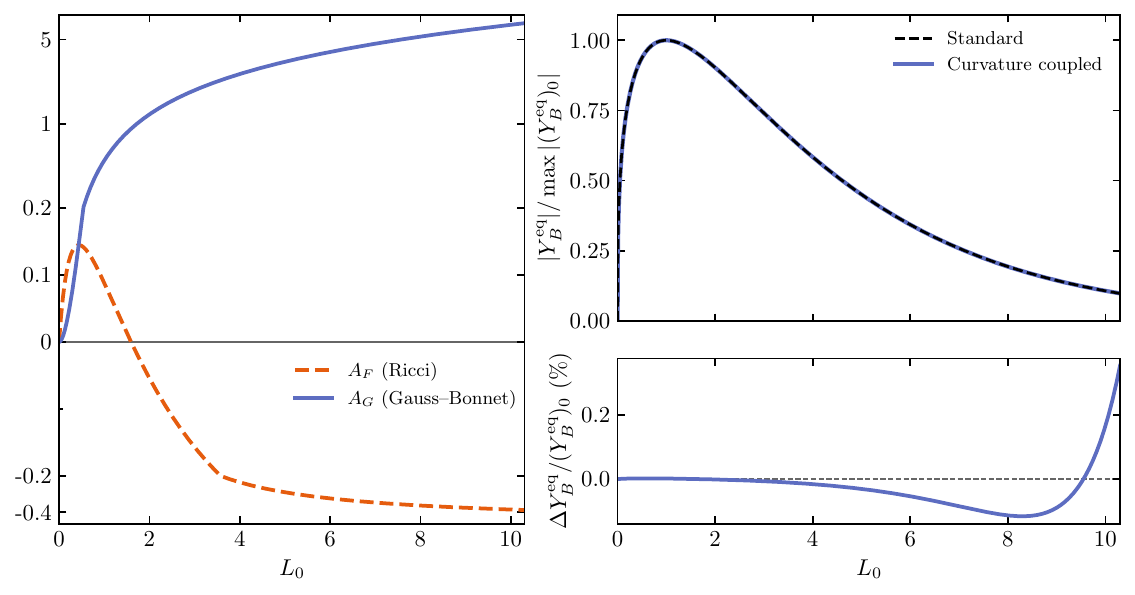}
		\caption{Curvature corrections to the stationary baryon yield in the
			limit $r_0\to0$. The left panel shows the Ricci and Gauss--Bonnet
			coefficients $A_F$ and $A_G$ in Eq.~\eqref{eq:pheno-FG-linear-response}. Its vertical
			scale is linear between $-0.2$ and $0.2$ and logarithmic outside this
			range. The upper right panel compares standard axiogenesis (dashed)
			with the first-order result for $f_a/M_{\rm Pl}=10^{-3}$, $\omega=0.1$
			and $\lambda m_S^2/M_{\rm Pl}^2=0.05$ (solid). Both yields are
			normalised to the peak of the standard yield. The lower right panel
			shows the percentage change relative to the standard yield at each
			$L_0$. The radius decreases from right to left as the Universe expands.}
		\label{fig:thermal-response}
	\end{figure}

	Radiation enters $\mathcal G_0$ even in the ideal limit, and $A_G$ is positive for $L_0>0$ and $r_0\ge0$. At large field and negligible radiation the two coefficients approach $(2-L_0)/(2L_0+1)$ and $2(2L_0-1)(L_0+1)/[3(2L_0+1)]$, respectively. Figure~\ref{fig:thermal-response} shows how the two curvature couplings
	change the stationary baryon yield. At the largest radius shown,
	$L_0=10.3$, the Gauss--Bonnet contribution outweighs the negative Ricci
	contribution and raises $|Y_B^{\rm eq}|$ by $0.35\%$ relative to
	standard axiogenesis. As the radius decreases, the Ricci contribution
	becomes larger in magnitude, and the yield falls below the standard
	value by up to $0.12\%$ near $L_0=8.3$. By the time the standard yield
	reaches its maximum at $L_0=1$, the two yields differ by only
	$0.0015\%$.
	As the condensate contracts, the Gauss--Bonnet enhancement initially falls faster than the magnitude of the Ricci correction because it carries an extra power of $\bar\psi_0$. The curve reaches its minimum when the two slopes cancel. As $w_{\rm PQ}$ approaches $1/3$, the Ricci suppression weakens faster, so the total correction becomes positive again while the Ricci term is still negative.
    
	Curvature also changes the expansion rate, which determines how long
	the plasma spends at a given temperature. At fixed charge density, the
	sum of the potential and rotational energies is stationary at the GR
	radius, since $V'(\bar\psi_0)-q_{\rm PQ}^2/\bar\psi_0^3=0$.
	At leading adiabatic order the change in this sum is therefore quadratic
	in the radial displacement. At fixed $T$, $\rho_R$ also stays constant.
	To first order, the Friedmann constraint gives
	\[
		6M_{\rm Pl}^2H_0^2\,\delta\ln H
		=-6H_0^2F-6H_0\dot F-24H_0^3\dot G .
	\]
	On the GR orbit, charge conservation gives
	$\dot{\bar\psi}_0/\bar\psi_0=-3H_0L_0/(2L_0+1)$.
	Substituting $\dot F=\omega M_{\rm Pl}\dot{\bar\psi}_0$ and
	$\dot G=\lambda\dot{\bar\psi}_0/\bar\psi_0$ with $F=\omega M_{\rm Pl}\bar\psi_0$, we find
	\begin{equation}
		\begin{aligned}
			\delta\ln H
			&=-\frac{F+\dot F/H_0+4H_0\dot G}{M_{\rm Pl}^2}\\
			&=\frac{L_0-1}{2L_0+1}f_{R0}
			+\frac{2L_0(2L_0-1+e^{-L_0}+r_0)}{2L_0+1}g_{G0}.
		\end{aligned}
		\label{eq:thermo-H-linear-response}
	\end{equation}
	The time derivatives $\dot F$ and $\dot G$ contribute at the same
	order as the change in $M_*$. To see what this means for horizon entry, consider a
	mode of comoving wavenumber $k$. It crosses the Hubble radius when
	$(aH)^{-1}=1/k$. At the same scale factor, the fractional change in
	the comoving Hubble radius is $H_0/H-1\simeq-\delta\ln H$.
	
\begin{figure}[!ht]
		\centering
		\includegraphics[width=.98\linewidth]{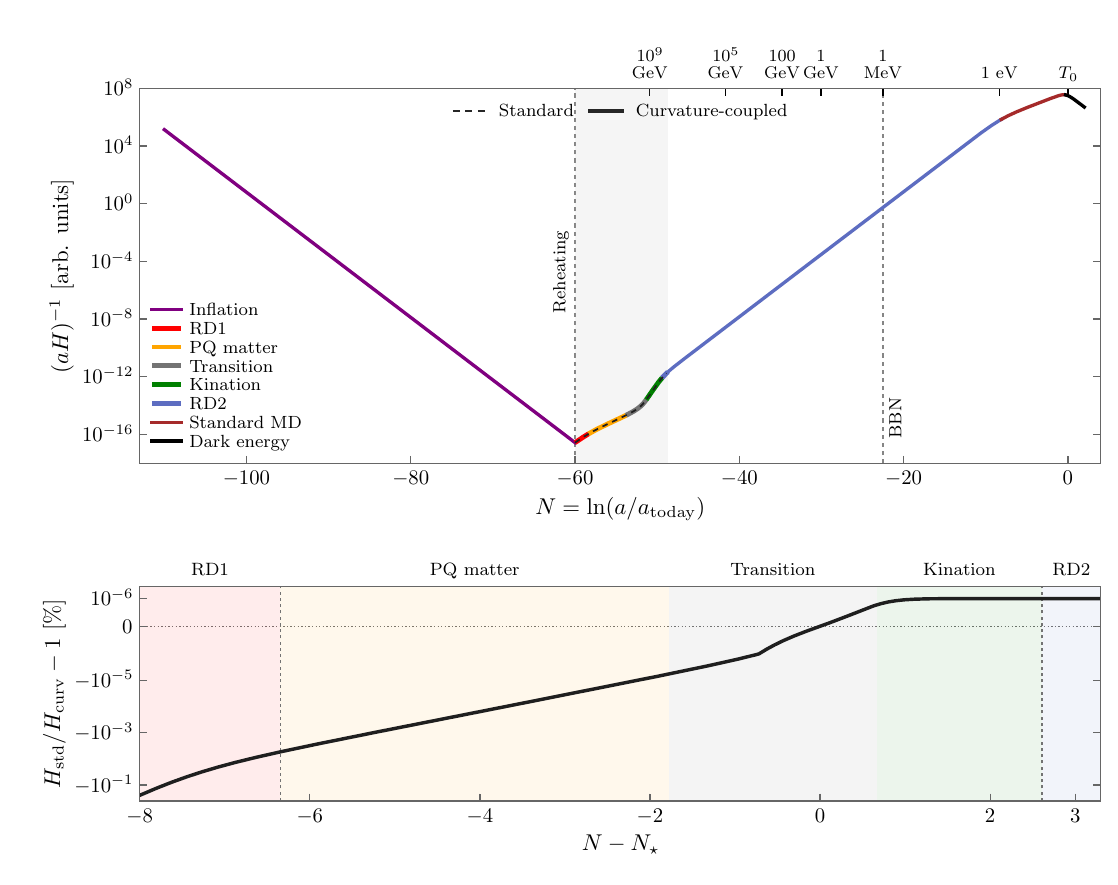}
		\caption{Comoving Hubble radius from inflation to dark-energy
			domination. In the shaded interval, the dashed curve shows
			standard axiogenesis and the solid curve includes the curvature
			couplings. The lower panel shows the percentage difference
			between these curves to first order in the couplings. We use
			$\rho_R(a_\star)/(m_S^2 f_a^2)=0.02$, $f_a/M_{\rm Pl}=10^{-7}$,
			$\omega=0.1$ and $\lambda m_S^2/M_{\rm Pl}^2=0.05$. Both curves
			use the same normalisation, with $L_0=1$ at $N_\star=-52$.
			The dotted vertical lines mark the two times at which the
			condensate and radiation densities are equal in standard
			axiogenesis. During condensate domination, orange marks
			matter-like rotation ($w_{\rm PQ}<0.1$) and green marks kination
			($w_{\rm PQ}>0.9$). The lower vertical axis is linear within
			$\pm10^{-6}\%$ and logarithmic beyond that range.}
		\label{fig:comoving-horizon}
	\end{figure}

	Figure~\ref{fig:comoving-horizon} shows a history in which the
	condensate dominates long enough for the total equation of state to
	reach $w_{\rm eff}\simeq0.96$. At the beginning of the shaded
	interval, the comoving Hubble radius is $0.245\%$ smaller than in
	standard axiogenesis. Modes entering during this early stage
	therefore cross at a larger scale factor. By the time kination is
	established, the correction has changed sign and the radius exceeds
	its standard value by only about $10^{-6}\%$.
	
	\subsection{Surviving baryon asymmetry}\label{sec:pheno-freeze-out}
	Electroweak sphaleron transitions drive the baryon yield towards
	$Y_B^{\rm eq}(T)$. As the plasma cools through the electroweak
	crossover, these transitions become too infrequent for $Y_B$ to
	follow the changing stationary yield. We take the other independent plasma modes to relax rapidly and follow
	the baryon yield through decoupling. In terms of the number of e-folds $N$, its
	evolution obeys
	\begin{equation}
	\frac{dY_B}{dN}=-\nu_B\bigl(Y_B-Y_B^{\rm eq}\bigr),
	\quad \nu_B=\frac{\gamma_B}{H},
	\label{eq:baryon-yield-evolution}
	\end{equation}
	where $\gamma_B(T)$ is the baryon relaxation rate.
	Rate equations of this form describe electroweak sphaleron freeze-out
	in the presence of lepton asymmetries~\cite{Eijima:2017cxr,BensoEtAl2026FreezeOut}.
	Here the rotation of the PQ field sets the stationary yield.
	Appendix~\ref{app:thermal-transport} derives the rate for one generation
	in the electroweak-symmetric phase.
	The curvature couplings change both the yield towards which the plasma
	relaxes, through $Y_B^{\rm eq}$, and the time available for relaxation
	during each e-fold, through $H$. Between $N_1$ and $N_2$, a fraction $K(N_2,N_1)=\exp[-\int_{N_1}^{N_2}\nu_B(u)\,du]$ of the initial asymmetry survives. For adiabatic expansion, integrating the yield equation \eqref{eq:baryon-yield-evolution} gives
	\begin{equation}
		Y_B(N_f)=K(N_f,N_i)Y_B(N_i)
		+\int_{N_i}^{N_f} K(N_f,N)\nu_B(N)Y_B^{\rm eq}(N)\,dN .
		\label{eq:pheno-freezeout-kernel}
	\end{equation}
	An analogous integral describes the relaxation of $B+L$ in the
	presence of a time-dependent axion velocity~\cite{AsadiEtAl2026QCD}.
	Here we retain the contribution from the initial baryon abundance
	and follow how curvature changes both $Y_B^{\rm eq}$ and $\gamma_B/H$.
	The weight $K(N_f,N)\nu_B(N)$ is nonnegative for $\nu_B\ge0$ and integrates to $1-K(N_f,N_i)$. For zero initial abundance, the final yield can therefore never exceed the largest stationary yield in magnitude. For a nonzero initial abundance we add the surviving contribution $K(N_f,N_i)|Y_B(N_i)|$ to the bound. Taking $Y_B(N_i)=0$, we can evaluate the bound explicitly on the leading adiabatic GR orbit for constant $g_{*s},\kappa_B,Y_{\rm PQ}$ and negligible thermal forces. We find
	\begin{equation}
		|Y_B^{\rm final}|\ \leq\
		\frac{|\kappa_B|}{\Delta_s}
		\left(\frac{45}{2\pi^2 g_{*s}}\right)^{2/3}
		\left(\frac{|Y_{\rm PQ}|}{e}\right)^{1/3}
		\left(\frac{m_S}{f_a}\right)^{2/3},
		\label{eq:thermal-yield-bound}
	\end{equation}
	where $\Delta_s$ is the ratio of the comoving entropy after any later dilution to the comoving entropy at freeze-out. To obtain the maximum we used $|Y_{\rm PQ}|s=m_Sf_a^2e^L\sqrt L$ to eliminate $T$ in Eq.~\eqref{eq:pheno-equilibrium-yield}. The remaining factor $(Le^{-L})^{1/3}$ has its maximum at $L=1$. For the condensate to produce a given abundance, the right-hand side must be at least as large as that abundance in magnitude. How closely the plasma approaches the maximum depends on how rapidly the reactions act while the condensate passes through $L=1$.
	
	While $\gamma_B$ is large compared with the rates of change of the source and background, the plasma loses memory of its initial yield and follows the stationary abundance with a lag $Y_B-Y_B^{\rm eq}\simeq-\dot Y_B^{\rm eq}/\gamma_B$. Suppose two histories have the same $Y_B^{\rm eq}$ and $\gamma_B/H$ from $N_c$ onwards. A difference in their yields at $N_c$ then survives to $N_f$ with a factor $K(N_f,N_c)$. A larger source early on can consequently have little effect on the final abundance if relaxation continues long afterwards.
	
	When decoupling occurs over a narrow temperature interval, we estimate $T_F$ from $\gamma_B(T_F)\simeq H(T_F)$. If the plasma has approached the stationary abundance before this crossing and baryon-number violation becomes negligible afterwards, freeze-out fixes the yield at its value at $T_F$. Allowing for a later increase in comoving entropy by a factor $\Delta_s$, we obtain
	\begin{equation}
		Y_B^{\rm final}\simeq
		\left.\frac{\kappa_BY_{\rm PQ}}{\Delta_s}
		\frac{T^2}{\bar\psi^2}\right|_{T_F}
		=\left.\frac{45\kappa_B}{2\pi^2g_{*s}\Delta_s}\frac{\dot{\bar\vartheta}}{T}\right|_{T_F}.
		\label{eq:pheno-sudden-final}
	\end{equation}
	In standard axiogenesis we use $\bar\psi^2=f_a^2e^{L_0(T)}$ from
	Eq.~\eqref{eq:thermo-GR-temperature-solution} and include the condensate
	in the Hubble rate that determines $T_F$. For $\Delta_s=1$,
	Eq.~\eqref{eq:pheno-sudden-final} agrees with the conversion normalisation
	in Eq.~(4) of Ref.~\cite{Co:2019wyp}. Reproducing the observed yield
	$Y_B^{\rm obs}\simeq8.7\times10^{-11}$ \cite{Co:2019wyp} requires
	\[
		\frac{|\dot{\bar\vartheta}(T_F)|}{T_F}
		\simeq 3.8\times10^{-8}\,\Delta_s
		\frac{g_{*s}(T_F)}{100}\frac{0.1}{|\kappa_B(T_F)|}.
	\]
	The sign of $\kappa_B(T_F)\dot{\bar\vartheta}(T_F)$ must agree with
	that of $Y_B^{\rm obs}$. The condensate determines the angular velocity
	at freeze-out, while the plasma reactions determine $\kappa_B(T_F)$.

	Curvature shifts both the stationary yield at fixed temperature and the
	temperature of freeze-out. At fixed microscopic rates and surviving PQ
	charge, the change in $\ln(\gamma_B/H)$ at fixed temperature is
	$-\delta\ln H$ from Eq.~\eqref{eq:thermo-H-linear-response}. At the
	shifted crossing the ratio $\gamma_B/H$ must again equal unity.
	Expanding about the GR crossing $\gamma_B=H_0$ gives
	\begin{align}
		\delta\ln T_F&=\frac{\delta\ln H}
			{\dd\ln(\gamma_B/H_0)/\dd\ln T},
		\label{eq:thermo-freezeout-shift}\\
		\delta\ln|Y_B^{\rm final}|&=
		A_F f_{R0}+A_G g_{G0}
		+\frac{\dd\ln|(Y_B^{\rm eq})_0|}{\dd\ln T}\,\delta\ln T_F .
		\label{eq:thermo-final-response}
	\end{align}
	All quantities on the right-hand sides are evaluated at the GR crossing,
	with a nonzero reference yield and fixed $\Delta_s$. Linearisation
	requires a small shift in $T_F$. For decoupling as the plasma cools,
	$\dd\ln(\gamma_B/H_0)/\dd\ln T$ must be positive. If the rates meet
	tangentially, this derivative vanishes and we must follow the time
	evolution directly. For constant $g_{*s},\kappa_B,Y_{\rm PQ}$ the
	logarithmic temperature derivative in Eq.~\eqref{eq:thermo-final-response}
	is $2(1-L_0)/(2L_0+1)$.
	
	\medskip
	\noindent
For the same PQ charge and plasma reaction rates, curvature-coupled
axiogenesis generally predicts a different baryon abundance from
standard axiogenesis. To first order in $\omega$ and $\lambda$, we
find the following.

\begin{enumerate}
	
	\item \textbf{Condensate domination.}
	Increasing either coupling raises the ratio $\mathcal R_J$ of the
	condensate contribution to the radiation density. A period of
	condensate domination therefore begins at a smaller scale factor and
	ends at a larger one. Decreasing either coupling has the opposite
	effect. In particular, a history that only just reaches equality in
	standard axiogenesis can acquire or lose a period of condensate
	domination.
	
	\item \textbf{Stationary baryon asymmetry.}
	A positive Gauss--Bonnet coupling reduces the condensate radius,
	increases its angular velocity and enhances $|Y_B^{\rm eq}|$.
	The effect of a positive Ricci coupling changes as the plasma cools.
	It suppresses $|Y_B^{\rm eq}|$ at large radius and enhances it once
	$L_0$ falls below $L_*\simeq1.594$. For ideal radiation, this sign
	change occurs precisely when the condensate fraction peaks, since
	the Ricci scalar vanishes there. Reversing the sign of either
	coupling reverses its contribution.
	
	\item \textbf{Asymmetry at freeze-out.}
	For constant $g_{*s}$, $\kappa_B$ and $Y_{\rm PQ}$, the standard
	stationary yield peaks later, at $L_0=1$. A faster
	expansion moves sudden freeze-out to a higher temperature. Before the peak, $|Y_B^{\rm eq}|$ is still growing, so earlier
	freeze-out leaves a smaller asymmetry. After the peak,
	$|Y_B^{\rm eq}|$ is falling, so earlier freeze-out leaves a larger
	asymmetry. A positive Gauss--Bonnet coupling,
	for example, increases both the stationary yield and the expansion
	rate. Its two effects therefore reinforce each other for freeze-out
	after the peak and compete for freeze-out before it. At the peak
	itself, only the change in the condensate rotation affects the final
	yield to first order, as follows from
	Eq.~\eqref{eq:thermo-final-response}.
	
	\item \textbf{What survives gradual decoupling.}
	Sphaleron transitions can erase an early enhancement by driving
	$Y_B$ towards a smaller stationary value later in the evolution.
	For an initially vanishing baryon asymmetry, the largest yield that
	can survive is bounded by $\max_T|Y_B^{\rm eq}(T)|/\Delta_s$.
	Both positive couplings increase the height of the stationary peak
	to first order and thus raise this bound relative to standard
	axiogenesis. How much of that increase survives depends on whether
	sphaleron transitions decouple near the peak or continue to act as
	the stationary yield falls, as quantified by
	Eq.~\eqref{eq:pheno-freezeout-kernel}.
	
\end{enumerate}

	\section{Cosmological perturbations}\label{sec:cosmoperts}
\providecommand{\bfK}{\mathbf{K}}
\providecommand{\bgG}{\mathbf{G}}

We now study the linear stability of the rotating PQ condensate on a spatially flat FLRW background. We first consider the scalar sector during condensate domination,
neglecting radiation in the background and in the perturbations.
The condensate rotation mixes $\delta\psi$ and $\delta\vartheta$.
We derive their quadratic action and determine how the radial
curvature couplings affect their stability and propagation speeds.
We then compute the quadratic action for tensor perturbations and derive the equations for the two circular polarisations in the absence of tensor anisotropic stress. The coupling of the axion angle to the Pontryagin density enters these equations with opposite signs for the two polarisations.

\subsection{Scalar perturbations}\label{sec:scalar-propagation}
In spatially flat gauge the line element to first order is
\begin{equation}
	ds^2=-(1+2\alpha)dt^2+2\partial_i\chi\,dx^i dt
	+a^2\delta_{ij}dx^i dx^j .
	\label{eq:pert-flat-metric}
\end{equation}
We perturb the radial and angular fields independently,
\begin{equation}
	\psi(t,\mathbf{x})=\bar\psi(t)+\delta\psi(t,\mathbf{x}),\quad
	\vartheta(t,\mathbf{x})=\bar\vartheta(t)+\delta\vartheta(t,\mathbf{x}).
\end{equation}
We use the background coefficients \(\mathcal K\) and \(\mathcal Z\)
of Eq.~\eqref{eq:GR-ODE-coefficients}. For the momentum constraint
we also define
\begin{equation}
	\Theta_t=HM_*^2+\dot{\bar\psi}(F'+12H^2G'),\qquad
	B=\dot{\bar\psi}(1+2F''+8H^2G'')-2H\mathcal K .
	\label{eq:pert-shortcuts}
\end{equation}
The lapse perturbation \(\alpha\) enters the momentum constraint with coefficient \(2\Theta_t\).
Moving all terms in Eq.~\eqref{eq:first_friedmann} to the left and
differentiating with respect to \(H\) at fixed fields, velocities and
radiation density gives \(6HM_*^2+6\dot F+72H^2\dot G=6\Theta_t\).

The lapse and shift perturbations \(\alpha\) and \(\chi\) are
nondynamical. In the full scalar action in Eq.~\eqref{eq:scalar_quad_unreduced}
the shift enters linearly. For \(k\ne0\) and \(\Theta_t\ne0\),
varying \(\chi\) fixes the lapse as $\alpha=(2\mathcal K\dot{\delta\psi}+B\delta\psi
	+\bar\psi^2\dot{\bar\vartheta}\,\delta\vartheta)/(2\Theta_t)$, and 
substitution makes the term proportional to \(\chi\) vanish.
We thus obtain the reduced action without solving
the lapse equation for \(\chi\). If \(\Theta_t=0\) this
elimination fails and one must return to the constraints.
Since \(\alpha\) contains \(\dot{\delta\psi}\), the term proportional
to \(k^2\alpha\,\delta\psi\) generates
\(2ak^2(\mathcal K^2/\Theta_t)\delta\psi\,\dot{\delta\psi}\)
in the action for a real mode. Integrating by parts gives the time derivative in \(\bgG_{11}\) below.
We perform this step before taking the high-k limit.

For \(\mathcal U=(\delta\psi,\delta\vartheta)^T\), the reduced
action contains the following terms with two derivatives,
\begin{equation}
	S_S^{(2)}\supset\int\frac{\dd t\,\dd^3k}{(2\pi)^3}\,a^3
	\left[
	\dot{\mathcal U}^{\dagger}\bfK\dot{\mathcal U}
	-\frac{k^2}{a^2}\mathcal U^{\dagger}\bgG\mathcal U
	\right].
	\label{eq:pert-reduced-action}
\end{equation}
The remaining terms contain at most one derivative of the
perturbations. Equation~\eqref{eq:pert-reduced-action} determines
the propagation speeds in the high-k limit: using
\(\Theta_t-\dot{\bar\psi}\mathcal K=H\mathcal Z\), we find
\begin{align}
	\bfK_{11}&=\frac{H^2 \mathcal{Z}(\mathcal{Z}+6\mathcal K^2)+\bar\psi^2\dot{\bar\vartheta}^2\mathcal K^2}{2\Theta_t^2},
	& \bgG_{11}&=\frac12-\frac{\mathcal KB}{\Theta_t}
	+\frac1a\frac{d}{dt}\!\left(\frac{a\mathcal K^2}{\Theta_t}\right),
	\nonumber\\
	\bfK_{12}&=\bgG_{12}=-\frac{\bar\psi^2\dot{\bar\vartheta} \mathcal K}{2\Theta_t},
	& \bfK_{22}&=\bgG_{22}=\frac{\bar\psi^2}{2}.
	\label{eq:pert-principal-matrices}
\end{align}
The two matrices can differ only in their radial entry. For \(F=0\)
this agrees with the multifield Gauss--Bonnet action of
Ref.~\cite{Koh2026MultiField}, in which each entry of the difference
is proportional to the product of the derivatives of \(G\) with
respect to the two corresponding fields. Here \(G\) depends only
on \(\psi\), so every product involving an angular derivative vanishes.

Since \(\bfK_{22}=\bar\psi^2/2>0\) for \(\bar\psi>0\), the
absence of ghosts requires only
\begin{equation}
	\det\bfK=\frac{\bar\psi^2 H^2 \mathcal{Z}(\mathcal{Z}+6\mathcal K^2)}{4\Theta_t^2}>0 .
	\label{eq:scalar_noghost}
\end{equation}
The two matrices in Eq.~\eqref{eq:pert-principal-matrices} have the same second column, so we can factorise the dispersion relation in the high-$k$ limit as 
\begin{equation}
	\det(c_s^2\bfK-\bgG)
	=(c_s^2-1)
	\left[c_s^2\det\bfK-(\bfK_{22}\bgG_{11}-\bfK_{12}^2)\right] = 0.
	\label{eq:scalar_cs_factorized}
\end{equation}
The root \(c_s^2=1\) has eigenvector \((0,1)^T\), so
\(\delta\vartheta\) can propagate at the speed of light with
\(\delta\psi=0\). This also follows from the two-field result in~\cite{GergelyTsujikawa2014} wherever the radial
field defines a regular time slicing. The angular kinetic term
is linear in \((\partial\vartheta)^2\), with a coefficient that
depends only on \(\psi\). Our flat-gauge derivation remains valid
at \(\dot{\bar\psi}=0\) provided \(\Theta_t\ne0\).

The other mode generally mixes \(\delta\psi\) and \(\delta\vartheta\).
For \(c_s^2\ne1\), the second row of
\((c_s^2\bfK-\bgG)\mathcal U=0\) fixes their relative amplitudes.
Using Eq.~\eqref{eq:pert-principal-matrices}, we find
$
\delta\vartheta
=-\delta\psi\bfK_{12}/\bfK_{22}
=\dot{\bar\vartheta}\mathcal K\delta\psi/\Theta_t .
$
Substituting this relation into the first row above gives
\begin{equation}
c_{s,\psi}^2
=1+\frac{\bfK_{22}(\bgG_{11}-\bfK_{11})}{\det\bfK}.
\end{equation}
The departure of \(c_{s,\psi}^2\) from unity is therefore determined
by \(\bgG_{11}-\bfK_{11}\). To evaluate this difference, we use the
second Friedmann equation~\eqref{eq:second_friedmann} to eliminate
\(\bar\psi^2\dot{\bar\vartheta}^{\,2}\) from the matrix entries in
Eq.~\eqref{eq:pert-principal-matrices}. This gives
\begin{equation}
	2\Theta_t^2(\bgG_{11}-\bfK_{11})
	=16H^2\mathcal K
	\left[2G'\dot H\mathcal Z-\mathcal K(\ddot G-H\dot G)\right].
	\label{eq:principal-speed-difference}
\end{equation}
Substituting this result and the kinetic determinant from
Eq.~\eqref{eq:scalar_noghost} into the expression for
\(c_{s,\psi}^2\), we obtain the two propagation speeds
\begin{equation}
	c_{s,\vartheta}^2=1,\qquad
	c_{s,\psi}^2
	=1+\frac{16\mathcal K
		\left[2G'\dot H\mathcal Z-\mathcal K(\ddot G-H\dot G)\right]}
	{\mathcal Z(\mathcal Z+6\mathcal K^2)} .
	\label{eq:pert-physical-scalar-cones}
\end{equation}
Since \(c_{s,\vartheta}^2=1\), the conditions for the absence of
ghosts and short-wavelength gradient instabilities on this background are
\begin{equation}
	 {\det\bfK>0, \qquad c_{s,\psi}^2>0}.
\end{equation}

For \(F=\omega M_{\rm Pl}\bar\psi\) and logarithmic \(G\), the background quantities that determine the speeds are
\begin{align}
	\mathcal K&=\omega M_{\rm Pl}+\frac{4\lambda H^2}{\bar\psi},\qquad
	\mathcal{Z}=M_{\rm Pl}^2+2\omega M_{\rm Pl}\bar\psi+\frac{8\lambda H \dot{\bar\psi}}{\bar\psi},
	\nonumber\\
	\ddot G-H\dot G&=\lambda
	\left(\frac{\ddot{\bar\psi}-H\dot{\bar\psi}}{\bar\psi}-\frac{\dot{\bar\psi}^{\,2}}{\bar\psi^2}\right).
	\label{eq:pert-log-fields}
\end{align}

Consider first an instant at which \(\dot{\bar\psi}=\ddot{\bar\psi}=0\). Then \(\mathcal Z=M_*^2\), and the acceleration equation fixes \(\dot H=-\bar\psi^2\dot{\bar\vartheta}^{\,2}/(2M_*^2)\). At this instant we have
\begin{equation}
	\det\bfK=\frac{\bar\psi^2}{4}\frac{M_*^2+6\mathcal K^2}{M_*^2},\qquad
	c_{s,\psi}^2=1+\frac{32G'\mathcal K\dot H}{M_*^2+6\mathcal K^2}.
	\label{eq:pert-instantaneous-scalar}
\end{equation}
Although both radial derivatives vanish at this instant, the Hubble rate still changes and contributes \(8H\dot H G'\) to \(\dot{\mathcal K}\). An expanding, charged condensate can subsequently acquire a radial velocity. Along its evolving orbit we must use the actual \(\dot{\bar\psi}\) and \(\ddot{\bar\psi}\) in Eq.~\eqref{eq:pert-log-fields}.
For constant \(G\) the background acceleration equation cancels the term proportional to \(F'^2\) in \(2\Theta_t^2(\bgG_{11}-\bfK_{11})\). Both scalar modes then travel at the speed of light for any regular \(F\). For \(M_*^2>0\) the invertible conformal transformation to the Einstein frame gives the same result, since it preserves the metric null cone. For logarithmic \(G\), both \(G'\) and \(\mathcal K\) vanish linearly as \((\omega,\lambda)\to(0,0)\). The radial speed can therefore change only from second order in the radial couplings onwards.

To see which degrees of freedom survive this limit, we follow the solution of Sec.~\ref{sec:hierarchy} towards the standard axiogenesis scenario at fixed \(m_S,f_a\), with the background matter fields and their velocities approaching regular values. The condensate may still rotate and its radius may still evolve. Since \(\mathcal K\to0\), \(\mathcal Z\to M_{\rm Pl}^2\) and \(\Theta_t\to HM_{\rm Pl}^2\), with \(H\) evaluated on the limiting solution, the kinetic and gradient matrices reduce to
\begin{equation}
	\bfK_{\rm GR}=\bgG_{\rm GR}
	=\frac12\,{\rm diag}(1,\bar\psi^2),\qquad
	\det\bfK_{\rm GR}=\frac{\bar\psi^2}{4},\qquad c_{s,\vartheta}^2=c_{s,\psi}^2=1 .
	\label{eq:scalar-GR-principal-limit}
\end{equation}
Both fields have a positive kinetic term in the limit of minimal coupling, even though they propagate at the same speed. On a closed, finite interval with \(H>0\) and \(\bar\psi>0\), the lapse coefficient and the smaller eigenvalue of each matrix stay a finite distance above zero. For finite couplings Eq.~\eqref{eq:paper-hierarchy} bounds the leading corrections to the background. The perturbations also depend on \(F'+4H^2G'\). Even in GR, rotation mixes the two fields through the term proportional to \(\delta\psi\,\dot{\delta\vartheta}\) in Eq.~\eqref{eq:scalar_quad_unreduced}. This term contains only one derivative and leaves the two short-wavelength speeds unchanged.

\subsection{Tensor perturbations}\label{sec:tensor-propagation}
We write the spatial metric to first order in the transverse,
traceless perturbation \(\gamma_{ij}\) as
\begin{equation}
g_{ij}=a^2(\delta_{ij}+\gamma_{ij}),
\quad \partial^i\gamma_{ij}=0,
\quad \delta^{ij}\gamma_{ij}=0 .
\label{eq:pert-tensor-metric}
\end{equation}
The full tensor action in Eq.~\eqref{eq:pert-full-tensor-action} contains
no lapse or shift perturbations. The parity-even kinetic and gradient
coefficients are proportional to
\begin{equation}
	\mathcal Z=M_*^2+8H\dot G,\qquad
	\mathcal F_T=M_*^2+8\ddot G ,
	\label{eq:pert-tensor-even}
\end{equation}
respectively~\cite{Kobayashi:2011nu}. The Pontryagin coupling introduces
a spatial curl that acts with opposite signs on the two circular
polarisations. It can therefore change their relative amplitudes
even when the propagation speeds coincide.

We choose polarisation tensors satisfying
\begin{equation}
e_{ij}^{A*}e_{ij}^B=\delta^{AB},\quad
i\epsilon^{ijk}k_j e_{k\ell}^{A}=\lambda^A k e_{i\ell}^{A},
\quad \lambda^R=+1,\quad\lambda^L=-1,
\end{equation}
and we expand the tensor perturbations in this basis as
\begin{equation}
\gamma_{ij}(t,\mathbf x)
=\sum_{A=R,L}\int\frac{\dd^3k}{(2\pi)^3}\,
e^{i\mathbf k\cdot\mathbf x}
e_{ij}^A(\hat{\mathbf k})\,\gamma_A(t,\mathbf k).
\end{equation}
Substituting this expansion into Eq.~\eqref{eq:pert-full-tensor-action} replaces the curl by \(\lambda^A k\) for each helicity and gives
\begin{align}
	S_T^{(2)}
	&=\sum_{A=R,L}\int\frac{\dd^3k\,\dd t}{(2\pi)^3}\,a^3
	\left[\mathcal Q_A|\dot\gamma_A|^2
	-\frac{k^2}{a^2}\mathcal F_A|\gamma_A|^2\right],
	\label{eq:pert-helicity-coefficients}
\end{align}
where we have defined
\begin{equation}
	8\mathcal Q_A=\mathcal Z+\lambda^A b,\qquad
	8\mathcal F_A=\mathcal F_T+\lambda^A b,\qquad
	b=8\beta\frac{k}{a}\dot\xi .
\end{equation}
The quadratic action~\eqref{eq:pert-helicity-coefficients} is
diagonal in the two circular polarisations. For each helicity,
\(\mathcal Q_A\) is the kinetic coefficient and
\(c_A^2=\mathcal F_A/\mathcal Q_A\) is the squared propagation speed.
The tensor stability conditions are therefore
\begin{equation}
	 {
		\mathcal Q_A>0 \quad \text{(no ghost)}, \qquad
		c_A^2>0 \quad \text{(no gradient instability)},
		\qquad A=R,L .
	}
	\label{eq:tensor-stability}
\end{equation}
The Pontryagin coupling enters with opposite signs for the two
helicities~\cite{SatohKannoSoda2008,Satoh:2008ck}. A related
calculation with both curvature invariants describes tensor propagation
in an axion--dilaton theory~\cite{Daniel:2024kkc}. Imposing
Eq.~\eqref{eq:tensor-stability} for both helicities gives
\(\mathcal Z>|b|\) and \(\mathcal F_T>|b|\).
For \(\beta\dot\xi\ne0\), these conditions bound the physical
wavenumber,
\begin{equation}
	\frac{k}{a}<\frac{\min(\mathcal Z,{\cal F}_T)}{8|\beta\dot\xi|}.
	\label{eq:pert-allowed-momentum}
\end{equation}
For constant \(M_*^2\) and \(G\), the upper bound coincides with
the momentum at which one helicity loses its kinetic term in
Chern--Simons gravity~\cite{DydaEtAl2012}. With a varying \(G\),
the gradient coefficient can vanish first if \(\mathcal F_T<\mathcal Z\).
When \(\beta\dot\xi=0\), positivity requires only \(\mathcal Z>0\) and \({\cal F}_T>0\). On an expanding condensate solution with \(\bar\psi>0\) and \(\Theta_t\ne0\), positivity of the tensor coefficients also implies \(\det\bfK>0\) by Eq.~\eqref{eq:scalar_noghost}.

Expansion changes \(k/a\) as well as its upper bound. Both positivity conditions must hold throughout propagation, with physical momenta below the microscopic cutoff \cite{Delsate:2014hba}. A local propagation speed describes a wave whose period is short compared with the times over which the background and the coefficients change. This short-wavelength regime has a finite upper limit in \(k/a\) whenever \(\beta\dot\xi\ne0\).

Varying the quadratic action \eqref{eq:pert-helicity-coefficients} with respect to \(\gamma_A^*\) gives the equations of motion for the tensor helicity modes
\begin{align}
	\ddot\gamma_A
	+\left(3H+\frac{\dot{\mathcal Q}_A}{\mathcal Q_A}\right)
	\dot\gamma_A
	+c_A^2\frac{k^2}{a^2}\gamma_A=0,
	\label{eq:pert-helicity-eom}
\end{align}
where the squared speed of propagation is
\begin{equation}
	c_A^2=\frac{\mathcal F_A}{\mathcal Q_A}
	=1+\frac{\ddot G-H\dot G}{\mathcal Q_A}.
\end{equation}
In the high-k regime \(c_A\) gives the local phase speed. The time derivative in the friction term acts at constant comoving \(k\) and therefore includes the redshift of \(k/a\). If \(\beta=0\), both polarisations have \(c_T^2=(M_*^2+8\ddot G)/(M_*^2+8H\dot G)\). A constant \(G\) gives unit phase speed even when the angular scalar mode evolves. More generally, \(\ddot G=H\dot G\) suffices for both waves to travel at the speed of light. To neglect the Gauss--Bonnet terms in the action for a given helicity, we need
\begin{equation}
	8|H\dot G|\ll|M_*^2+\lambda^A b|,\qquad
	8|\ddot G|\ll|M_*^2+\lambda^A b| .
	\label{eq:tensor-GB-smallness}
\end{equation}
In the friction term we also need to check the time derivative of the fractional correction to \({\cal Q}_A\). Rotation can dominate the field velocity, \(|\dot{\bar\psi}|\ll\bar\psi|\dot{\bar\vartheta}|\), while the Gauss--Bonnet terms still affect propagation. For logarithmic \(G\), the minimally coupled solution following the circular orbit gives \(\dot G=\lambda \dot{\bar\psi}/\bar\psi\simeq-3\lambda H/2\) at large \(L\). Its gradient coefficient also depends on \(\ddot G=\lambda(\ddot{\bar\psi}/\bar\psi-\dot{\bar\psi}^{\,2}/\bar\psi^2)\). Either derivative can fix the sign of a coefficient when \(M_*^2+\lambda^A b\) approaches zero.

We can take the radial couplings to zero while the charge continues to source the parity-odd term. Along the solutions of Secs.~\ref{sec:cosmological-background} and~\ref{sec:hierarchy}, \(\mathcal Z,{\cal F}_T\to M_{\rm Pl}^2\) as \(\omega,\lambda\to0\) at fixed matter scales. With \(\xi=\bar\vartheta\) we still have \(\dot\xi=Q_{\rm PQ}/(a^3\bar\psi^2)\), which stays finite. For \(\beta\ne0\) both helicities then travel at the speed of light wherever Eq.~\eqref{eq:pert-allowed-momentum} holds, although their kinetic coefficients differ. Taking \(\beta\to0\) as well recovers \({\cal F}_A={\cal Q}_A=M_{\rm Pl}^2/8\). On a compact interval of regular evolution and a bounded band of physical momenta, the convergence is uniform. Hence both coefficients stay positive sufficiently close to full GR. For nonzero \(\beta\), the same continuity argument requires \(M_{\rm Pl}^2-8|\beta\dot\xi|\,k/a\) to stay a finite distance above zero in the radial GR limit.

Charge conservation tells us how expansion changes the parity-odd contribution for each comoving mode. With \(\xi=\bar\vartheta\), it fixes \(\dot\xi=Q_{\rm PQ}/(a^3\bar\psi^2)\). For each comoving wavenumber \(k\), the ratio of the Chern--Simons contribution to \(M_*^2\) therefore obeys
\begin{equation}
	\frac{d\ln|b/M_*^2|}{dN}
	=-4-\frac{2\dot{\bar\psi}}{H\bar\psi}-\frac{d\ln M_*^2}{dN}.
	\label{eq:pert-cs-drift}
\end{equation}
where \(N=\ln a\) and \(b\ne0\). First consider a condensate that follows the adiabatic orbit with zero radial couplings and \(\beta\ne0\). Here \(M_*^2=M_{\rm Pl}^2\) and \(\dot{\bar\psi}/(H\bar\psi)=-3L/(2L+1)\) to leading order along the orbit. Hence \(d\ln|b/M_*^2|/dN\simeq-4+6L/(2L+1)\), which approaches \(-1\) at large \(L\) and \(-4\) as \(L\to0^+\), as long as the radius follows the orbit.

For finite radial couplings, consider kination near the minimum, where \(\bar\psi\simeq f_a\), \(|\dot{\bar\psi}/(H\bar\psi)|\ll1\) and \(|d\ln M_*^2/dN|\ll1\). For small charge and curvature, Eq.~\eqref{eq:vacuum-offset-charge} gives the displacement from \(f_a\) when radial inertia is negligible. The hierarchy in Eq.~\eqref{eq:paper-hierarchy} applies at large radius. If Eq.~\eqref{eq:tensor-GB-smallness} holds, the approximate action gives a formal zero of the kinetic coefficient at physical momentum \(M_{\rm cs}/a=M_*^2/(8|\beta\dot\xi|)\). Charge conservation near the minimum then gives \(M_{\rm cs}/a\propto a^3\), or \(M_{\rm cs}=aM_*^2/(8|\beta\dot\xi|)\propto a^4\) in comoving units. These scalings also hold during radiation domination if the condensate undergoes kination. Near the formal zero the denominators used in Eq.~\eqref{eq:tensor-GB-smallness} can become small. In that case the full kinetic and gradient coefficients in Eq.~\eqref{eq:pert-allowed-momentum} determine the upper bound.

To calculate the friction during kination, write \(r_A=\lambda^A b/M_*^2=\lambda^A{\rm sgn}(\beta\dot\xi)\,k/M_{\rm cs}\) and \(\delta_A=8H\dot G/[M_*^2(1+r_A)]\), so \(8{\cal Q}_A=M_*^2(1+r_A)(1+\delta_A)\). Equation~\eqref{eq:pert-cs-drift} gives \(\dot r_A\simeq-4Hr_A\) near the minimum. If \(1+r_A\) stays away from zero, \(|\delta_A|\ll1\) and \(|d\delta_A/dN|\ll1\), the friction coefficient becomes \(H(3-r_A)/(1+r_A)\) to this accuracy. Outside this regime we use the time derivative of the full \({\cal Q}_A\) in Eq.~\eqref{eq:pert-helicity-eom}.

Different kinetic coefficients can change the relative amplitudes
of the two helicities even when both have \(c_A=1\)
\cite{Nishizawa:2018srh}. We introduce the canonical field
\(u_A=z_A\gamma_A\), with \(z_A=\sqrt{2a^3\mathcal Q_A}\).
Equation~\eqref{eq:pert-helicity-eom} then gives
\begin{equation}
\ddot u_A+
\left(c_A^2\frac{k^2}{a^2}-\frac{\ddot z_A}{z_A}\right)u_A=0 .
\end{equation}
For a subhorizon mode with \(c_A>0\), the adiabatic approximation
requires \(|\ddot z_A/z_A|\ll(c_Ak/a)^2\) and
\(|\dd(c_Ak/a)/\dd t|\ll(c_Ak/a)^2\).
The envelope then scales as \(|u_A|\propto(c_Ak/a)^{-1/2}\).
Dividing by \(z_A\) gives the strain amplitude,
\[
|\gamma_A|\propto\frac{1}{a\sqrt{\mathcal Q_Ac_A}} .
\]
During kination near the minimum, Eq.~\eqref{eq:tensor-GB-smallness}
gives \(c_A\simeq1\) and
\(8\mathcal Q_A\simeq M_*^2(1+r_A)\). The strain therefore scales as
\[
|\gamma_A|\propto\frac{1}{aM_*\sqrt{1+r_A}} .
\]
For constant \(M_*\) this reproduces the short-wavelength
amplitude in the axion--Chern--Simons theory of
Ref.~\cite{ChoiEtAl2000}. Here charge conservation fixes how
the correction evolves during kination.
Since \(M_*\) is nearly constant and \(\dot r_A\simeq-4Hr_A\),
the helicity with \(r_A>0\) decays more slowly than \(a^{-1}\),
while the opposite helicity decays more rapidly. As \(r_A\) tends
to zero, both polarisations recover the usual \(a^{-1}\) scaling.
Waves that entered this regime with equal amplitudes can thus leave
it with unequal amplitudes, even though their propagation speeds
agree to this order.

\section{Discussion and conclusions}\label{sec:discussion-outlook}

In standard axiogenesis, the rotation of the PQ condensate biases
sphaleron transitions, and the baryon abundance depends on the angular
velocity when electroweak sphalerons decouple~\cite{Co:2019wyp}.
The same rotation can also source a lepton asymmetry through the
operator responsible for Majorana neutrino masses, as in
lepto-axiogenesis~\cite{CoEtAl2021LeptoAxiogenesis}. We have studied
how curvature changes the baryon abundance when the surviving PQ
charge and the microscopic reaction rates are held fixed.

A periodic coupling of the angle to the Ricci scalar can set an
axion-like field rotating at the transition from inflation to
kination~\cite{ChenEtAl2025FlippedAxion}. Curvature can also help
generate charge by displacing the radius of a complex field.
During kination, a Ricci coupling can drive the radius to values at
which symmetry-breaking interactions set the axion in
motion~\cite{MorganteNatale2026}. In a field carrying \(B-L\), a
Gauss--Bonnet coupling can move the radial minimum while a separate
angular potential supplies the torque~\cite{LiangEtAl2019Gravitational}.

Our calculation begins after the torque has ceased. The couplings
of the PQ radius to the Ricci scalar and the Gauss--Bonnet density
preserve the PQ symmetry. At a given scale factor and comoving charge,
\(\dot{\bar\vartheta}=Q_{\rm PQ}/(a^3\bar\psi^2)\), so a shift in
the radius changes the angular velocity that biases the plasma.
The radial couplings also modify the expansion rate and hence the
time available for the plasma to respond.

In supergravity the real and imaginary parts of a holomorphic
function can couple to the Gauss--Bonnet and Pontryagin densities,
respectively~\cite{Farakos:2017hol}. In our construction the two
oppositely charged fields \(P_\pm\) allow the coefficients of the
logarithmic radial coupling and the angular coupling to be chosen
independently, as shown in Eq.~\eqref{sugraext:eq:G-match}.
The Pontryagin density vanishes on the FLRW background, so its
coupling to the angle leaves the homogeneous evolution unchanged.

For \(f_a\ll\bar\psi\ll M_{\rm Pl}\), the hierarchy in Eq.~\eqref{eq:paper-hierarchy}
keeps the corrections to the angular velocity and expansion rate
small along the nearly circular, GR-connected branch.
The rotating condensate behaves approximately as matter at large
radius and enters kination as the radius approaches \(f_a\). Its
energy density then falls as \(a^{-6}\), allowing radiation to
dominate again~\cite{Co:2021lkc}.

Two distinct maxima characterise this transition in standard
axiogenesis. For ideal radiation with constant thermal degrees of
freedom, the condensate-to-radiation density ratio peaks at
\(L=\ln(\bar\psi^2/f_a^2)=L_*\simeq1.594\), where \(w_{\rm PQ}=1/3\)
[Eq.~\eqref{eq:thermal-ratio-maximum}]. The height of this peak
determines whether the condensate ever dominates. For conserved
\(Y_{\rm PQ}\) and constant \(g_{*s}\) and \(\kappa_B\), the
stationary baryon yield \(|Y_B^{\rm eq}|\) peaks later, at \(L=1\)
[Eq.~\eqref{eq:pheno-equilibrium-slope}]. The corresponding radii
are about \(2.22f_a\) and \(1.65f_a\). At these radii we use the
full logarithmic potential and assume that the condensate follows
the moving minimum, with \(H^2\ll m_{\rm eff}^2\) and negligible
free radial oscillations as in Sec.~\ref{sec:thermo-pure-GR}.

At fixed temperature and PQ charge density, increasing either
\(\omega\) or \(\lambda\) raises the condensate contribution relative
to radiation to first order [Eq.~\eqref{eq:thermal-jordan-ratio-shift}].
A history that just misses condensate domination in standard
axiogenesis can therefore acquire a period of domination.
A positive Gauss--Bonnet coupling reduces the radius, increases
\(|\dot{\bar\vartheta}|\) and enhances \(|Y_B^{\rm eq}|\).
For ideal radiation, a positive Ricci coupling suppresses
\(|Y_B^{\rm eq}|\) before the density ratio peaks in GR and enhances
it afterwards. The first-order correction changes sign at this
peak because the GR Ricci scalar \(R_0\) vanishes there. A nonzero
plasma trace can separate the sign change from the peak, as
discussed in Sec.~\ref{sec:pheno-FG-response}.

The surviving asymmetry also depends on how long sphaleron
transitions keep the baryon abundance close to its stationary
value~\cite{Domcke:2020kcp,Eijima:2017cxr}. A positive Gauss--Bonnet
coupling increases the expansion rate to first order. In the sudden
freeze-out approximation this moves decoupling to a higher
temperature. Before the stationary yield peaks, earlier freeze-out
leaves a smaller asymmetry and competes with the enhancement due to
faster rotation. After the peak, earlier freeze-out preserves a
larger asymmetry and the two effects reinforce each other. At the
peak itself the temperature shift makes no first-order contribution
to the final yield [Eq.~\eqref{eq:thermo-final-response}].

For gradual decoupling, the final asymmetry depends on the
stationary yield over a range of temperatures~\cite{AsadiEtAl2026QCD}.
Equation~\eqref{eq:pheno-freezeout-kernel} shows how
\(\gamma_B/H\) weights this history. If sphalerons remain active
as the stationary yield falls, they can erase an earlier enhancement
even when the PQ charge is conserved.

From the quadratic actions we determined the conditions for positive
kinetic and gradient terms at short wavelengths. During condensate
domination, with \(\bar\psi>0\) and \(\Theta_t\ne0\), the scalar
conditions reduce to \(\det\bfK>0\) and \(c_{s,\psi}^2>0\).
The kinetic and gradient matrices have the same angular column,
so an angular fluctuation with \(\delta\psi=0\) propagates at the
speed of light. Both modes have unit speed for a pure Ricci coupling.
For logarithmic \(G\), Eq.~\eqref{eq:pert-physical-scalar-cones}
shows that \(c_{s,\psi}^2\) can first differ from unity at second
order, through terms proportional to \(\omega\lambda\) and
\(\lambda^2\).

The Pontryagin coupling distinguishes the two circular polarisations
during propagation. It enters their kinetic and gradient coefficients
with opposite signs for the two helicities, as in gravitational
Chern--Simons theory~\cite{SatohKannoSoda2008,Nishizawa:2018srh}.
Requiring \(\mathcal Q_A>0\) and \(c_A^2>0\) for both helicities
places an upper bound on the physical momentum \(k/a\) while the
Pontryagin coupling varies.
The microscopic cutoff of the theory imposes a separate restriction.

In gravitational wave leptogenesis, amplified tensor modes can
source lepton number through the gravitational
anomaly~\cite{KawaiKim2019Leptogenesis}. Here the rotating condensate
biases plasma reactions and also affects gravitational waves within
the range where both helicities have positive kinetic and gradient
terms. During kination near the minimum, the two helicities can
experience different damping even when the Gauss--Bonnet corrections
to their speeds are negligible. Both speeds are exactly unity for
\(\ddot G=H\dot G\). The direction of PQ rotation enters both the
baryon bias and the relative damping of the two helicities. Since
the Pontryagin coefficient is independent, the sign of the baryon
asymmetry does not determine which helicity is damped more strongly.

The helicity-dependent damping in Eq.~\eqref{eq:pert-helicity-eom}
can also induce circular polarisation in the stochastic gravitational-wave
background. For equal initial strain powers, the corrections linear
in $\beta$ cancel in the total gravitational-wave spectrum $\Omega_{\rm GW}$ but
contribute to the difference between the two helicities. For
$\xi=\bar\vartheta$ and $M_*\simeq M_{\rm Pl}$, taking an electroweak
sphaleron freeze-out temperature of
$T_F\simeq130\,{\rm GeV}$~\cite{DOnofrioEtAl2014Sphaleron},
a rough estimate using Eq.~\eqref{eq:pheno-sudden-final} gives a
relative correction to the tensor kinetic coefficient of order
$8|\beta|(k/a)_F|\dot{\bar\vartheta}(T_F)|/M_{\rm Pl}^2
\sim10^{-52}|\beta|$ for a frequency of $1\,{\rm mHz}$ today.
This strong suppression arises from the small angular velocity
relative to the plasma temperature required to reproduce the observed
baryon asymmetry, the small physical momentum of the gravitational
wave compared with $T_F$, and the additional factor
$(T_F/M_{\rm Pl})^2$. While the effect is therefore negligible at
this epoch for order-unity couplings, it would be interesting to
investigate whether the faster rotation at earlier times could leave
a circular polarisation detectable through cross-correlations between
LISA and Taiji~\cite{Seto2020Parity,OrlandoEtAl2021Chirality}.
	
	\section*{Acknowledgments}
	B.H.L. acknowledges support from the National Research Foundation of Korea (NRF) under grants RS-2020-NR049598 and RS-2026-25473640 and from the Overseas Visiting Fellow Program of Shanghai University. N.A.N. acknowledges support from the Institute for Basic Science under project code IBSR018-D3 and from PSL/Observatoire de Paris. B.H.L. thanks the Asia-Pacific Center for Theoretical Physics, Korea, for hospitality during the visit in which he carried out part of this work. M.C.P. acknowledges support from JSPS KAKENHI Grant No. 26KF0150. S.T. thanks CQUeST for support during this work. L.Y. acknowledges support from the Natural Science Foundation of Shanghai (24ZR1424600). The authors used OpenAI ChatGPT 6.2 Astra and 6.3 Astra to assist with the literature search, cross-check some analytical derivations and write code for the figures, in particular Figure~\ref{fig:comoving-horizon}. The authors independently verified all results and take full responsibility for the scientific content of the manuscript.
	
	\addtocontents{toc}{\protect\setcounter{tocdepth}{1}}

	\appendix
	\section{Component reduction and the fields normal to the PQ surface}
	\label{app:offshell-checks}
	
	\subsection{Curvature conventions in the component action}
	\label{sugraext:app:curvature-map}\label{sugraext:app:standard-components}
	
	The old-minimal supergravity action and the cosmological action use opposite signs for the Riemann tensor. To translate between them, consider the Einstein--Hilbert term. With $e=\sqrt{-g}$ and $\Omega=-3\mpl^2$, the old-minimal action contains $-e\mpl^2 R_{\rm OM}/2$ \cite{WessBagger,FreedmanVanProeyen,Farakos:2017hol}. In Eq.~\eqref{eq:full_action} we write the same Einstein-Hilbert term
	as $+\sqrt{-g}\mpl^2R/2$, so $R_{\rm OM}=-R$. The curvature tensors
	and densities in the two conventions are related by
	\begin{align}
		R^{\rm target}_{\mu\nu\rho\sigma}
		&=-R^{\rm OM}_{\mu\nu\rho\sigma},\qquad R=-R_{\rm OM},
		\label{sugraext:eq:ricci-sign-map}\\
		R_{\rm HP}^2&=\epsilon^{klmn}R^{\rm OM}_{mnqp}R^{\rm OM}_{kl}{}^{pq}
		=-\epsilon^{klmn}R^{\rm OM}_{mnpq}R^{\rm OM}_{kl}{}^{pq}=-2\Pon .
		\label{sugraext:eq:HP-to-Pontryagin-map}
	\end{align}
	The change of convention introduces two minus signs in each density quadratic in the Riemann tensor. These cancel. The minus sign in the second line comes from exchanging $p$ and $q$ in the definition of $R_{\rm HP}^2$ in Eq.~(85) of Ref.~\cite{Farakos:2017hol}.
	
	We next identify the auxiliary fields that contribute to the bosonic potential. Before we impose their constraints or vary the action, the two-derivative density takes the form
	\begin{align}
		e^{-1}\Lag_0={}&\frac{\Omega}{6}R_{\rm OM}
		-\Omega_{I\bar J}\nabla A^I\!\cdot\!\nabla\bar A^{\bar J}
		-\frac{\Omega}{9}b_a b^a-\frac{i}{3}J_a b^a
		+\Omega_{I\bar J}F^I\bar F^{\bar J}+\frac{\Omega}{9}M\bar M
		\notag\\
		&+\left[\left(W_I-\tfrac13M\Omega_I\right)F^I-W\bar M+\hc\right],
		\qquad J_a=\Omega_I\nabla_a A^I-\Omega_{\bar I}\nabla_a\bar A^{\bar I}.
		\label{sugraext:eq:offshell-L0}
	\end{align}
	Two limits fix the relative signs. A term $A\bar A$ in $\Omega$ gives the scalar kinetic term $-|\nabla A|^2$ and the auxiliary term $+F\bar F$. For $\Omega=-3\mpl^2$ and a constant superpotential $W$, varying $\bar M$ gives $M=-3W/\mpl^2$ and hence $V=-3|W|^2/\mpl^2$. This last variation applies when $M$ is independent. In our model we first impose \cref{sugraext:eq:gravity-auxiliary-constraints}, which fixes $M$.
	
	The curvature coupling also contributes to the auxiliary equations. To obtain this contribution, write $Y=\YGB$ and denote its lowest and auxiliary components by $A^Y=Y|$ and $F^Y=-\cD^2Y|/4$. The auxiliary component of the chiral product $fY$ contains both $f F^Y$ and $f_I F^I A^Y$. The chiral density $2\cE$ contributes the term proportional to $-\bar M$, giving the bosonic density
	\begin{equation}
		e^{-1}\Lag_{\Phi,{\rm GB}}=
		16f(F^Y-\bar M A^Y)+16f_I F^I A^Y+\hc .
		\label{sugraext:eq:chiral-density-GB}
	\end{equation}
	In old-minimal conventions the bosonic projection of \cref{sugraext:eq:YGB} gives $16(F^Y-\bar M A^Y)=\GB-\tfrac i2 R_{\rm HP}^2+\tfrac89\nabla_aP^a$ \cite{Farakos:2017hol}. Substituting \cref{sugraext:eq:HP-to-Pontryagin-map}, we obtain $f(\GB+i\Pon)+\hc=2(\RePart f)\GB-2(\ImPart f)\Pon$ for the two curvature densities. The same projection determines the dependence on the gravity auxiliaries in $P^a$ and in the term proportional to $f_I F^I$. Before we impose their constraints, the result is
	\begin{align}
		e^{-1}\Lag_{\Phi,{\rm GB}}
		={}& \tfrac89 f_I F^I\!
		\left(-\tfrac12MR_{\rm OM}+iM\nabla_a b^a+\tfrac53M b_ab^a
		+\tfrac13 M^2\bar M+4i b^a\nabla_a M\right)+\hc
		\notag\\
		&+f\!\left(\GB+i\Pon+\tfrac89\nabla_aP^a\right)+\hc,
		\label{sugraext:eq:full-GB-bosonic}\\
		P_a={}&M\nabla_a\bar M+\tfrac i3|M|^2 b_a+\nabla^b(b_ab_b)
		-2i b^b B_{ba}+\tfrac{2i}{3}b_a b^b b_b
		+\tfrac{3i}{2}\eta_{ab}\epsilon^{bcde}b_c\nabla_db_e ,
		\label{sugraext:eq:P-vector-structure}
	\end{align}
	where $B_{ba}=-(3/2)\bar\sigma_b^{\dot\alpha\alpha}\cD_\alpha
	\overline{\cD}_{\dot\alpha}\cB_a|$ \cite{Cecotti:1988gb,Farakos:2017hol}.
	For constant $f$, the divergence of $P^a$ contributes only a boundary term. For field-dependent $f$, integration by parts also gives $-P^a\partial_a f$ in the bulk. Once we impose $M=c$ and $b_a=0$, every term in $P^a$ vanishes, irrespective of the spacetime dependence of the bosonic fields $\psi$ and $\vartheta$.
	
	\subsection{Eliminating the independent auxiliaries}
	\label{sugraext:app:F-square}\label{sugraext:app:potential-check}
	
	The factor $A^Y$ in \cref{sugraext:eq:chiral-density-GB} determines how the curvature coupling enters the equations for $F^I$. We calculate it directly to check the coefficient of $f_I F^I$ in \cref{sugraext:eq:full-GB-bosonic}. Imposing $M=c$ and $b_a=0$ gives $\overline{\cD}^{\,2}\overline\cR|=-R_{\rm OM}/3+4|c|^2/9$. The chiral projector in \cref{sugraext:eq:YGB} then gives the following contribution from $2\cR\bar\cR$,
	\begin{align}
		A^Y
		&=-\tfrac12\cR|\,\overline{\cD}^{\,2}\bar\cR|
		+4(\cR|)^2\bar\cR|
		=-\frac{cR_{\rm OM}}{36}+\frac{c|c|^2}{54},
		\label{sugraext:eq:AY-independent-check}\\
		16A^Y&=\mathcal Q_c=\tfrac89 c(-R_{\rm OM}/2+|c|^2/3).
		\label{sugraext:eq:Q-definition}
	\end{align}
	The Weyl and vector terms contribute zero to the lowest component on this branch. For each independent matter auxiliary $F^i$, the two-derivative action supplies the linear coefficient $B_i=W_i-c\Omega_i/3$, while the curvature coupling adds $\mathcal Q_c f_i$. Writing their sum as $C_i=B_i+\mathcal Q_c f_i$, we combine \cref{sugraext:eq:offshell-L0,sugraext:eq:chiral-density-GB} and complete the square,
	\begin{align}
		\Omega_{i\bar j}F^i\bar F^{\bar j}+C_iF^i+\bar C_{\bar j}\bar F^{\bar j}
		&=
		\Omega_{i\bar j}(F^i+\Omega^{i\bar k}\bar C_{\bar k})
		(\bar F^{\bar j}+\Omega^{\ell\bar j}C_\ell)
		-\Omega^{i\bar j}C_i\bar C_{\bar j},
		\label{sugraext:eq:F-square-completed}\\
		F^i&=-\Omega^{i\bar j}\bar C_{\bar j}.
		\label{sugraext:eq:full-F-solution}
	\end{align}
	Here $\Omega^{i\bar j}$ denotes the inverse of the block of $\Omega_{i\bar j}$ for the auxiliaries under consideration. We can eliminate them in this way if the block is nonsingular and has no mixing with other independent auxiliaries.
	
	The role of the PQ constraints becomes apparent if we temporarily allow $F^{P_\pm}$ to vary. On the PQ surface we have $\bar A_\pm=A_\mp$, so $\Omega_{P_\pm}=[1+H'(z)]A_\mp$. By Eqs.~\eqref{sugraext:eq:H-general} and~\eqref{sugraext:eq:exact-tuned-W}, $w(Z)$ differs from $c[Z+H(Z)]/3$ by a constant. At $s=0$ this gives $W_{P_\pm}=c[1+H'(z)]A_\mp/3$ and hence $B_{P_\pm}=0$. The remaining source $\mathcal Q_c f_p$, where $p$ ranges over the two PQ fields, contributes $-|\mathcal Q_c|^2\Omega^{p\bar q}f_p\bar f_{\bar q}$ to the density. From \cref{sugraext:eq:Q-definition}, the part quadratic in curvature is
	\[
	-\frac{16|c|^2}{81}\,\Omega^{p\bar q}f_p\bar f_{\bar q}\,R^2 .
	\]
	Thus for $c\ne0$ a curvature coupling that varies with the PQ fields produces an $R^2$ term even when $B_{P_\pm}=0$. In the constrained model we remove the PQ auxiliaries before varying the action. The independent auxiliaries belong to $X$ and $\Sigma$, for which $f_X=f_\Sigma=0$.
	
	On the constrained surface, eliminating the independent auxiliaries in \cref{sugraext:eq:offshell-L0} gives $V_J=|U|^2+V_X-|c|^2\widehat\Omega/9+\bar c w+c\bar w$. The function $w$ in \cref{sugraext:eq:exact-tuned-W} cancels the contribution from the frame function and replaces $V_X$ by $\Lambda_{\rm res}$.
	
	The model also constrains the stabiliser scalar $s$ to vanish. To see whether a scalar of finite mass could remain there, we allow $s$ to vary while keeping $F^{P_\pm}=0$. The linear coefficient of $F^\Sigma$ becomes $U-c\bar s/3$. Eliminating $F^\Sigma$ and differentiating the potential at $s=0$ gives
	\begin{align}
		V(s,\bar s)&=|U-c\bar s/3|^2+V_X
		-\tfrac{|c|^2}{9}(\widehat\Omega+|s|^2)
		+\bar c(sU+w)+c(\bar s\bar U+\bar w),\notag\\
		\left.\partial_sV\right|_{s=0}
		&= -\tfrac13\bar c U+\bar c U=\tfrac23\bar c U.
		\label{sugraext:eq:stabilizer-normal-source}
	\end{align}
	For $cU\ne0$, the potential has a nonzero slope at $s=0$. A stabiliser of finite mass would therefore move away from zero and change the effective potential. Taking $c=0$ also affects the vacuum tuning. At $U=0$ it leaves a positive contribution $V_X=|\mu|^2/\zeta_X$ that the tuning cannot cancel.
	
	Finally, the square root in \cref{sugraext:eq:U-log} must define a holomorphic superpotential through the minimum. Denoting its argument in $U/m_S$ by $\mathcal A$, we expand about $Z_0$ and obtain
	\begin{equation}
		\mathcal A(Z_0)=\mathcal A'(Z_0)=0,\qquad
		\mathcal A'(Z)=2\ln(4Z/f_a^2),\qquad
		\mathcal A(Z)=\frac4{f_a^2}(Z-Z_0)^2+O((Z-Z_0)^3).
		\label{sugraext:eq:U-holomorphic-factor-check}
	\end{equation}
	The double zero gives $\mathcal A$ a factor $(Z-Z_0)^2$. The remaining factor is holomorphic and nonzero near $Z_0$, so it has a local analytic square root. Multiplying this root by $Z-Z_0$ gives the signed root in $U/m_S$ and reproduces the potential $|U|^2$ on both sides of the minimum. The auxiliary equations also have the required mass dimensions. We have $[Z]=[\Omega]=[F^I]=[U]=[\mu]=2$, $[c]=1$, $[W]=3$, $[f_{\rm GB}]=0$ and $[\mathcal Q_c]=3$, so both contributions to the coefficient of $F^i$ have dimension two, $[\mathcal Q_c f_i]=[B_i]=2$.
	
	\subsection{Equations normal to the PQ surface and the vector current}
	\label{sugraext:app:normal-equations}\label{sugraext:app:b-equation}
	
	The constraints fix the relative magnitudes and the sum of the phases of the two PQ scalars. If we instead give these degrees of freedom finite masses, the PQ surface can support a solution only if the equations normal to it hold there. We introduce $\sigma$ to vary the relative magnitudes and $\eta$ to vary the common phase,
	\begin{equation}
		A_\pm=\tfrac12\psi e^{\pm\sigma+i(\pm\vartheta+\eta)},\qquad
		z=\tfrac14\psi^2e^{2i\eta},\qquad
		(P_+/P_-)|=e^{2\sigma+2i\vartheta}.
		\label{sugraext:eq:normal-coordinates}
	\end{equation}
	The PQ surface lies at $\sigma=\eta=0$. Away from it, \cref{sugraext:eq:general-local-fGB} gives $f|=G(\psi e^{i\eta})/2-i\beta\xi(\vartheta-i\sigma)/2$. Its real and imaginary parts determine the couplings to $\GB$ and $\Pon$. Expanding them to first order in $\sigma$ and $\eta$ gives the curvature contribution to each normal equation,
	\begin{align}
		e^{-1}\Lag_{\rm curv}&=[G(\psi)-\beta\xi'(\vartheta)\sigma]\GB
		+[\beta\xi(\vartheta)-\psi G'(\psi)\eta]\Pon
		+O(\sigma^2,\sigma\eta,\eta^2),\notag\\
		e^{-1}\left.\frac{\delta S_{\rm curv}}{\delta\sigma}\right|_0
		&=-\beta\xi'(\vartheta)\GB,\qquad
		e^{-1}\left.\frac{\delta S_{\rm curv}}{\delta\eta}\right|_0
		=-\psi G'(\psi)\Pon .
		\label{sugraext:eq:normal-curvature-sources}
	\end{align}
	The Ricci coupling gives no linear term in either normal direction. Indeed, the PQ-dependent part of the frame function in \cref{sugraext:eq:Omega-choice} is $\tfrac12\psi^2\cosh(2\sigma)+2\RePart H(\psi^2e^{2i\eta}/4)$. Its derivative with respect to $\sigma$ vanishes on the PQ surface. There the derivative with respect to $\eta$ is $2\RePart[2iz H'(z)]=0$, since $z$ and $H'(z)$ are real.
	
	For the logarithmic coupling, \cref{sugraext:eq:normal-curvature-sources} gives $-\beta\GB$ in the $\sigma$ equation and $-\lambda\Pon$ in the $\eta$ equation. Spatially flat FLRW geometry sets $\Pon=0$, but allows a nonzero $\GB$ to source $\sigma$. To determine whether motion along the surface also sources the normal fields, we write the canonical PQ kinetic terms as
	\begin{align}
		e^{-1}\Lag_{\rm kin}={}&-\tfrac12\cosh(2\sigma)
		\big[(\nabla\psi)^2+\psi^2((\nabla\sigma)^2+(\nabla\vartheta)^2+
		(\nabla\eta)^2)\big]\notag\\
		&-\sinh(2\sigma)\big[\psi\nabla\psi\cdot\nabla\sigma
		+\psi^2\nabla\vartheta\cdot\nabla\eta\big].
		\label{sugraext:eq:normal-kinetic-check}
	\end{align}
	Setting $\sigma=\eta=0$ and their spacetime derivatives to zero solves the kinetic part of both normal equations. A stabilising potential with vanishing first derivatives in those directions therefore leaves the curvature sources in \cref{sugraext:eq:normal-curvature-sources}.
	
	A stabilising term in the frame function, $\Omega_{\rm stab}$, can also change the kinetic terms of the light fields $q^A=(\psi,\vartheta)$. To recover their original kinetic terms, the coefficient it adds to $\nabla q^A\cdot\nabla q^B$ must vanish. Since this product is symmetric in $A,B$, the condition is
	\[
	\RePart\!\left[(\Omega_{\rm stab})_{I\bar J}
	(\partial_{q^A}A^I)(\partial_{q^B}\bar A^{\bar J})\right]_{\rm PQ}=0 .
	\]
	The real part gives the symmetric part of the Hermitian matrix restricted to the two light directions. The auxiliaries impose a further condition. Suppose we set an additional auxiliary $F^r$ to zero while giving $F^i$ the values in \cref{sugraext:eq:full-F-solution}. The equation for $\bar F^{\bar r}$ then requires $\Omega_{i\bar r}F^i+\bar C_{\bar r}=0$. Mixing can therefore source $F^r$ even when $\bar C_{\bar r}=0$. If the two blocks decouple, we can eliminate each separately and include the contribution of any sourced auxiliary to the potential.
	
	Both the light kinetic terms and the auxiliary mixing depend on second derivatives of $\Omega_{\rm stab}$. Setting the function and its first derivatives to zero along the trajectory leaves these second derivatives free. A normal field of finite mass also responds to the curvature source. Substituting its solution back into the action generates additional operators. The covariant constraints in our model remove the corresponding components exactly \cite{DallAgataDudasFarakos2016}.
	
	We can also test whether the two-derivative vector equation admits $b_a=0$. Varying $b_a$ in \cref{sugraext:eq:offshell-L0} gives $b_a=-3iJ_a/(2\Omega)$. On the PQ surface, $A_-=\bar A_+$, so the two phase currents cancel in $J_a$. The remaining term in the current involves the imaginary part of $H'(z)\nabla_a z$. Along the trajectory this product is real, giving $J_a=0$ and hence $b_a=0$. In the full theory the covariant constraint fixes $b_a$ directly.
	
	\section{Local supersymmetry and the bosonic restriction}
	\label{app:susy-algebra}
	
	\subsection{Off-shell algebra}
	\label{app:susy-conventions}\label{app:susy-components}
	
	Our cosmological solutions contain only bosonic fields. To establish how they arise from local supersymmetry, we first consider the theory with its fermions and independent auxiliaries. Imposing the covariant superfield constraints expresses some components in terms of the others, on which the transformations still close off shell. Only after establishing closure do we eliminate the remaining auxiliaries and set the fermions to zero to obtain the classical action for the bosonic fields.
	
	We denote the gravitino by $\psi_\mu$ and normalise it by $E_\mu{}^\alpha|=\psi_\mu{}^\alpha/2$. We use the old-minimal component projections for the gravity auxiliaries and for a chiral Lorentz scalar $\Phi$ \cite{WessBagger,Ciupke:2016agp},
	\begin{equation}
		\cR|=-M/6,\qquad \cB_a|=-b_a/3,\qquad
		A=\Phi|,\quad\chi_\alpha=\cD_\alpha\Phi|/\sqrt2,\quad
		F=-\cD^2\Phi|/4 .
		\label{susy:eq:projections}
	\end{equation}
	The graded commutator on a supervector $V^A$ separates the action of curvature on its Lorentz index from the derivative term due to torsion,
	\begin{equation}
		[\cD_C,\cD_B\}V^A=(-1)^{d(c+b)}V^D\mathscr R_{CBD}{}^A
		-T_{CB}{}^D\cD_D V^A ,
		\label{susy:eq:geometric-algebra}
	\end{equation}
	where $b,c,d$ are the parities of the respective indices. When the derivatives act on a chiral scalar, the torsion component $T_{\alpha\dot\alpha}{}^a=2i\sigma^a_{\alpha\dot\alpha}$ gives $\{\cD_\alpha,\bar\cD_{\dot\alpha}\}\Phi=-2i\sigma^a_{\alpha\dot\alpha}\cD_a\Phi$. Its spinor derivative $\cD_\beta\Phi$ carries a Lorentz index, so the commutator also involves the curvature of the spin connection. In our conventions the relevant components are
	\begin{align}
		\mathscr R_{\delta\gamma\beta\alpha}
		&=4(\epsilon_{\delta\beta}\epsilon_{\gamma\alpha}
		+\epsilon_{\gamma\beta}\epsilon_{\delta\alpha})\bar\cR,\notag\\
		\mathscr R_{\delta\dot\gamma\beta\alpha}
		&=-\epsilon_{\delta\beta}\cB_{\alpha\dot\gamma}
		-\epsilon_{\delta\alpha}\cB_{\beta\dot\gamma}.
		\label{susy:eq:torsion-curvature}
	\end{align}
	The remaining relations follow from the old-minimal torsion constraints and their Bianchi identities. They hold for any choice of the functions $\Omega,W,f_{\rm GB}$ in the action.
	
	To evaluate the commutator in components, we use $[\delta_1,\delta_2]=\delta_1\delta_2-\delta_2\delta_1$ and $\sigma_{ab}=(\sigma_a\bar\sigma_b-\sigma_b\bar\sigma_a)/4$. The local supersymmetry transformations that preserve the superspace gauge give the following variations of the vierbein and gravitino,
	\begin{align}
		\delta e_\mu{}^a&=i\psi_\mu\sigma^a\bar\epsilon+\hc,\notag\\
		\delta\psi_\mu&=-2\widehat D_\mu\epsilon+i\bigl[
		(M/3)\sigma_\mu\bar\epsilon+b_\mu\epsilon+
		(b^\nu/3)\sigma_\mu\bar\sigma_\nu\epsilon\bigr],
		\label{susy:eq:gravity-transformations}
	\end{align}
	where $\widehat D_\mu\epsilon=\partial_\mu\epsilon+\widehat\omega_\mu{}^{ab}\sigma_{ab}\epsilon/2$. The vierbein and the gravitino both contribute to $\widehat\omega_\mu{}^{ab}$. The gravitino contributes the contorsion $[(-i\psi^a\sigma^b\bar\psi_\mu/4-i\psi^a\sigma_\mu\bar\psi^b/8+\hc)-(a\leftrightarrow b)]$. Using the old-minimal transformations of $M$ and $b_a$, we obtain a diffeomorphism, a local Lorentz transformation and a local supersymmetry transformation,
	\begin{align}
		[\delta_1,\delta_2]&=\delta_{\rm diff}(\xi)+\delta_L(\Lambda)+\delta_Q(\epsilon_3),
		\label{susy:eq:local-closure}\\
		\xi^\mu&=2i(\epsilon_2\sigma^\mu\bar\epsilon_1-
		\epsilon_1\sigma^\mu\bar\epsilon_2),\qquad
		\epsilon_3=\xi^\mu\psi_\mu/2 ,
		\label{susy:eq:closure-parameters}\\
		\Lambda^{ab}&=\xi^\mu\widehat\omega_\mu{}^{ab}
		-\left[\tfrac{4M}{3}\bar\epsilon_2\bar\sigma^{ab}\bar\epsilon_1+
		\tfrac23\epsilon_2\sigma^{[a}(b_c\bar\sigma^c)
		\sigma^{b]}\bar\epsilon_1+\hc\right].
		\label{susy:eq:Lorentz-parameter}
	\end{align}
	Antisymmetrisation over $a,b$ carries weight one-half. Setting $m=M/3$ gives these parameters from Eqs.~(23)--(26) of Ref.~\cite{Delacretaz:2016nhw}. The parameter $\epsilon_3$ of the final transformation depends on the gravitino.
	
	The commutator on the scalar $A$ illustrates the origin of this field dependence. In our conventions the transformations of the chiral multiplet give
	\begin{align}
		\delta A&=-\sqrt2\epsilon\chi,\qquad
		\delta\chi_\alpha=-\sqrt2\epsilon_\alpha F
		-i\sqrt2(\sigma^a\bar\epsilon)_\alpha\widehat D_aA,\qquad
		\widehat D_\mu A=\partial_\mu A-\psi_\mu\chi/\sqrt2 .
		\label{susy:eq:matter-transformations}
	\end{align}
	Applying the two variations in turn, with the Grassmann-odd parameters $\epsilon_i$ fixed, gives
	\begin{equation}
		[\delta_1,\delta_2]A=
		2(\epsilon_2\epsilon_1-\epsilon_1\epsilon_2)F
		+\xi^\mu\widehat D_\mu A
		=\xi^\mu\partial_\mu A-\xi^\mu\psi_\mu\chi/\sqrt2 .
		\label{susy:eq:scalar-check}
	\end{equation}
	The contraction of the two Grassmann spinors is symmetric, so the coefficient of $F$ vanishes. The two remaining terms are the diffeomorphism acting on $A$ and the variation $\delta_Q(\epsilon_3)A$ with $\epsilon_3=\xi^\mu\psi_\mu/2$.
	
	For the spinor we can check off-shell closure explicitly in the rigid limit. In this limit $\delta F=-i\sqrt2\bar\epsilon\bar\sigma^\mu\partial_\mu\chi$. Substituting this variation into the commutator on $\chi_\alpha$ gives
	\begin{align}
		[\delta_1,\delta_2]\chi_\alpha
		&=2i\big[\epsilon_{2\alpha}(\bar\epsilon_1\bar\sigma^\mu\partial_\mu\chi)
		+(\sigma^\mu\bar\epsilon_2)_\alpha(\epsilon_1\partial_\mu\chi)
		-(1\leftrightarrow2)\big]
		=\xi^\mu\partial_\mu\chi_\alpha ,
		\label{susy:eq:rigid-spinor-check}
	\end{align}
	where we used the two-component Fierz identity in the last equality. In the commutator on $F$, antisymmetrisation removes the terms involving $\partial_\mu\partial_\nu A$ and leaves the same translation. The algebra thus closes on the rigid chiral multiplet without imposing the fermion equation of motion. In curved space, projecting the superspace algebra according to \cref{susy:eq:projections} gives the component transformations, including the curvature terms for fields that carry Lorentz indices.
	
	\subsection{Local supersymmetry on the constrained fields}
	\label{app:susy-invariants}\label{app:susy-constrained-closure}
	
	To show that $S_0+S_{\rm GB}$ respects local supersymmetry, we express the chiral part of its integrand as $2\cE\mathcal I$, with
	\begin{equation}
		\mathcal I=-\tfrac18(\bar\cD^2-8\cR)\Omega+W+16f_{\rm GB}\YGB,
		\qquad \bar\cD_{\dot\alpha}\mathcal I=0 .
		\label{susy:eq:invariant-integrand}
	\end{equation}
	The projector acting on $\Omega$ gives a chiral superfield. The remaining terms are chiral because $W$ and $f_{\rm GB}$ are holomorphic functions of chiral fields and $\YGB$ itself is chiral. A local supersymmetry transformation of the chiral density $2\cE\mathcal I$ therefore gives a divergence in chiral coordinates. The derivative with respect to the odd coordinate integrates to zero under Berezin integration, and the spacetime derivative gives a boundary term. When this boundary term vanishes, the full action, including the fermions and auxiliaries, is invariant.
	
	To see how many independent scalar components the constraints leave in $P_+$ and $P_-$, we express the two chiral multiplets in terms of
	\begin{equation}
		S=\frac12(P_++P_-),\qquad T=\frac{1}{2i}(P_+-P_-).
		\label{susy:eq:real-scalar-variables}
	\end{equation}
	The constraint $X\bar X(P_--\bar P_+)=0$ and its conjugate now give $X\bar X(S-\bar S)=X\bar X(T-\bar T)=0$. The fermion and auxiliary constraints also apply separately to $S$ and $T$. In unitary gauge each multiplet contributes one real scalar. Their lowest components are $S|=(\psi/2)\cos\vartheta$ and $T|=(\psi/2)\sin\vartheta$. In a general gauge the constraints express the other components in terms of the goldstino and the independent fields \cite{DallAgataDudasFarakos2016}.
	
	On the branch with $F^X\ne0$, let $u$ denote the independent components and write the local solutions for the other components as $v=V[u]$. A supersymmetry transformation preserves the covariant constraints. We can therefore obtain the variation of $v$ by varying its solution, $\delta V[u]=(\delta v)|_{v=V[u]}$. For example, nilpotency gives $x=G^2/(2F^X)$. Before we fix the goldstino gauge, this implies
	\[
	\delta x=\frac{G^\alpha\delta G_\alpha}{F^X}
	-\frac{G^2}{2(F^X)^2}\delta F^X .
	\]
	Equivalently, this relation follows by varying the constraint $2xF^X-G^2=0$ without using any field equation. The same chain rule includes the variations of spacetime derivatives when $V[u]$ depends on derivatives of $u$. Applying it twice to the transformations of the independent components gives
	\begin{equation}
		[\delta_1^{\rm red},\delta_2^{\rm red}]u=
		\left.([\delta_1,\delta_2](u,v))^u\right|_{v=V[u]} .
		\label{susy:eq:constraint-descent}
	\end{equation}
	The independent components therefore realise local supersymmetry nonlinearly. The algebra closes off shell while $F^X$ and $F^\Sigma$ remain independent. We next ask whether any of these transformations preserve a bosonic solution. In unitary gauge the goldstino vanishes, so nilpotency sets $x=0$ and $\partial_\mu x=0$. The variation in \cref{susy:eq:matter-transformations} then reduces to
	\begin{equation}
		\left.\delta_\epsilon G_\alpha\right|_{G=0}=-\sqrt2\epsilon_\alpha F^X .
		\label{susy:eq:unitary-gauge-variation}
	\end{equation}
	Since $F^X\ne0$, only $\epsilon_\alpha=0$ leaves the goldstino zero on a bosonic background. A purely bosonic solution therefore breaks local supersymmetry. To check that such a solution satisfies the full classical equations, we use fermion parity. Every term in an independent fermion equation contains at least one fermion, so setting all fermions to zero solves these equations. Once we impose the remaining auxiliary equations, every regular solution of \cref{eq:full_action} thus gives a classical bosonic solution of the constrained theory.
	
	\section{Condensate domination and baryon production in the plasma}\label{app:thermodynamic-details}
	
	\subsection{When does the condensate dominate?}\label{app:thermal-integrals}
	To determine how much PQ charge the condensate needs to overtake radiation, we first express the radiation density in terms of the entropy density. At temperature $T$ and negligible chemical potential, a massless species with $g_i$ internal degrees of freedom contributes
	\begin{equation}
		\rho_i=\frac{g_iT^4}{2\pi^2}\int_0^\infty\frac{x^3\,dx}{e^x\mp1}
		=\frac{\pi^2}{30}g_iT^4
		\begin{cases}
			1 & \text{for bosons},\\
			7/8 & \text{for fermions}.
		\end{cases}
	\end{equation}
	Here $x$ is the momentum in units of $T$. The upper sign applies to bosons and the lower sign to fermions. Since $p_i=\rho_i/3$, each species contributes $(\rho_i+p_i)/T=4\rho_i/(3T)$ to the entropy density. Summing over species gives Eq.~\eqref{eq:thermo-rho-s}. For a relativistic species that decoupled at an earlier time and now has temperature $T_i$, its contributions to $g_*$ and $g_{*s}$ carry factors of $(T_i/T)^4$ and $(T_i/T)^3$, respectively. The fermion factor $7/8$ enters both sums. Conserving comoving entropy then gives Eq.~\eqref{eq:thermo-temperature-clock}. At a mass threshold we must include the mass in the distributions or use the corresponding equation of state.
	
	On the adiabatic GR orbit, $L$ determines both the condensate energy and its PQ charge. They obey $\rho_{\rm PQ}=m_S^2 f_a^2e^L(2L-1+e^{-L})/2$ and $|q_{\rm PQ}|=m_Sf_a^2e^L\sqrt L$. At constant $g_*$ and $g_{*s}$, using $|q_{\rm PQ}|=|Y_{\rm PQ}|s$ to eliminate the temperature from $\rho_R$ gives
	\begin{align}
		\mathcal R(L)&=\mathcal C\,(2L-1+e^{-L})e^{-L/3}L^{-2/3},
		\label{eq:app-pq-fraction}\\
		\mathcal C&=\frac{15}{\pi^2g_*}
		\left(\frac{2\pi^2g_{*s}|Y_{\rm PQ}|}{45}\right)^{4/3}
		\left(\frac{m_S}{f_a}\right)^{2/3} . \notag
	\end{align}
	The coefficient $\mathcal C$ fixes the maximum value of $\mathcal R$, which therefore scales as $|Y_{\rm PQ}|^{4/3}$ at fixed $m_S/f_a$. We have $2L-1+e^{-L}\sim 2L$ as $L\to\infty$ and $2L-1+e^{-L}\sim L$ as $L\to0^+$. The ratio therefore tends to zero at both ends of the adiabatic orbit. From Eq.~\eqref{eq:thermal-ratio-maximum}, its only interior maximum occurs at the positive root of $L-2+2e^{-L}$. This function vanishes at $L=0$, decreases up to $L=\ln2$ and then increases without bound. Its positive root is $L_*=2+W_0(-2e^{-2})$. By Eq.~\eqref{eq:app-pq-fraction}, the maximum exceeds unity when
	\begin{equation}
		\mathcal C>\frac{e^{L_*/3}L_*^{2/3}}{2L_*-1+e^{-L_*}} .
	\end{equation}
	The condensate then overtakes radiation and later falls below it, provided the adiabatic solution extends into the radiation eras on either side of $L_*$. Outside this interval, a torque, a loss of PQ charge or an injection of entropy can change $\mathcal C$.
	
	A constant charge yield also relates the temperatures at two radii. Taking $T_i$ at $L_i$ as a reference, we find at $L_{\rm KD}>0$
	\begin{equation}
		\frac{T_{\rm KD}}{T_i}=
		\left[\frac{g_{*s}(T_i)}{g_{*s}(T_{\rm KD})}\right]^{1/3}
		e^{(L_{\rm KD}-L_i)/3}
		\left(\frac{L_{\rm KD}}{L_i}\right)^{1/6}.
		\label{eq:thermo-TKD-estimate}
	\end{equation}
	For $L_{\rm KD}\ll1$ the condensate is already close to the vacuum, where $\rho_{\rm PQ}\simeq q_{\rm PQ}^2/(2f_a^2)$. Since $q_{\rm PQ}=Y_{\rm PQ}s$, the subsequent ratio to radiation is
	\begin{equation}
		\mathcal R(T)\simeq \mathcal R(T_{\rm KD})\left(\frac{T}{T_{\rm KD}}\right)^2
		\left[\frac{g_{*s}(T)}{g_{*s}(T_{\rm KD})}\right]^2
		\frac{g_*(T_{\rm KD})}{g_*(T)} .
		\label{eq:thermo-kination-ratio}
	\end{equation}
	Putting $\mathcal R=1$ gives the temperature of the second equality in Sec.~\ref{sec:thermodynamic-quantities}. If equality occurs while the condensate is still approaching kination, we use $\rho_{\rm PQ}(L)$ along the continuous orbit. During the earlier matter-like stage, constant thermal degrees of freedom give $\rho_R\propto T^4$ and $\rho_{\rm PQ}\propto T^3$ up to the logarithmic correction to the condensate density. Neglecting this correction, we obtain
	\[
		H^2(T)=H_{\rm RD}^2(T_{\rm MD})\left[
		\left(\frac{T}{T_{\rm MD}}\right)^4+
		\left(\frac{T}{T_{\rm MD}}\right)^3\right].
	\]
	At equality the two terms coincide, giving $H(T_{\rm MD})=\sqrt2\,H_{\rm RD}(T_{\rm MD})$.

	\subsection{Baryon production and relaxation for one generation}\label{app:thermal-transport}
	We derive the stationary baryon density and its relaxation rate for one generation with the collision normalisation of Eqs.~(S29)--(S31) in Ref.~\cite{Co:2019wyp}. The densities $n_q$ and $n_\ell$ count both components of each left-handed doublet, and $n_q$ also sums over quark colours. The densities $n_{\bar u},n_{\bar d},n_{\bar e}$ count left-handed singlet antifermions. The scalar doublet $\mathsf h$ carries hypercharge $-1/2$. We denote the Yukawa couplings by $y_i$, the fine-structure constants by $\alpha_i$ and the collision rate per unit volume by $\Gamma^{\rm coll}$. For the Yukawa and sphaleron rates we use
	\begin{equation}
		U=\alpha_3 y_u^2 T,\quad D=\alpha_3 y_d^2 T,\quad E=\alpha_2 y_e^2 T,\quad
		S=\frac{\Gamma_{\rm ss}^{\rm coll}}{T^3},\quad
		W=\frac{\Gamma_{\rm ws}^{\rm coll}}{T^3} .
		\label{eq:thermo-plasma-rates}
	\end{equation}
	All five rates have units of inverse time. The angular source $\dot{\bar\vartheta}\,T^2$ has units of number density. To first order in chemical potential, a relativistic Weyl species has $n_i=g_i\mu_iT^2/6$ and a complex scalar has $n_i=g_i\mu_iT^2/3$, where $g_i$ counts internal components. The six components of the quark doublet give $\mu_q=n_q/T^2$, the three colours of the singlet antiquark give $\mu_{\bar u}=2n_{\bar u}/T^2$, and the two Higgs components give $\mu_{\mathsf h}=3n_{\mathsf h}/(2T^2)$. For example, the up-type Yukawa reaction responds to the chemical imbalance $A_u=T^2(-\mu_q-\mu_{\bar u}+\mu_{\mathsf h})/6$. Expressing the imbalances for all reactions in terms of densities gives
	\begin{align}
		A_u&=-\frac16n_q-\frac13n_{\bar u}+\frac14n_{\mathsf h},
		& A_d&=-\frac16n_q-\frac13n_{\bar d}-\frac14n_{\mathsf h},\notag\\
		A_e&=-\frac12n_\ell-n_{\bar e}-\frac14n_{\mathsf h},
		& A_s&=-n_q-n_{\bar u}-n_{\bar d}-\frac12\dot{\bar\vartheta}\,T^2,\notag\\
		A_w&=-n_q-n_\ell-\frac13c_W\dot{\bar\vartheta}\,T^2 . &&
		\label{eq:thermo-plasma-imbalances}
	\end{align}
	Multiplying each imbalance by its rate and counting the particles that participate in the reaction gives the sources $C_i$ in $\dot n_i+3Hn_i=C_i$,
	\begin{align}
		C_q &=U A_u+D A_d+2S A_s+3W A_w,
		&C_{\bar u}&=U A_u+S A_s,\notag\\
		C_{\bar d}&=D A_d+S A_s, &C_\ell&=E A_e+W A_w,\notag\\
		C_{\bar e}&=E A_e, &C_{\mathsf h}&=-U A_u+D A_d+E A_e,\notag\\
		C_{\rm PQ}&=S A_s+c_W W A_w . &&
		\label{eq:thermo-CH-collisions}
	\end{align}
	When we form $n_B=(n_q-n_{\bar u}-n_{\bar d})/3$, the Yukawa and strong sphaleron sources cancel. Only the weak sphaleron changes baryon number, with $\dot n_B+3Hn_B=W A_w$. Vanishing hypercharge and primordial $B-L$ impose
	\begin{equation}
		\frac16n_q-\frac23n_{\bar u}+\frac13n_{\bar d}-\frac12n_\ell+n_{\bar e}-\frac12n_{\mathsf h}=0,
		\qquad n_B-n_\ell+n_{\bar e}=0 .
		\label{eq:thermo-charge-constraints}
	\end{equation}
	On the weak sphaleron timescale the singlet densities have already relaxed to leading order in the ratio of slow to fast rates. Their equations $C_{\bar u}=C_{\bar d}=C_{\bar e}=0$ give $U A_u=D A_d=-S A_s$ and $A_e=0$ for $E>0$. Adding the quark Yukawa imbalances in Eq.~\eqref{eq:thermo-plasma-imbalances} gives $3(A_u+A_d)=A_s+\dot{\bar\vartheta}\,T^2/2$. For nonzero $U,D$, substituting the singlet equations yields $[1+3S(1/U+1/D)]A_s=-\dot{\bar\vartheta}\,T^2/2$. The charge constraints then fix the weak sphaleron imbalance in terms of the angular velocity and $n_B$. Writing $\Delta_Y=UD+3S(U+D)>0$, we obtain
	\begin{equation}
		\begin{gathered}
			A_s=-\frac{UD}{2\Delta_Y}\dot{\bar\vartheta}\,T^2,\qquad
			A_w=-\frac{35}{16}\big(n_B-\kappa_1\dot{\bar\vartheta}\,T^2\big),\\
			\kappa_1=\frac{3S(27D+21U)}{210\Delta_Y}-\frac{32c_W}{210}.
		\end{gathered}
		\label{eq:thermo-one-generation-kappa}
	\end{equation}
	To see how the charge constraints enter $A_w$, first eliminate the lepton and Higgs densities. The $B-L$ constraint gives $n_\ell=n_B+n_{\bar e}$, and $A_e=0$ gives $n_{\mathsf h}=-2n_\ell-4n_{\bar e}$. For the quarks, the definition of baryon number gives $n_{\bar u}+n_{\bar d}=n_q-3n_B$. The difference of the Yukawa imbalances fixes the other independent combination, $n_{\bar d}-n_{\bar u}=3(A_u-A_d)-3n_{\mathsf h}/2$. Substituting these relations into the hypercharge constraint gives
	\begin{equation}
		A_w=-\frac{35}{16}n_B
		+\frac{27}{16}A_u+\frac{21}{16}A_d-\frac{c_W\dot{\bar\vartheta}\,T^2}{3}.
		\label{eq:thermo-spectator-check}
	\end{equation}
	The fast reaction conditions express $A_u$ and $A_d$ in terms of $A_s$. Substituting its solution gives the second relation in Eq.~\eqref{eq:thermo-one-generation-kappa}. When $n_B=\kappa_1\dot{\bar\vartheta}\,T^2$, the weak sphaleron imbalance vanishes and the plasma reaches its stationary baryon density. The baryon density approaches this value at the rate $\gamma_B=35W/16$. This reduction to a single rate requires the other independent plasma densities to relax on timescales shorter than the baryon relaxation time, the Hubble time and the timescale on which the source varies. The calculation assumes unbroken electroweak symmetry, zero hypercharge and zero primordial $B-L$.
	
	Even at the stationary baryon density, the strong sphaleron imbalance can continue to remove PQ charge. Putting $A_w=0$ and the expression for $A_s$ into the PQ source gives
	\begin{equation}
		\dot Y_{\rm PQ}\simeq-\frac{S UD}{2\Delta_Y}\frac{T^2}{\bar\psi^2}\,Y_{\rm PQ} .
		\label{eq:thermo-PQ-damping}
	\end{equation}
	A change in the rate hierarchy requires a new solution of the spectator equations. For example, setting a Yukawa rate to zero can introduce an additional conserved charge whose initial value affects the result. Matching the three-generation baryon density to weak sphaleron freeze-out also requires flavour transport and susceptibilities across the relevant range of temperatures \cite{Domcke:2020kcp,Eijima:2017cxr}.
	
	\subsection{Change in the baryon yield during gradual freeze-out}
	During gradual freeze-out the baryon yield can lag behind the stationary value. To calculate how curvature changes the yield in this case, we compare a weakly perturbed background with GR at the same comoving entropy history, so that both follow the same $T(N)$. Let $Y_{B0}$ denote the evolving GR abundance and $\nu_{B0}=\gamma_{B0}/H_0$ its relaxation rate per e-fold. Subtracting the two yield equations gives
	\begin{equation}
		\frac{d\,\delta Y_B}{dN}+\nu_{B0}\delta Y_B
		=\nu_{B0}\delta Y_B^{\rm eq}
		+\delta\nu_B\big[(Y_B^{\rm eq})_0-Y_{B0}\big]
		\label{eq:thermal-response-rate}
	\end{equation}
	to first order. Using the GR function $K_0$ from Eq.~\eqref{eq:pheno-freezeout-kernel} to integrate the equation gives
	\begin{align}
		\delta Y_B(N_f)={}&K_0(N_f,N_i)\,\delta Y_B(N_i)\notag\\
		&+\int_{N_i}^{N_f}dN\,K_0(N_f,N)\!
		\left[\nu_{B0}\,\delta Y_B^{\rm eq}
		+\delta\nu_B\big((Y_B^{\rm eq})_0-Y_{B0}\big)\right].
		\label{eq:thermal-finite-rate-response}
	\end{align}
	The first term in the integral describes the change in the stationary yield. The second depends on the difference between the stationary and evolving yields already present in GR. For microscopic rates that agree in the two backgrounds at each temperature, $\delta\nu_B=-\nu_{B0}\,\delta\ln H$. A change in the Hubble rate therefore changes how long the reactions have to reduce that difference. With the microscopic rates as input, the integral gives the shift in the surviving abundance over the full decoupling interval.
	
\section{Quadratic actions for scalar and tensor perturbations}
\label{app:perturbation-dynamics}

We expand Eq.~\eqref{eq:full_action} in cosmic time about a solution
of the homogeneous equations and discard boundary terms. We use
\(\mathcal K,\mathcal Z\) from Eq.~\eqref{eq:GR-ODE-coefficients}
and \(\Theta_t,B\) from Eq.~\eqref{eq:pert-shortcuts}. We evaluate
\(F,G,V\) and their derivatives at \(\bar\psi\).

\medskip
\noindent\textbf{Scalar perturbations.}
For \(H\ne0\) and \(k\ne0\), the spatially flat gauge of
Eq.~\eqref{eq:pert-flat-metric} fixes the scalar coordinate freedom
even when \(\dot{\bar\psi}=0\). We use the ADM lapse \(1+\alpha\)
and shift \(N_i=\partial_i\chi\). A second-order correction to the
lapse would multiply the background Hamiltonian constraint, which
vanishes. During condensate domination we
neglect radiation in both the background and the perturbations.
For one real Fourier mode of unit spatial norm, the action before
eliminating the lapse and shift is
\begin{equation}
\begin{aligned}
S_S^{(2)}=\int\dd t\,a^3\Bigg\{&
 \frac12\bigg[\dot{\delta\psi}^{\,2}+\bar\psi^2\dot{\delta\vartheta}^{\,2}
 -\frac{k^2}{a^2}\Big((\delta\psi)^2+\bar\psi^2(\delta\vartheta)^2\Big)\bigg]\\
&+2\bar\psi\dot{\bar\vartheta}\,\delta\psi\,\dot{\delta\vartheta}
 -\frac12\Big(V''-F''R-G''\mathcal G-\dot{\bar\vartheta}^{\,2}\Big)(\delta\psi)^2\\
&+\alpha\Big[(6H\mathcal K-\dot{\bar\psi})\dot{\delta\psi}
 -\bar\psi^2\dot{\bar\vartheta}\,\dot{\delta\vartheta}\Big]\\
&+\alpha\,\delta\psi\Big[6H^2F'-V'-\bar\psi\dot{\bar\vartheta}^{\,2}
 +6H\dot{\bar\psi}(F''+4H^2G'')+2\frac{k^2}{a^2}\mathcal K\Big]\\
&+\alpha^2\Big[\frac12\Big(\dot{\bar\psi}^{\,2}+\bar\psi^2\dot{\bar\vartheta}^{\,2}\Big)
 -3H^2 M_*^2-6H\dot F-48H^3\dot G\Big]\\
&+\frac{k^2}{a^2}\chi\Big[2\Theta_t\alpha-2\mathcal K\dot{\delta\psi}
 -B\delta\psi-\bar\psi^2\dot{\bar\vartheta}\,\delta\vartheta\Big]\Bigg\}.
\end{aligned}
\label{eq:scalar_quad_unreduced}
\end{equation}
The two scalar wavevectors are \(\mathbf k\) and \(-\mathbf k\),
so their contraction with \(\epsilon^{ijk}\) vanishes and the
Pontryagin coupling drops out. We vary \(\delta\vartheta\) and
\(\delta\psi\) independently. This accounts for the term
\(-\dot{\bar\vartheta}^{\,2}\) in the radial mass coefficient.
For a homogeneous displacement at fixed charge and scale factor,
\(\delta\dot\vartheta=-2\dot{\bar\vartheta}\,\delta\psi/\bar\psi\)
instead gives the contribution \(+3\dot{\bar\vartheta}^{\,2}\)
in Eq.~\eqref{eq:gr-radial-frequency}.

\medskip
\noindent\textbf{Tensor perturbations.}
For the transverse, traceless perturbation in
Eq.~\eqref{eq:pert-tensor-metric}, the linear lapse and shift
perturbations vanish. We raise spatial indices with \(\delta^{ij}\)
and take \(\epsilon^{123}=+1\). In the absence of tensor anisotropic
stress the action before decomposing into helicities is
\begin{equation}
\begin{aligned}
S_T^{(2)}=\frac18\int\dd t\,\dd^3x\,a^3\Bigg\{&
 \mathcal Z\,\dot\gamma_{ij}\dot\gamma^{ij}
 -\frac{\mathcal F_T}{a^2}\partial_m\gamma_{ij}\partial^m\gamma^{ij}\\
 &+\frac{8\beta\dot\xi}{a}\epsilon^{ijk}\bigg[
 \dot\gamma_{i\ell}\partial_j\dot\gamma_k{}^\ell
 -\frac1{a^2}\partial_m\gamma_{i\ell}\partial_j\partial^m\gamma_k{}^\ell
 \bigg]\Bigg\}.
\end{aligned}
\label{eq:pert-full-tensor-action}
\end{equation}
Here \(\mathcal F_T=M_*^2+8\ddot G\) and \(\xi=\xi(\bar\vartheta)\).
With the orientation \(\epsilon^{0123}=+1/\sqrt{-g}\),
Eq.~\eqref{eq:Pontryagin-current-relation} gives
\(\Pon=-2\nabla_\mu K^\mu\). Integrating by parts gives
\(+2\beta\dot\xi\sqrt{-g}\,K^t\) in the Lagrangian density.
The spatial curl therefore enters the kinetic and gradient
coefficients with the same sign for a given helicity.

	\phantomsection
	\addcontentsline{toc}{section}{\refname}
	\bibliographystyle{JHEPmod}
	\bibliography{ref}

@article{Nishizawa:2018srh,
    author = "Nishizawa, Atsushi and Kobayashi, Tsutomu",
    title = "{Parity-violating gravity and GW170817}",
    eprint = "1809.00815",
    archivePrefix = "arXiv",
    primaryClass = "gr-qc",
    reportNumber = "RUP-18-29",
    doi = "10.1103/PhysRevD.98.124018",
    journal = "Phys. Rev. D",
    volume = "98",
    number = "12",
    pages = "124018",
    year = "2018"
}

@article{Crisostomi:2017ugk,
    author = "Crisostomi, Marco and Noui, Karim and Charmousis, Christos and Langlois, David",
    title = "{Beyond Lovelock gravity: Higher derivative metric theories}",
    eprint = "1710.04531",
    archivePrefix = "arXiv",
    primaryClass = "hep-th",
    reportNumber = "LPT-ORSAY-18-33",
    doi = "10.1103/PhysRevD.97.044034",
    journal = "Phys. Rev. D",
    volume = "97",
    number = "4",
    pages = "044034",
    year = "2018"
}

@article{Satoh:2008ck,
    author = "Satoh, Masaki and Soda, Jiro",
    title = "{Higher Curvature Corrections to Primordial Fluctuations in Slow-roll Inflation}",
    eprint = "0806.4594",
    archivePrefix = "arXiv",
    primaryClass = "astro-ph",
    doi = "10.1088/1475-7516/2008/09/019",
    journal = "JCAP",
    volume = "09",
    pages = "019",
    year = "2008"
}

@article{Marsh:2015xka,
    author = "Marsh, David J. E.",
    title = "{Axion Cosmology}",
    eprint = "1510.07633",
    archivePrefix = "arXiv",
    primaryClass = "astro-ph.CO",
    reportNumber = "KCL-PH-TH-2015-50",
    doi = "10.1016/j.physrep.2016.06.005",
    journal = "Phys. Rept.",
    volume = "643",
    pages = "1--79",
    year = "2016"
}

@article{Co:2021lkc,
    author = "Co, Raymond T. and Dunsky, David and Fernandez, Nicolas and Ghalsasi, Akshay and Hall, Lawrence J. and Harigaya, Keisuke and Shelton, Jessie",
    title = "{Gravitational wave and CMB probes of axion kination}",
    eprint = "2108.09299",
    archivePrefix = "arXiv",
    primaryClass = "hep-ph",
    reportNumber = "UMN-TH-4023/21, FTPI-MINN-21-15, CERN-TH-2021-124",
    doi = "10.1007/JHEP09(2022)116",
    journal = "JHEP",
    volume = "09",
    pages = "116",
    year = "2022"
}

@article{Moxhay:1984am,
    author = "Moxhay, Peter and Yamamoto, Katsuji",
    title = "{{Peccei-Quinn} Symmetry Breaking by Radiative Corrections in Supergravity}",
    reportNumber = "IFP-233-UNC",
    doi = "10.1016/0370-2693(85)91655-7",
    journal = "Phys. Lett. B",
    volume = "151",
    pages = "363--366",
    year = "1985"
}

@article{Co:2019wyp,
    author = "Co, Raymond T. and Harigaya, Keisuke",
    title = "{Axiogenesis}",
    eprint = "1910.02080",
    archivePrefix = "arXiv",
    primaryClass = "hep-ph",
    reportNumber = "LCTP-19-27",
    doi = "10.1103/PhysRevLett.124.111602",
    journal = "Phys. Rev. Lett.",
    volume = "124",
    number = "11",
    pages = "111602",
    year = "2020"
}

@book{WessBagger,
    author = "Wess, Julius and Bagger, Jonathan",
    title = "{Supersymmetry and Supergravity}",
    publisher = "Princeton University Press",
    edition = "2",
    year = "1992"
}

@book{FreedmanVanProeyen,
    author = "Freedman, Daniel Z. and Van Proeyen, Antoine",
    title = "{Supergravity}",
    publisher = "Cambridge University Press",
    year = "2012",
    doi = "10.1017/CBO9781139026833"
}

@article{Cremmer:1982en,
    author = "Cremmer, Eugene and Ferrara, Sergio and Girardello, Luciano and Van Proeyen, Antoine",
    title = "{Coupling Supersymmetric Yang-Mills Theories to Supergravity}",
    journal = "Phys. Lett. B",
    volume = "116",
    pages = "231--237",
    year = "1982",
    doi = "10.1016/0370-2693(82)90332-X"
}

@article{Cecotti:1986gb,
    author = "Cecotti, Sergio and Ferrara, Sergio and Girardello, Luciano and Porrati, Massimo and Pasquinucci, Andrea",
    title = "{Matter Coupling in Higher Derivative Supergravity}",
    journal = "Phys. Rev. D",
    volume = "33",
    pages = "2504",
    year = "1986",
    doi = "10.1103/PhysRevD.33.2504"
}

@article{Ferrara:1989qb,
    author = "Ferrara, Sergio and Villasante, M.",
    title = "{Curvatures, Gauss-Bonnet and Chern-Simons Multiplets in Old Minimal $N=1$ Supergravity}",
    journal = "J. Math. Phys.",
    volume = "30",
    pages = "104--114",
    year = "1989",
    doi = "10.1063/1.528576"
}

@article{Farakos:2017hol,
    author = "Farakos, Fotis and Ferrara, Sergio and Kehagias, Alex and Lust, Dieter",
    title = "{Non-linear Realizations and Higher Curvature Supergravity}",
    eprint = "1707.06991",
    archivePrefix = "arXiv",
    primaryClass = "hep-th",
    journal = "Fortsch. Phys.",
    volume = "65",
    pages = "1700073",
    year = "2017",
    doi = "10.1002/prop.201700073"
}

@article{DallAgata:2015zla,
    author = "Dall'Agata, Gianguido and Farakos, Fotis",
    title = "{Constrained Superfields in Supergravity}",
    eprint = "1512.02158",
    archivePrefix = "arXiv",
    primaryClass = "hep-th",
    journal = "JHEP",
    volume = "02",
    pages = "101",
    year = "2016",
    doi = "10.1007/JHEP02(2016)101"
}

@article{Cribiori:2016qif,
    author = "Cribiori, Niccolo and Dall'Agata, Gianguido and Farakos, Fotis and Porrati, Massimo",
    title = "{Minimal Constrained Supergravity}",
    eprint = "1611.01490",
    archivePrefix = "arXiv",
    primaryClass = "hep-th",
    journal = "Phys. Lett. B",
    volume = "764",
    pages = "228--232",
    year = "2017",
    doi = "10.1016/j.physletb.2016.11.040"
}

@book{GatesEtAl,
    author = "Gates, S. J., Jr. and Grisaru, Marcus T. and Rocek, Martin and Siegel, Warren",
    title = "{Superspace, or One Thousand and One Lessons in Supersymmetry}",
    publisher = "Benjamin/Cummings",
    year = "1983",
    eprint = "hep-th/0108200",
    archivePrefix = "arXiv"
}

@article{Theisen1986,
    author = "Theisen, Stefan",
    title = "{Fourth-order supergravity}",
    journal = "Nucl. Phys. B",
    volume = "263",
    pages = "687--703",
    year = "1986",
    doi = "10.1016/0550-3213(86)90281-6"
}

@article{CecottiEtAl1985,
    author = "Cecotti, Sergio and Ferrara, Sergio and Girardello, Luciano and Porrati, Massimo",
    title = "{Lorentz Chern--Simons terms in $N=1$ four-dimensional supergravity consistent with supersymmetry and string compactification}",
    journal = "Phys. Lett. B",
    volume = "164",
    pages = "46--50",
    year = "1985",
    doi = "10.1016/0370-2693(85)90028-0"
}

@article{Candelas:1985en,
    author = "Candelas, P. and Horowitz, Gary T. and Strominger, Andrew and Witten, Edward",
    title = "{Vacuum configurations for superstrings}",
    reportNumber = "NSF-ITP-84-170",
    journal = "Nucl. Phys. B",
    volume = "258",
    pages = "46--74",
    year = "1985",
    doi = "10.1016/0550-3213(85)90602-9"
}

@article{Derendinger:1985kk,
    author = "Derendinger, J. P. and Ibanez, Luis E. and Nilles, Hans Peter",
    title = "{On the Low-Energy d = 4, N=1 Supergravity Theory Extracted from the d = 10, N=1 Superstring}",
    reportNumber = "CERN-TH-4123/85",
    journal = "Phys. Lett. B",
    volume = "155",
    pages = "65--70",
    year = "1985",
    doi = "10.1016/0370-2693(85)91033-0"
}

@article{Svrcek:2006yi,
    author = "Svrcek, Peter and Witten, Edward",
    title = "{Axions In String Theory}",
    reportNumber = "SLAC-PUB-11894",
    eprint = "hep-th/0605206",
    archivePrefix = "arXiv",
    primaryClass = "hep-th",
    journal = "JHEP",
    volume = "06",
    pages = "051",
    year = "2006",
    doi = "10.1088/1126-6708/2006/06/051"
}

@article{DallAgataDudasFarakos2016,
    author = "Dall'Agata, Gianguido and Dudas, Emilian and Farakos, Fotis",
    title = "{On the origin of constrained superfields}",
    journal = "JHEP",
    volume = "05",
    pages = "041",
    year = "2016",
    doi = "10.1007/JHEP05(2016)041",
    eprint = "1603.03416",
    archivePrefix = "arXiv",
    primaryClass = "hep-th"
}

@article{ColemanWeinberg,
    author = "Coleman, Sidney R. and Weinberg, Erick J.",
    title = "{Radiative corrections as the origin of spontaneous symmetry breaking}",
    journal = "Phys. Rev. D",
    volume = "7",
    pages = "1888--1910",
    year = "1973",
    doi = "10.1103/PhysRevD.7.1888"
}

@article{Cecotti:1988gb,
    author = "Cecotti, Sergio and Ferrara, Sergio and Girardello, Luciano and Pasquinucci, Andrea and Porrati, Massimo",
    title = "{Matter-Coupled Supergravity with Gauss--Bonnet Invariants: Component Lagrangian and Supersymmetry Breaking}",
    journal = "Int. J. Mod. Phys. A",
    volume = "3",
    pages = "1675--1733",
    year = "1988",
    doi = "10.1142/S0217751X88000734"
}

@article{Kobayashi:2011nu,
    author = "Kobayashi, Tsutomu and Yamaguchi, Masahide and Yokoyama, Jun'ichi",
    title = "{Generalized G-inflation: Inflation with the Most General Second-Order Field Equations}",
    eprint = "1105.5723",
    archivePrefix = "arXiv",
    primaryClass = "hep-th",
    journal = "Prog. Theor. Phys.",
    volume = "126",
    pages = "511--529",
    year = "2011",
    doi = "10.1143/PTP.126.511"
}

@article{Jackiw:2003pm,
    author = "Jackiw, Roman and Pi, S. Y.",
    title = "{Chern--Simons Modification of General Relativity}",
    eprint = "gr-qc/0308071",
    archivePrefix = "arXiv",
    journal = "Phys. Rev. D",
    volume = "68",
    pages = "104012",
    year = "2003",
    doi = "10.1103/PhysRevD.68.104012"
}

@article{Delsate:2014hba,
    author = "Delsate, T{\'e}rence and Hilditch, David and Witek, Helvi",
    title = "{The Initial Value Formulation of Dynamical Chern--Simons Gravity}",
    eprint = "1407.6727",
    archivePrefix = "arXiv",
    primaryClass = "gr-qc",
    journal = "Phys. Rev. D",
    volume = "91",
    number = "2",
    pages = "024027",
    year = "2015",
    doi = "10.1103/PhysRevD.91.024027"
}

@article{Daniel:2024kkc,
    author = "Daniel, Tatsuya and Jenks, Leah and Alexander, Stephon",
    title = "{Gravitational Waves in Chern-Simons-Gauss-Bonnet Gravity}",
    journal = "Phys. Rev. D",
    volume = "109",
    number = "12",
    pages = "124012",
    year = "2024",
    eprint = "2403.09373",
    archivePrefix = "arXiv",
    primaryClass = "gr-qc",
    doi = "10.1103/PhysRevD.109.124012"
}

@article{Alexander:2009tp,
    author = "Alexander, Stephon and Yunes, Nicolas",
    title = "{Chern-Simons Modified General Relativity}",
    journal = "Phys. Rept.",
    volume = "480",
    pages = "1--55",
    year = "2009",
    eprint = "0907.2562",
    archivePrefix = "arXiv",
    primaryClass = "hep-th",
    doi = "10.1016/j.physrep.2009.07.002"
}

@article{Domcke:2020kcp,
  author = {Domcke, Valerie and Ema, Yohei and Mukaida, Kyohei and Yamada, Masaki},
  title = {Spontaneous Baryogenesis from Axions with Generic Couplings},
  eprint = {2006.03148}, archivePrefix = {arXiv}, primaryClass = {hep-ph},
  doi = {10.1007/JHEP08(2020)096}, journal = {JHEP}, volume = {08},
  pages = {096}, year = {2020}
}

@article{Eijima:2017cxr,
  author = {Eijima, S. and Shaposhnikov, M. and Timiryasov, I.},
  title = {Freeze-out of baryon number in low-scale leptogenesis},
  eprint = {1709.07834}, archivePrefix = {arXiv}, primaryClass = {hep-ph},
  doi = {10.1088/1475-7516/2017/11/030}, journal = {JCAP},
  volume = {11}, pages = {030}, year = {2017}
}

@article{Affleck:1984fy,
    author  = "Affleck, Ian and Dine, Michael",
    title   = "{A New Mechanism for Baryogenesis}",
    journal = "Nucl. Phys. B",
    volume  = "249",
    pages   = "361--380",
    year    = "1985",
    doi     = "10.1016/0550-3213(85)90021-5"
}

@article{Ciupke:2016agp,
    author = "Ciupke, David",
    title = "{Scalar Potential from Higher Derivative $\mathcal{N}=1$ Superspace}",
    eprint = "1605.00651",
    archivePrefix = "arXiv",
    primaryClass = "hep-th",
    year = "2016"
}

@article{Delacretaz:2016nhw,
    author = "Delacr{\'e}taz, Luca V. and Gorbenko, Victor and Senatore, Leonardo",
    title = "{The Supersymmetric Effective Field Theory of Inflation}",
    eprint = "1610.04227",
    archivePrefix = "arXiv",
    primaryClass = "hep-th",
    doi = "10.1007/JHEP03(2017)063",
    journal = "JHEP",
    volume = "03",
    pages = "063",
    year = "2017"
}

@article{Horndeski:1974wa,
    author  = "Horndeski, Gregory Walter",
    title   = "{Second-order scalar-tensor field equations in a four-dimensional space}",
    journal = "Int. J. Theor. Phys.",
    volume  = "10",
    pages   = "363--384",
    year    = "1974",
    doi     = "10.1007/BF01807638"
}

@article{Joyce:1996cp,
    author        = "Joyce, Michael",
    title         = "{Electroweak Baryogenesis and the Expansion Rate of the Universe}",
    journal       = "Phys. Rev. D",
    volume        = "55",
    pages         = "1875--1878",
    year          = "1997",
    doi           = "10.1103/PhysRevD.55.1875",
    eprint        = "hep-ph/9606223",
    archivePrefix = "arXiv"
}

@article{Peccei:1977hh,
    author  = "Peccei, R. D. and Quinn, Helen R.",
    title   = "{CP Conservation in the Presence of Pseudoparticles}",
    journal = "Phys. Rev. Lett.",
    volume  = "38",
    pages   = "1440--1443",
    year    = "1977",
    doi     = "10.1103/PhysRevLett.38.1440"
}

@article{Planck:2018,
    author = "Aghanim, N. and others",
    collaboration = "Planck",
    title = "{Planck 2018 Results. VI. Cosmological Parameters}",
    eprint = "1807.06209",
    archivePrefix = "arXiv",
    primaryClass = "astro-ph.CO",
    doi = "10.1051/0004-6361/201833910",
    journal = "Astron. Astrophys.",
    volume = "641",
    pages = "A6",
    year = "2020",
    note = "{Corrigendum: \href{https://doi.org/10.1051/0004-6361/201833910e}{Astron. Astrophys. 652 (2021) C4}}"
}

@article{Spokoiny:1993kt,
    author        = "Spokoiny, B.",
    title         = "{Deflationary universe scenario}",
    journal       = "Phys. Lett. B",
    volume        = "315",
    pages         = "40--45",
    year          = "1993",
    doi           = "10.1016/0370-2693(93)90155-B",
    eprint        = "gr-qc/9306008",
    archivePrefix = "arXiv"
}

@article{CoEtAl2021LeptoAxiogenesis,
    author = "Co, Raymond T. and Fernandez, Nicolas and Ghalsasi, Akshay and Hall, Lawrence J. and Harigaya, Keisuke",
    title = "{Lepto-axiogenesis}",
    eprint = "2006.05687",
    archivePrefix = "arXiv",
    primaryClass = "hep-ph",
    doi = "10.1007/JHEP03(2021)017",
    journal = "JHEP",
    volume = "03",
    pages = "017",
    year = "2021"
}

@article{ChenEtAl2025FlippedAxion,
    author = "Chen, Chao and Das, Suruj Jyoti and Dimopoulos, Konstantinos and Ghoshal, Anish",
    title = "{Flipped rotating axion non-minimally coupled to gravity: baryogenesis and dark matter}",
    eprint = "2502.08720",
    archivePrefix = "arXiv",
    primaryClass = "hep-ph",
    doi = "10.1140/epjc/s10052-025-14586-z",
    journal = "Eur. Phys. J. C",
    volume = "85",
    pages = "898",
    year = "2025"
}

@article{SatohKannoSoda2008,
    author = "Satoh, Masaki and Kanno, Sugumi and Soda, Jiro",
    title = "{Circular polarization of primordial gravitational waves in string-inspired inflationary cosmology}",
    eprint = "0706.3585",
    archivePrefix = "arXiv",
    primaryClass = "astro-ph",
    doi = "10.1103/PhysRevD.77.023526",
    journal = "Phys. Rev. D",
    volume = "77",
    pages = "023526",
    year = "2008"
}

@article{Cooke:2017cwo,
    author = "Cooke, Ryan J. and Pettini, Max and Steidel, Charles C.",
    title = "{One Percent Determination of the Primordial Deuterium Abundance}",
    eprint = "1710.11129", archivePrefix = "arXiv", primaryClass = "astro-ph.CO",
    doi = "10.3847/1538-4357/aaab53", journal = "Astrophys. J.",
    volume = "855", pages = "102", year = "2018"
}

@article{Abel:2020edm,
    author = "Abel, C. and others",
    title = "{Measurement of the Permanent Electric Dipole Moment of the Neutron}",
    eprint = "2001.11966", archivePrefix = "arXiv", primaryClass = "hep-ex",
    doi = "10.1103/PhysRevLett.124.081803", journal = "Phys. Rev. Lett.",
    volume = "124", pages = "081803", year = "2020"
}

@article{JoyceProkopec1998,
    author = {Joyce, Michael and Prokopec, Tomislav},
    title = {Turning around the sphaleron bound: {Electroweak} baryogenesis in an alternative post-inflationary cosmology},
    journal = {Phys. Rev. D},
    volume = {57},
    number = {10},
    pages = {6022--6049},
    year = {1998},
    doi = {10.1103/PhysRevD.57.6022},
    eprint = {hep-ph/9709320},
    archivePrefix = {arXiv},
    primaryClass = {hep-ph}
}

@article{DeSimoneEtAl2017Geometric,
    author = {De Simone, Andrea and Kobayashi, Takeshi and Liberati, Stefano},
    title = {Geometric baryogenesis from shift symmetry},
    journal = {Phys. Rev. Lett.},
    volume = {118},
    number = {13},
    pages = {131101},
    year = {2017},
    doi = {10.1103/PhysRevLett.118.131101},
    eprint = {1612.04824},
    archivePrefix = {arXiv},
    primaryClass = {hep-ph}
}

@article{LaineMeyer2015,
    author = {Laine, M. and Meyer, M.},
    title = {{Standard Model} thermodynamics across the electroweak crossover},
    journal = {JCAP},
    volume = {07},
    pages = {035},
    year = {2015},
    doi = {10.1088/1475-7516/2015/07/035},
    eprint = {1503.04935},
    archivePrefix = {arXiv},
    primaryClass = {hep-ph}
}

@article{BensoEtAl2026FreezeOut,
    author = {Benso, Cristina and B{\"o}deker, Dietrich and Kamada, Kohei and Mukaida, Kyohei and Sagunski, Laura and Schicho, Philipp and Schmitz, Kai},
    title = {Baryon number freeze-out in the {Standard Model}, precisely},
    year = {2026},
    eprint = {2609.07467},
    archivePrefix = {arXiv},
    primaryClass = {hep-ph}
}

@article{AsadiEtAl2026QCD,
    author = {Asadi, Pouya and Cyncynates, David and Gori, Stefania},
    title = {Technically natural baryogenesis with the {QCD} axion},
    year = {2026},
    eprint = {2610.20706},
    archivePrefix = {arXiv},
    primaryClass = {hep-ph}
}

@article{Koh2026MultiField,
    author = {Koh, Seoktae},
    title = {Curvature and isocurvature perturbations in multi-field {Gauss--Bonnet} inflation},
    journal = {JCAP},
    volume = {11},
    pages = {002},
    year = {2026},
    doi = {10.1088/1475-7516/2026/11/002},
    eprint = {2608.22970},
    archivePrefix = {arXiv},
    primaryClass = {gr-qc}
}

@article{GergelyTsujikawa2014,
    author = {Gergely, L{\'a}szl{\'o} {\'A}. and Tsujikawa, Shinji},
    title = {Effective field theory of modified gravity with two scalar fields: {Dark} energy and dark matter},
    journal = {Phys. Rev. D},
    volume = {89},
    number = {6},
    pages = {064059},
    year = {2014},
    doi = {10.1103/PhysRevD.89.064059},
    eprint = {1402.0553},
    archivePrefix = {arXiv},
    primaryClass = {hep-th}
}

@article{DydaEtAl2012,
    author = {Dyda, Sergei and Flanagan, {\'E}anna {\'E}. and Kamionkowski, Marc},
    title = {Vacuum instability in {Chern--Simons} gravity},
    journal = {Phys. Rev. D},
    volume = {86},
    number = {12},
    pages = {124031},
    year = {2012},
    doi = {10.1103/PhysRevD.86.124031},
    eprint = {1208.4871},
    archivePrefix = {arXiv},
    primaryClass = {gr-qc}
}

@article{ChoiEtAl2000,
    author = {Choi, Kiwoon and Hwang, Jai-chan and Hwang, Kyuwan},
    title = {String theoretic axion coupling and the evolution of cosmic structures},
    journal = {Phys. Rev. D},
    volume = {61},
    number = {8},
    pages = {084026},
    year = {2000},
    doi = {10.1103/PhysRevD.61.084026},
    eprint = {hep-ph/9907244},
    archivePrefix = {arXiv},
    primaryClass = {hep-ph}
}

@article{MorganteNatale2026,
    author = {Morgante, Enrico and Natale, Riccardo},
    title = {A post-inflationary kinetic axion},
    journal = {JHEP},
    volume = {09},
    pages = {160},
    year = {2026},
    doi = {10.1007/JHEP09(2026)160},
    eprint = {2512.13633},
    archivePrefix = {arXiv},
    primaryClass = {hep-ph}
}

@article{LiangEtAl2019Gravitational,
    author = {Liang, Qiuyue and Sakstein, Jeremy and Trodden, Mark},
    title = {Baryogenesis via gravitational spontaneous symmetry breaking},
    journal = {Phys. Rev. D},
    volume = {100},
    number = {6},
    pages = {063518},
    year = {2019},
    doi = {10.1103/PhysRevD.100.063518},
    eprint = {1904.10510},
    archivePrefix = {arXiv},
    primaryClass = {hep-ph}
}

@article{KawaiKim2019Leptogenesis,
    author = {Kawai, Shinsuke and Kim, Jinsu},
    title = {{Gauss--Bonnet} {Chern--Simons} gravitational wave leptogenesis},
    journal = {Phys. Lett. B},
    volume = {789},
    pages = {145--149},
    year = {2019},
    doi = {10.1016/j.physletb.2018.12.019},
    eprint = {1702.07689},
    archivePrefix = {arXiv},
    primaryClass = {hep-th}
}

@article{DOnofrioEtAl2014Sphaleron,
    author = {D'Onofrio, Michela and Rummukainen, Kari and Tranberg, Anders},
    title = {Sphaleron rate in the minimal {Standard Model}},
    journal = {Phys. Rev. Lett.},
    volume = {113},
    number = {14},
    pages = {141602},
    year = {2014},
    doi = {10.1103/PhysRevLett.113.141602},
    eprint = {1404.3565},
    archivePrefix = {arXiv},
    primaryClass = {hep-ph}
}

@article{Seto2020Parity,
    author = {Seto, Naoki},
    title = {Measuring parity asymmetry of gravitational wave backgrounds with a heliocentric detector network in the {mHz} band},
    journal = {Phys. Rev. Lett.},
    volume = {125},
    number = {25},
    pages = {251101},
    year = {2020},
    doi = {10.1103/PhysRevLett.125.251101},
    eprint = {2009.02928},
    archivePrefix = {arXiv},
    primaryClass = {gr-qc}
}

@article{OrlandoEtAl2021Chirality,
    author = {Orlando, Giorgio and Pieroni, Mauro and Ricciardone, Angelo},
    title = {Measuring parity violation in the stochastic gravitational wave background with the {LISA--Taiji} network},
    journal = {JCAP},
    volume = {03},
    pages = {069},
    year = {2021},
    doi = {10.1088/1475-7516/2021/03/069},
    eprint = {2011.07059},
    archivePrefix = {arXiv},
    primaryClass = {astro-ph.CO}
}

@article{Fukugita:1986hr,
    author = "Fukugita, M. and Yanagida, T.",
    title = "{Baryogenesis Without Grand Unification}",
    reportNumber = "RIFP-641",
    doi = "10.1016/0370-2693(86)91126-3",
    journal = "Phys. Lett. B",
    volume = "174",
    pages = "45--47",
    year = "1986"
}

@article{Morrissey:2012db,
    author = "Morrissey, David E. and Ramsey-Musolf, Michael J.",
    title = "{Electroweak baryogenesis}",
    eprint = "1206.2942",
    archivePrefix = "arXiv",
    primaryClass = "hep-ph",
    reportNumber = "NPAC-12-08",
    doi = "10.1088/1367-2630/14/12/125003",
    journal = "New J. Phys.",
    volume = "14",
    pages = "125003",
    year = "2012"
}
\end{document}